\documentclass[11pt]{article}
\usepackage[T1]{fontenc}
\usepackage[utf8]{inputenc}
\usepackage{amsmath,amsthm,mathtools}
\usepackage{newtxtext,newtxmath}
\usepackage[a4paper,hmargin=2.1cm,vmargin=2.4cm]{geometry}
\usepackage{graphicx,booktabs,array,longtable,caption,flafter}
\usepackage{microtype}
\usepackage{listings,textcomp}
\newcommand{\LeanListingFont}{\fontsize{7.2}{8.8}\selectfont}
\usepackage[authoryear,round]{natbib}
\usepackage[hidelinks,breaklinks,pdfencoding=auto,psdextra]{hyperref}
\usepackage[noabbrev]{cleveref}
\newcommand{\PaperTitle}{Structure-function exponents compatible with the four-fifths law and the onset of intermittency in Burgers flow}

\hypersetup{pdftitle={\PaperTitle}, pdfauthor={Arash Hamzehloo}}
\theoremstyle{plain}
\newtheorem{theorem}{Theorem}[section]
\newtheorem{proposition}[theorem]{Proposition}
\newtheorem{lemma}[theorem]{Lemma}
\newtheorem{corollary}[theorem]{Corollary}
\theoremstyle{definition}
\newtheorem{definition}[theorem]{Definition}
\theoremstyle{remark}
\newtheorem{remark}[theorem]{Remark}
\newtheorem{example}[theorem]{Example}

\crefname{section}{\S}{\S\S}
\Crefname{section}{\S}{\S\S}
\crefformat{section}{\S\,#2#1#3}
\Crefformat{section}{\S\,#2#1#3}
\crefmultiformat{section}{\S\S\,#2#1#3}{ and~#2#1#3}{, #2#1#3}{ and~#2#1#3}
\Crefmultiformat{section}{\S\S\,#2#1#3}{ and~#2#1#3}{, #2#1#3}{ and~#2#1#3}
\crefrangeformat{section}{\S\S\,#3#1#4--#5#2#6}
\Crefrangeformat{section}{\S\S\,#3#1#4--#5#2#6}
\crefname{subsection}{\S}{\S\S}
\Crefname{subsection}{\S}{\S\S}
\crefformat{subsection}{\S\,#2#1#3}
\Crefformat{subsection}{\S\,#2#1#3}
\crefmultiformat{subsection}{\S\S\,#2#1#3}{ and~#2#1#3}{, #2#1#3}{ and~#2#1#3}
\Crefmultiformat{subsection}{\S\S\,#2#1#3}{ and~#2#1#3}{, #2#1#3}{ and~#2#1#3}
\crefname{appendix}{appendix}{appendices}
\Crefname{appendix}{Appendix}{Appendices}
\crefname{subappendix}{appendix}{appendices}
\Crefname{subappendix}{Appendix}{Appendices}
\crefname{figure}{figure}{figures}
\Crefname{figure}{Figure}{Figures}
\crefname{table}{table}{tables}
\Crefname{table}{Table}{Tables}
\crefname{theorem}{Theorem}{Theorems}
\Crefname{theorem}{Theorem}{Theorems}
\crefname{proposition}{Proposition}{Propositions}
\Crefname{proposition}{Proposition}{Propositions}
\crefname{lemma}{Lemma}{Lemmas}
\Crefname{lemma}{Lemma}{Lemmas}
\crefname{corollary}{Corollary}{Corollaries}
\Crefname{corollary}{Corollary}{Corollaries}
\crefname{definition}{Definition}{Definitions}
\Crefname{definition}{Definition}{Definitions}
\crefname{remark}{Remark}{Remarks}
\Crefname{remark}{Remark}{Remarks}
\crefname{example}{Example}{Examples}
\Crefname{example}{Example}{Examples}
\crefformat{equation}{(#2#1#3)}
\crefrangeformat{equation}{(#3#1#4)--(#5#2#6)}
\crefmultiformat{equation}{(#2#1#3)}{ and~(#2#1#3)}{, (#2#1#3)}{ and~(#2#1#3)}
\Crefformat{equation}{Equation~(#2#1#3)}
\Crefmultiformat{equation}{Equations~(#2#1#3)}{ and~(#2#1#3)}{, (#2#1#3)}{ and~(#2#1#3)}

\DeclareRobustCommand{\lean}[1]{{\fontsize{8}{9.5}\selectfont\nolinkurl{#1}}}
\DeclareRobustCommand{\leanp}[1]{{\fontsize{8}{9.5}\selectfont\texttt{#1}}}
\newcommand{\R}{\mathbb R}
\newcommand{\E}{\mathbb E}
\newcommand{\Prob}{\mathbb P}
\newcommand{\dd}{\,\mathrm{d}}
\newcommand{\del}{\delta_\ell}
\newcommand{\abs}[1]{\lvert #1\rvert}
\newcommand{\bigabs}[1]{\bigl\lvert #1\bigr\rvert}
\newcommand{\tstar}{t_*}
\newcommand{\fig}[1]{\centering\includegraphics[width=\textwidth]{figures/#1}}
\providecommand{\moduletablestyle}{\small\renewcommand{\arraystretch}{1.12}}
\providecommand{\doi}[1]{\begingroup\urlstyle{tt}doi:\,\href{https://doi.org/#1}{\nolinkurl{#1}}\endgroup}

\numberwithin{equation}{section}
\makeatletter
\renewcommand\section{\@startsection{section}{1}{\z@}%
  {-3.2ex \@plus -1ex \@minus -.2ex}{1.4ex \@plus .2ex}{\normalfont\large\bfseries}}
\renewcommand\subsection{\@startsection{subsection}{2}{\z@}%
  {-2.6ex \@plus -1ex \@minus -.2ex}{1ex \@plus .2ex}{\normalfont\normalsize\bfseries}}
\g@addto@macro\UrlBreaks{\do\_}
\makeatother
\newcommand{\backsection}[2][]{\par\addvspace{8pt}{\small\noindent\textbf{#1.}\ #2\par}}

\title{\PaperTitle}
\author{Arash Hamzehloo\\[3pt]
  {\normalsize ETH Zurich}\\[3pt]
  {\normalsize Email: \href{mailto:ahamzehlo@ethz.ch}{\nolinkurl{ahamzehlo@ethz.ch}}}}
\date{}

\begin{document}
\maketitle

\begin{abstract}
\noindent
Kolmogorov's four-fifths law relates the signed third moment of
longitudinal velocity increments to the mean energy flux. We
characterise the one-scale exponents of uniformly bounded centred
increments with signed third moment $-c\ell$ at each dimensionless
separation $0<\ell<1$, for fixed $c>0$. The exponents
$\zeta_p=\lim_{\ell\to0^+}\log S_p(\ell)/\log\ell$ that their absolute
moments $S_p(\ell)$ can have are exactly the concave nondecreasing
functions of $p\ge0$ with $\zeta_0=0$ and $\zeta_3\le1$. Cancellation
between positive and negative increments allows $\zeta_3<1$. For each
such function we construct increments with exact tail probabilities.
Unit-prefactor power laws at every separation, for amplitudes in
$[0,1]$, characterise the Bernstein functions. If events of
probability $O(\ell^\kappa)$ carry at least $a\ell$ of $S_3$ ($a>0$),
then $\zeta_p\le p/3-\kappa(p-3)/3$ for $p>3$. In periodic inviscid Burgers flow from smooth data with
nondegenerate maximum compression, the exponents are $p$ before
breaking and $\min(p,1)$ afterwards. At breaking they are
$\min(p,1+p/3)$, with explicit prefactors and a factor
$\abs{\log\ell}$ at order $3/2$. The flatness $S_4/S_2^2$ then
diverges as $\ell^{-1}$, while the signed third moment is of order
$\ell^2$ and the energy is unchanged. Near a single preshock, fix
$\xi=\ell/\abs{t-\tstar}^{3/2}$, where $\tstar$ is the breaking time.
Then $S_p/\ell^{1+p/3}$ for $p>3/2$ and $\ell S_4/S_2^2$ converge as
$t\to\tstar$, to different functions of $\xi$ on the two sides.
After breaking the signed third moment is asymptotic to
$-\ell\sum_k\abs{J_k}^3$, with $J_k$ the jumps in one period. For piecewise smooth entropy solutions this sum is twelve
times the rate of energy dissipation between shock interactions. All
mathematical results are proved in the Lean~4 proof assistant and
checked by two independent kernels.

\end{abstract}

\section{Introduction}\label{sec:intro}

\subsection{Intermittency and the four-fifths law}

Consider two points a distance $\ell$ apart in a turbulent flow.
Let $\boldsymbol e$ be the unit vector from the first point to the
second. The longitudinal velocity increment is
\[
  \del u=\bigl[\boldsymbol u(\boldsymbol x+\ell\boldsymbol e)
  -\boldsymbol u(\boldsymbol x)\bigr]\cdot\boldsymbol e .
\]
Its absolute moments are the structure functions
$S_p(\ell)=\langle\abs{\del u}^p\rangle$, where the angle brackets
denote an average \citep{frisch}. For finite positive moments, the
share of $S_p$ from increments of magnitude at least $a>0$ is
nondecreasing in $p$.

In the inertial range, between the scales of energy injection and
viscous dissipation, measured structure functions follow approximate
power laws $S_p(\ell)\propto\ell^{\zeta_p}$. Let $\varepsilon$ be
the mean rate of energy dissipation per unit mass. In Kolmogorov's
1941 similarity hypothesis the distribution of
$\del u/(\varepsilon\ell)^{1/3}$ is independent of $\ell$ in this
range \citep{k41a,frisch}. The predicted exponents are
$\zeta_p=p/3$.

Measurements since \citet{anselmet} show that the high-order
exponents fall increasingly below $p/3$ \citep{sa97}. In direct
numerical simulations of isotropic turbulence, \citet{dns} find that
$\zeta_2$ approaches $0.72$ as the Reynolds number increases.
They also report evidence for saturation of the transverse exponents
at high orders. Hot-wire measurements in shear layers extend to
order fourteen \citep{exp}. They suggest that the even-order
longitudinal exponents saturate near $2.2$ from about order twelve.

The departure of $\zeta_p$ from $p/3$ is called anomalous scaling.
One consequence concerns the flatness $S_4/S_2^2$, the fourth moment
normalised by the square of the second moment.
If $\zeta_4<2\zeta_2$, the flatness diverges as $\ell\to0$.
This growth of flatness towards small separations is a measure of
intermittency.

The relative frequency of intense fluctuations matters in
applications. Rare regions of turbulent flow can govern the
collision rate of fast-sedimenting droplets \citep{drops}.
Intermittent inflows also affect the frequency of extreme loads on
wind turbines \citep{wind}. For such applications, a model that
reproduces the second-order statistics needs a further test of its
predictions for large increments.

An exact relation between increments and energy transfer provides
a starting point for the theory of intermittency. In statistically
stationary, homogeneous and isotropic three-dimensional turbulence,
energy passes from large to small scales at the mean rate
$\varepsilon$. In the inertial-range limit the four-fifths law of
\citet{k41c} gives
\[
  \langle(\del u)^3\rangle=-\tfrac45\,\varepsilon\,\ell .
\]
Positive and negative increments contribute with opposite signs.
The third absolute moment $S_3$ can therefore be much larger than
the magnitude of this signed moment.

A second constraint comes from the moments at each separation.
H\"older's inequality makes $\log S_p$ convex in $p$.
In fixed reference units with $0<\ell<1$, division by $\log\ell$
reverses the inequality. The limiting exponents are therefore
concave in $p$ \citep{frisch}. A bound on the velocity, or on each
moment uniformly in $\ell$, also requires the exponents to be
nondecreasing.

These constraints apply to a wide range of models of intermittency.
The log-normal model \citep{k62} and the model of \citet{sl}, for
example, both predict a departure from $p/3$ at high orders.
We determine the full range of exponents consistent with the
four-fifths law and the moment inequalities for bounded increments.
We then follow a Burgers wave from smooth initial data with
nondegenerate maximum compression through the formation of its first
singularity. Its flatness diverges at the
instant of breaking, while its energy still equals its initial value.
A signed third moment proportional to $\ell$ appears only after
breaking.

\subsection{One-scale statistics and the choice of models}
\label{sec:models}

In an experiment, two simultaneous velocity readings at a prescribed
separation give one sample of an increment. Repeated measurements
give its distribution and hence its structure functions at that
separation. A direct numerical simulation permits the same averages
over pairs of spatial points. The four-fifths law also specifies a
moment at each separation.

We therefore first consider one-scale statistics. A real random
variable $X_\ell$ represents the longitudinal increment at each
separation $\ell$. The hypotheses concern the distribution of each
$X_\ell$ separately. This choice isolates the information about
scaling that follows from the signed third moment and the moment
inequalities.

We use a reference length $L$ and a reference velocity $U$ to
express separations and increments in dimensionless units. We
idealise the inertial range by imposing the dimensionless four-fifths
law at every separation below the reference length,
\[
  B_3(\ell)=\E X_\ell^3=-c\ell,\qquad
  c=\frac{4\varepsilon L}{5U^3},\qquad 0<\ell<1 .
\]
Here $\varepsilon$ is the dimensional dissipation rate. We prescribe
$c>0$ and take the increments to have zero mean. We also assume a
common bound on $\abs{X_\ell}$ at all separations, as for a bounded
velocity field. This bound makes every absolute moment finite and
controls the moments of high order uniformly as the separation
decreases.

Experimentally, an exponent is estimated from the slope of a
structure function on logarithmic axes. We define its limiting
counterpart by
\begin{equation}\label{eq:intro-exponent}
  \zeta_p=\lim_{\ell\to0^+}\frac{\log S_p(\ell)}{\log\ell},
  \qquad S_p(\ell)=\E\abs{X_\ell}^{p},\qquad p\ge0 .
\end{equation}
The limit represents an inertial range of unlimited extent. It
describes the overall logarithmic growth of $S_p$ and admits slowly
varying factors, such as powers of $\abs{\log\ell}$. A slope fitted
over a finite range of separations can therefore differ from
$\zeta_p$, even at small separations. We treat exact power laws
separately because many similarity models prescribe them.

In a velocity field, increments at different separations also obey
spatial identities. For a velocity component $u$ along a line,
\[
  \delta_{2\ell}u(x)=\del u(x)+\del u(x+\ell).
\]
Such identities provide an additional test of a family of
distributions. We give an explicit example in \cref{prop:onescale}.
The cascades of \cref{sec:cascade} prescribe how an amplitude changes
from one scale to the next. The Burgers flows of
\cref{sec:burgers,sec:preshock} derive all increments from a single
velocity field.

We next consider random multiplicative cascades. In these models
successive divisions of scale represent the transfer of energy
from large eddies to smaller ones. The refined similarity hypotheses
of \citet{k62} and \citet{obukhov} relate the size of an increment
to the dissipation averaged over a region of size $\ell$.
A product of random multipliers models this average
\citep{mandelbrot,fsn,ms87}. For a fixed ratio between successive
scales, the multiplier distribution determines the predicted exponents
of the log-normal, $\beta$-model and She--Leveque models.

For a dynamical example we use the inviscid Burgers equation
\[
  \partial_tu+\partial_x\bigl(\tfrac12u^2\bigr)=0 .
\]
It is one of the simplest nonlinear equations in which energy
passes to small scales and shocks dissipate energy. A smooth
compression steepens until a singularity first appears at the
breaking time $\tstar$. This allows us to locate the onset of
intermittency in the evolution of a single flow.

The equation describes the steepening of weakly nonlinear
progressive sound waves \citep{hamilton24}. Burgers dynamics also has applications in statistical physics and
cosmology \citep{burg}.
Related equations for the characteristic speed occur in kinematic
models of traffic and flood waves \citep{whitham}.

We study periodic inviscid Burgers flow given by the Hopf--Lax
formula \cref{eq:hopflax}. This variational formula gives the
velocity at a prescribed time, both before and after shocks form.
For an initial potential that is the integral of a bounded velocity,
it gives the entropy solution almost everywhere
\citep{hopf,lax,evans}.

We prescribe a periodic potential. The initial velocity, whose
integral is the potential, then has zero mean. The period is the unit of length, and the structure functions
average the increments over one period. With shocks present, the
signed third moment is asymptotic to $-\ell$ times the sum of the cubed
jump magnitudes in one period. This is the Burgers counterpart of the
four-fifths law.

The Burgers flow also separates two effects that enter the one-scale
analysis. At a nondegenerate breaking time, large increments make the
flatness diverge, while the signed third moment is of order $\ell^2$
and the flux bound fails. After breaking, consider a shock of strength
$J_0$ and radius $r$ at $x_0$ (\cref{def:shock}). For $0<\ell<r$, the
points $x$ with $x<x_0<x+\ell$ form an interval of length $\ell$, and
there $\del u\le-J_0$. In the terms of \cref{sec:events}, these are
rare events with $\kappa=1$ that contribute at least $J_0^3\ell$ to
$S_3$. \Cref{prop:concentration} with $\kappa=1$ then gives
$\zeta_p\le1$ for $p\ge3$, and the shocks attain this value
(\cref{thm:shock}).

\subsection{Main findings}\label{sec:findings}

The one-scale problem has an exact characterisation. For each fixed
$c>0$, the possible exponents of uniformly bounded centred
increments with $B_3(\ell)=-c\ell$ are precisely the functions
$\zeta$ on $[0,\infty)$ that satisfy
\[
  \zeta\ \text{concave and nondecreasing},\qquad
  \zeta_0=0,\qquad \zeta_3\le1 .
\]
We prove necessity and construct increments for every such function
(\cref{thm:constraints,thm:realisation,cor:char}).
The additional bound $S_3(\ell)=O(\ell)$ gives $\zeta_3=1$.
For $\zeta_3<1$ the constructed families have
$S_3(\ell)/(c\ell)\to\infty$ despite the exact signed law, because
positive and negative increments cancel in $B_3$.

At fixed $c$, the same signed third-moment law admits the Kolmogorov
and She--Leveque exponents (\cref{cor:two}). The flatness of the constructed Kolmogorov family
equals $3/2$ at every separation. That of the She--Leveque family
diverges. Even with $\zeta_2=0.72$ and $\zeta_3=1$, every value of
$\zeta_6$ in $[1,1.84]$ occurs at the same $c$
(\cref{rem:numbers}). Measurements at higher orders can therefore
distinguish models that agree on the signed third moment and the
second-order exponent.

\begin{figure}[t]
\fig{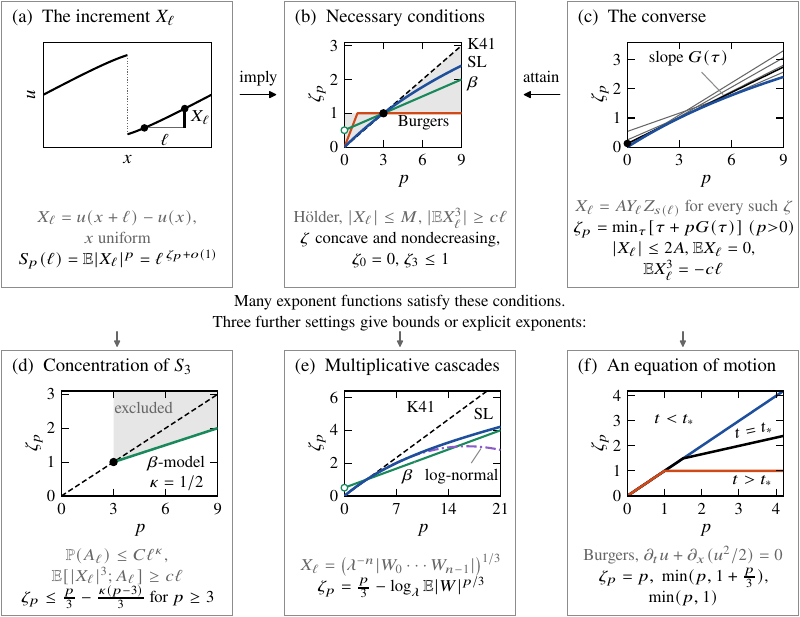}
\caption{Structure-function exponents and the statistics that
constrain them. (a) An increment over a separation $\ell$ in a
profile with a shock. (b) Necessary conditions from
\cref{thm:constraints}. For nondecreasing exponents with
$\zeta_3=1$, the shaded region gives the bounds in \cref{eq:bowtie}.
The curves show the Kolmogorov (K41, dashed), She--Leveque (SL),
$\beta$-model ($D=2.5$) and Burgers exponents. The open circle marks
the limit as $p\to0^+$ for the $\beta$-model. (c) Supporting lines
of the SL exponents, with intercept $\tau$ and slope $G(\tau)$.
The lower envelope of all supporting lines gives $\zeta_p$ for
$p>0$. These lines determine
the amplitude in \cref{thm:realisation}. (d) The region excluded
when events of probability at most $C\ell^{1/2}$ contribute at least
$c\ell$ to $S_3$ (\cref{prop:concentration}). (e) Exponents for
three cascade models with independent, identically distributed
multipliers, $D=2.5$ and $\mu=0.2$, compared with K41
(\cref{thm:models}). (f) Exponents in periodic Burgers flow before,
at and after a nondegenerate breaking time
(\cref{thm:transition,thm:preshock}). The curves follow from
explicit formulae.}
\label{fig:overview}
\end{figure}

The construction also specifies how often large amplitudes occur.
It writes the increment as $X_\ell=AY_\ell Z_{s(\ell)}$, where
$A=(c/2)^{1/3}$ and $s(\ell)=\ell/\E Y_\ell^3$. The sign factor
$Z_{s(\ell)}$ takes values in $\{-2,-1,1,2\}$, and the amplitude
$Y_\ell\in[0,1]$ is independent of it. For every $h\ge0$,
\[
  \Prob(Y_\ell\ge\ell^h)=\ell^{C(h)},\qquad
  C(h)=\sup_{q\ge0}(\zeta_q-qh).
\]

The probability exponent $C(h)$ is the counterpart of the
codimension in the multifractal model. The relation
$\zeta_p=\min_{h\ge0}(ph+C(h))$ holds exactly for $p>0$
(\cref{prop:tail}). For the She--Leveque exponents, $Y_\ell$ attains
its maximum $\ell^{1/9}$ with probability $\ell^2$. Since
$\abs{Z_{s(\ell)}}=2$ with probability $1/3$ and $\abs{Z_{s(\ell)}}=1$
otherwise, these probabilities also give the exact distribution of
$\abs{X_\ell}$.

Exact power laws impose further conditions. Suppose that the
absolute moments follow exact power laws at two distinct separations,
with the same prefactor at both for each $p>0$. Then the exponent
function is real-analytic on $(0,\infty)$ (\cref{prop:analytic}). For amplitudes in $[0,1]$, exact power laws
with unit prefactors at every separation characterise the Bernstein
functions (\cref{prop:bernstein}). These functions admit a
multiplicative representation in which a change of scale can be
divided into arbitrarily many independent steps.

The concentration of the third absolute moment gives a quantitative
restriction on intermittency. Suppose that events of probability
$O(\ell^\kappa)$ contribute at least $a\ell$ to $S_3$, with $a>0$.
Then
\[
  \zeta_p\le\frac p3-\frac{\kappa(p-3)}3\qquad(p\ge3)
\]
whenever the exponents exist (\cref{prop:concentration}).
For bounded increments $\kappa\le1$. For $0\le\kappa\le1$ the bound
is attained and equals the $\beta$-model prediction for active
regions of dimension $3-\kappa$.

In a cascade with independent identically distributed multipliers,
the scale ratio and the multiplier distribution determine the
exponents (\cref{thm:cascade}). This holds at each order for which
the corresponding moment of the multiplier is finite and positive. Three choices of distribution
recover the classical models (\cref{thm:models}). Among the
log-normal exponent functions, bounded increments admit only
Kolmogorov's case (\cref{prop:k62}).

In periodic Burgers flow let $m>0$ be the maximum compression of
the initial velocity $u_0$, that is, $m=-\min u_0'$ for smooth $u_0$.
For smooth nonconstant periodic initial potentials the breaking time
is $\tstar=1/m$. At each fixed time
before breaking, $\zeta_p=p$. After breaking, shocks give
$\zeta_p=\min(p,1)$ (\cref{thm:transition}).

For $p>1$ the jumps determine the leading coefficient of $S_p$. The signed third moment
is asymptotic to $-12\varepsilon\ell$, where $12\varepsilon$ is the
sum of the cubed jump magnitudes in one period (\cref{prop:jumps}).
For a piecewise smooth entropy solution, $\varepsilon$ is the rate at
which the shocks dissipate energy in one period, between shock
interactions.

At breaking, the distribution of maximum compression in the initial
profile matters. If $u_0'=-m$ throughout an interval of positive
length, a shock is already present at $\tstar$
(\cref{prop:degenerate}). Suppose instead that
each minimum of $u_0'$ is nondegenerate. The velocity then has a
continuous cube-root singularity, or preshock, at each point of
breaking (\cref{lem:preshock}). We obtain
\[
  \zeta_p=\min(p,1+p/3)
\]
with explicit limiting prefactors and an additional factor
$\abs{\log\ell}$ at $p=3/2$ (\cref{thm:preshock}).

At a nondegenerate breaking time the flatness grows as $\ell^{-1}$,
while the signed third moment has order $\ell^2$ and the energy still
equals its initial value. We call increments intermittent when their
flatness diverges as $\ell\to0$. In this sense the increments are
intermittent at the instant of breaking, before any energy has been
dissipated. At this instant the fraction of the period on which
$u_x<-g$ is asymptotic to a positive constant times $g^{-3/2}$
(\cref{prop:gradients}).

At fixed separation the structure functions are continuous in time
at a nondegenerate breaking time, while the limiting exponents of
orders $p>1$ change discontinuously (\cref{prop:continuity}). For
$p>3/2$ the value at breaking differs from both one-sided limits.

Near a single nondegenerate preshock, fix
$\xi=\ell/\abs{t-\tstar}^{3/2}$. For $p>3/2$, $S_p/\ell^{1+p/3}$ and
$\ell S_4/S_2^2$ then converge to functions of $\xi$ on each side of
breaking (\cref{thm:similarity,cor:simflat}). Their limits as
$\xi\to\infty$ are the values at breaking. As $\xi\to0$, the
limiting ratio for $\ell S_4/S_2^2$ is asymptotic to a multiple of
$\xi$ before breaking, as for a smooth velocity. After breaking it
tends to one, as for an isolated jump.

\Cref{fig:overview} illustrates the main results, and
\cref{tab:results} lists their hypotheses and conclusions.

\begin{table}[t]
\caption{Scaling exponents and third moments for one-scale
statistics, multiplicative cascades and periodic inviscid Burgers
flow. The exponents are defined by \cref{eq:intro-exponent}.
The constants $a$, $c$ and $K$ are positive, and
$\E[V;A]=\E[V\mathbf 1_A]$ is the expectation of $V$ restricted to
the event $A$. Each row gives
sufficient hypotheses, and several results hold more generally. The
Burgers results use a unit spatial period and a Hopf--Lax selection
that respects the period. In these rows $u_0=\psi'$ for a bounded
periodic potential $\psi$, $u_0(b)-u_0(a)\ge-m(b-a)$ for $a\le b$, and
$u_0'(y_0)=-m<0$ at some $y_0$, so that $\tstar=1/m$.}
\label{tab:results}
\centering\small
\setlength{\tabcolsep}{3pt}
\renewcommand{\arraystretch}{1.22}
\begin{tabular}{@{}>{\raggedright\arraybackslash}p{.29\linewidth}
  >{\raggedright\arraybackslash}p{.47\linewidth}
  >{\raggedright\arraybackslash}p{.19\linewidth}@{}}
\toprule
Setting & Result & Reference\\
\midrule
A family with exponents &
$\zeta$ is concave with $\zeta_0=0$. A bound on each $S_p$,
uniform in $\ell$, gives monotonicity. The bound
$\abs{B_3}\ge c\ell$ gives $\zeta_3\le1$. &
\cref{thm:constraints}\\

Uniformly bounded centred increments with $B_3=-c\ell$ &
Every concave nondecreasing $\zeta$ with $\zeta_0=0$ and
$\zeta_3\le1$ occurs for every fixed $c$. &
\cref{thm:realisation,cor:char}\\

Amplitude $Y_\ell$ in the construction &
$\Prob(Y_\ell\ge\ell^h)=\ell^{C(h)}$ for $h\ge0$.
For $p>0$, $\zeta_p=\min_{h\ge0}(ph+C(h))$. &
\cref{prop:tail}\\

Exact amplitude moments with unit prefactors, at every $0<\ell<1$
and $p>0$ &
For $0\le Y_\ell\le1$, the possible exponents are precisely
the Bernstein functions on $(0,\infty)$. &
\cref{prop:bernstein}\\

Events $A_\ell$ with
$\Prob(A_\ell)\le K\ell^\kappa$ and
$\E[\abs{X_\ell}^3;A_\ell]\ge a\ell$; $p\ge3$ and
$S_p$ with exponent $\zeta_p$ &
$\zeta_p\le p/3-\kappa(p-3)/3$ for $p\ge3$.
The bound is sharp for $0\le\kappa\le1$. &
\cref{prop:concentration}\\

Cascade amplitude \cref{eq:cascade} with independent multipliers of
common law $W$ and scale ratio $\lambda>1$ &
$\zeta_p=p/3-\log_\lambda\E\abs{W}^{p/3}$ whenever
$0<\E\abs{W}^{p/3}<\infty$. &
\cref{thm:cascade}\\

\midrule
Lipschitz $u_0$, $0<t<\tstar$ &
$\zeta_p=p$. The flatness stays bounded as $\ell\to0$. &
\cref{thm:early}\\

Lipschitz $u_0$, $t>\tstar$ &
$\zeta_p=\min(p,1)$. The flatness diverges as $\ell\to0$. &
\cref{thm:transition,thm:shock}\\

Velocity jumps $J_k$ in one period, with shocks present &
$S_p/\ell\to\sum_k\abs{J_k}^p$ for $p>1$.
Also $B_3\sim-12\varepsilon\ell$, where
$\varepsilon=\sum_k\abs{J_k}^3/12$. &
\cref{prop:jumps}\\

$C^4$ initial potential, nondegenerate preshocks, $t=\tstar$ &
$\zeta_p=\min(p,1+p/3)$, with a logarithm at $p=3/2$.
Also $B_3\sim-K\ell^2$ and the energy equals its initial value. &
\cref{thm:preshock}\\

$C^4$ initial potential, one nondegenerate preshock per period,
$p>3/2$, $\theta=t-\tstar\to0^\pm$ &
For $\ell=\xi\abs{\theta}^{3/2}$ with fixed $\xi>0$,
$S_p(\ell,t)/\ell^{1+p/3}\to\Phi_p^\pm(\xi)$.
Also $\ell S_4/S_2^2\to R^\pm(\xi)$. &
\cref{thm:similarity,cor:simflat}\\
\bottomrule
\end{tabular}
\end{table}

We proved every numbered result in Lean~4 \citep{lean4} with the
Mathlib library \citep{mathlib}. The formal proofs also cover the
mathematical statements of the running text, the examples, the remarks
and the figure captions, which \cref{app:map} lists. A kernel checks each
inference in a formal proof against the rules of the logic.
The Lean kernel and nanoda, an independent implementation of the
kernel \citep{nanoda}, checked the proofs.
\Cref{app:map,app:lean,sec:formal} give the correspondence with the
mathematical statements and describe the checks.

\subsection{Relation to earlier work}\label{sec:earlier}

The relation between moment inequalities and anomalous scaling has
a long history. For passive-scalar increments, \citet{kraichnan97}
emphasised that the moments at each separation must belong to one
probability distribution. This requirement motivates the
construction in \cref{thm:realisation}. It supplies a distribution
at every separation for each exponent function in \cref{cor:char}.

For the even orders considered by \citet{dat21,dat}, H\"older's
inequality gives the three-point relation
\begin{equation}\label{eq:dat}
  (p_3-p_1)\zeta_{2p_2}\ge
  (p_3-p_2)\zeta_{2p_1}+(p_2-p_1)\zeta_{2p_3}
  \qquad(0\le p_1<p_2<p_3).
\end{equation}
This is concavity. \Citet{kopyev21} analyse the earlier argument
for linearity. The She--Leveque family of \cref{cor:two} satisfies
\cref{eq:dat} strictly and obeys the four-fifths law at every
separation. Thus the moment inequalities admit anomalous scaling
even with an exact signed third-moment law.

\Citet{hpzz25} also consider the forced Navier--Stokes solutions of
\citet{forced}, with uniform bounds in $L^3(0,1;C^\alpha)$ and
$L^\infty(0,1;L^\infty)$ for some $0<\alpha<1/3$. For the
time-integrated third absolute moment of the vector increments, they
show that two scaling exponents lie between $3\alpha$ and one. The
separations are bounded below by a power of the viscosity. The upper
bound is the counterpart of $\zeta_3\le1$ in \cref{thm:constraints}.
Our results concern one-scale statistics at all orders $p\ge0$, and
\cref{thm:realisation} supplies the converse.

The multifractal model associates an increment of size $\ell^h$
with a set of dimension $D(h)$
\citep{pf85,bppv84,frisch}. The fraction of space associated with
this set has order $\ell^{3-D(h)}$. A steepest-descent estimate
then gives $\zeta_p=\inf_h(ph+3-D(h))$. Our construction gives an
exact cumulative probability and a corresponding minimum formula
for the amplitude.

Several authors have studied the inverse problem of prescribing
scaling in a spatial field. \Citet{jaffard00} and
\citet{besovI,besov} study functions with a prescribed singularity
spectrum. \Citet{barral} constructs measures and functions with
prescribed scaling functions, and \citet{bacrymuzy} construct
processes with log-infinitely divisible scaling laws.
\Citet{vol} use finite sums of powers to approximate concave
exponents with a field at each scale.

A related question concerns the sign of the third moment.
\Citet{skew} construct a stationary random field on the line with
quadratic exponents over a range of orders. For their turbulence
parameters, the signed third moment is asymptotic to $-c\ell$ under a
sign condition for which they give numerical evidence. For one-scale statistics we prescribe the
coefficient $c$ in advance and impose the signed law exactly.
This yields the characterisation for all real orders $p\ge0$.

In Burgers flow the exponents $\min(p,1)$ and their origin in
ramps and shocks are classical \citep{preshock,burg}.
\Citet{eve00} derived structure-function scaling for the forced
equation in the inviscid limit. For generalised Burgers turbulence,
\citet{borit,boritgafa} obtained two-sided estimates uniform in the
viscosity, with averages over time or over time and the ensemble.
\Citet{bk,kuksin24} review these estimates.

\Citet{ff83} analysed the cube-root preshock and obtained a
$k^{-4/3}$ decay of the Fourier amplitude with wavenumber $k$.
\Citet{pelinovsky13} found the corresponding $k^{-8/3}$ energy
spectrum for breaking Riemann waves.

For periodic Hopf--Lax flow with nondegenerate maximum compression,
we determine the leading behaviour at breaking of the absolute moments
of every positive order. This includes their
limiting prefactors and the logarithm at the critical order $3/2$. The
prefactors distinguish the contribution of ordinary velocity gradients
from that of the preshocks. The cubic normal form of \citet{ff83}
also yields similarity functions for the structure functions near the
breaking time. These functions connect the exponents at breaking with
those before and after it.

\Cref{sec:setting} derives the moment inequalities and their
consequences for the exponents. \Cref{sec:real} proves the converse
and treats exact power laws. \Cref{sec:events,sec:cascade} examine
large increments and random multiplicative cascades.
\Cref{sec:burgers} treats Burgers flow before and after breaking,
and \cref{sec:preshock} treats the breaking time itself.
\Cref{sec:discussion} discusses the implications for measurements
and models.

The appendices start with the longer proofs. \Cref{app:map} lists
the Lean declarations for the numbered results, and \cref{app:lean}
reproduces selected formal statements. \Cref{sec:formal} describes
the formal verification.

\section{Scaling exponents and moment inequalities}\label{sec:setting}

Throughout, $\log$ is the natural logarithm, and ``for small $\ell$''
means ``for all $\ell$ in some interval $(0,\ell_0)$''. For functions
that may vanish or take negative values we use the conventions
$\log0=0$ and $\log x=\log\abs{x}$ for $x<0$, which are those of the
Mathlib library (\cref{sec:encoding}). The quotients below are then
defined for every real function, and the results state positivity
where they need it.

\subsection{Scaling exponents}

\begin{definition}\label{def:exponent}
A function $f\colon(0,\infty)\to\R$ has \emph{scaling exponent}
$a\in\R$ if
\[
  \lim_{\ell\to0^+}\frac{\log f(\ell)}{\log\ell}=a .
\]
\end{definition}

For a function that is positive for small $\ell$, the definition says
that $f(\ell)=\ell^{a+o(1)}$ as $\ell\to0$. The function is then
$\ell^{a}$ times a factor whose logarithm is small compared with
$\abs{\log\ell}$. This factor may be a constant, a power of
$\abs{\log\ell}$ or a function that oscillates between two positive
bounds. The definition admits all these forms of scale dependence.

The exponent describes the overall logarithmic growth of $f$. The
examples of \cref{sec:practice} show how slopes estimated over a
finite range of separations depend on that range.

The following rules are used throughout.

\begin{lemma}\label{lem:calculus}
Let $f$ and $g$ have scaling exponents $a$ and $b$.
\begin{enumerate}
\item[\textup{(i)}] The exponent of $f$ is unique, and
  $\ell\mapsto\ell^{a}$ has exponent $a$.
\item[\textup{(ii)}] If $f$ and $g$ are nonzero for small $\ell$,
  then $fg$ and $f/g$ have exponents $a+b$ and $a-b$. If $f>0$ for
  small $\ell$ and $r\in\R$, then $f^{r}$ has exponent $ra$.
\item[\textup{(iii)}] If $0<f\le Cg$ for small $\ell$ and some
  $C>0$, then $b\le a$. If $0\le f\le C$ for small $\ell$, then
  $a\ge0$.
\item[\textup{(iv)}] If $a<0$ and $f\ge0$ for small $\ell$, then
  $f(\ell)\to\infty$ as $\ell\to0^+$.
\item[\textup{(v)}] If $c\,\ell^{e}\le h(\ell)\le
  C\,(1+\abs{\log\ell})\,\ell^{e}$ for small $\ell$, with $c>0$,
  then $h$ has exponent $e$.
\item[\textup{(vi)}] For a nonempty finite family of weights $w_i>0$
  and reals $e_i$, the sum $\sum_i w_i\ell^{e_i}$ has exponent
  $\min_i e_i$.
\end{enumerate}
\end{lemma}

The proof is in \cref{app:setting}.

\subsection{Increments at each separation}

\begin{definition}\label{def:family}
Let $X=(X_\ell)_{\ell>0}$ be a family of real random variables on a
probability space. Its \emph{structure functions} are
$S_p(\ell)=\E\abs{X_\ell}^{p}$ for real $p\ge0$, with
$\abs{x}^{0}=1$. The family \emph{has exponents}
$\zeta\colon[0,\infty)\to\R$ if two conditions hold for every
$p\ge0$. The moment $\E\abs{X_\ell}^p$ is finite for small $\ell$, in
a range that may depend on $p$. The function $S_p$ has scaling
exponent $\zeta_p$. The family
satisfies a \emph{flux bound} if there is $c>0$ with
\begin{equation}\label{eq:flux}
  \bigabs{\E X_\ell^{3}}\ \ge\ c\,\ell\qquad\text{for small }\ell .
\end{equation}
\end{definition}

In the application $X_\ell$ is the longitudinal velocity increment
over the separation $\ell$, in the limit of vanishing viscosity.
Lengths are in units of $L$ and velocities in units of $U$. From here
on $\varepsilon$ denotes the dissipation rate in these units, that is,
the dimensional rate multiplied by $L/U^3$. In the idealised model we
impose $\E X_\ell^3=-(4/5)\varepsilon\ell$ for $0<\ell<1$. This is
the case of equality in \cref{eq:flux}, with $c=4\varepsilon/5$ and a
definite sign.

The flux bound is weaker. It holds whenever the
magnitude of the signed third moment is at least proportional to
$\ell$, for example when $\E X_\ell^3/\ell$ tends to a nonzero limit.
It also makes $X_\ell$ nonzero with positive probability. For bounded
increments it therefore gives $S_p(\ell)>0$ for every $p\ge0$ at
small separations.

\Cref{def:family} involves only the distribution of each $X_\ell$, and
it relates no $X_\ell$ to an $X_{\ell'}$ with $\ell'\ne\ell$. Repeated
measurements at a set of separations give this information: the
distribution of the increment at each separation, and hence its
signed and absolute moments. Only small $\ell$ matter, so a family given for
$0<\ell<1$ can be extended in any way to larger $\ell$.

\begin{lemma}[inequalities at a fixed separation]\label{lem:fixed}
Let $X$ be a random variable.
\begin{enumerate}
\item[\textup{(a)}] If $p,q\ge0$, $0\le\theta\le1$ and
  $\E\abs{X}^p,\E\abs{X}^q<\infty$, then
  \[
    \E\abs{X}^{\theta p+(1-\theta)q}\le
    (\E\abs{X}^p)^{\theta}(\E\abs{X}^q)^{1-\theta}.
  \]
  In particular
  $(\E\abs{X}^3)^2\le\E\abs{X}^2\,\E\abs{X}^4$.
\item[\textup{(b)}] If $\E X^3=-(4/5)\varepsilon\ell$ with
  $\varepsilon,\ell>0$, then
  $\bigl((4/5)\varepsilon\ell\bigr)^{p/3}\le\E\abs{X}^p$ for every
  $p\ge3$ with $\E\abs{X}^p<\infty$.
\item[\textup{(c)}] If in addition $\abs{X}\le M$ almost surely, then
  $(4/5)\varepsilon\ell\le M^{3-p}\,\E\abs{X}^p$ for $0\le p\le3$.
\end{enumerate}
\end{lemma}

\begin{proof}
Part (a) is trivial for $\theta\in\{0,1\}$ and otherwise is
H\"older's inequality with the conjugate exponents $1/\theta$ and
$1/(1-\theta)$. For (b),
$(4/5)\varepsilon\ell=\abs{\E X^3}\le\E\abs{X}^3\le(\E\abs{X}^p)^{3/p}$
by Jensen's inequality. For (c), $\abs{X}^3\le M^{3-p}\abs{X}^p$.
\end{proof}

\begin{theorem}[necessary conditions]\label{thm:constraints}
Let $X$ have exponents $\zeta$.
\begin{enumerate}
\item[\textup{(a)}] $\zeta_0=0$ and $\zeta$ is concave on
  $[0,\infty)$.
\item[\textup{(b)}] If for every $p\ge0$ the structure function
  $S_p$ is bounded for small $\ell$, then $\zeta$ is nondecreasing
  on $[0,\infty)$. This holds in particular if there is $M$ with
  $\abs{X_\ell}\le M$ almost surely for small $\ell$.
\item[\textup{(c)}] If the flux bound \cref{eq:flux} holds, then
  $\zeta_3\le1$. If moreover $S_3(\ell)\le C\ell$ for small $\ell$,
  then $\zeta_3=1$.
\end{enumerate}
\end{theorem}

\begin{proof}
(a) Since $S_0\equiv1$, $\zeta_0=0$. Let $p,q\ge0$,
$\theta\in[0,1]$ and $r=\theta p+(1-\theta)q$. By
\cref{lem:fixed}(a), $\log S_r\le\theta\log S_p+(1-\theta)\log S_q$
for small $\ell$. If $S_r(\ell)=0$ with $r>0$, then $X_\ell=0$ almost
surely and all three logarithms vanish by our convention. Divide by
$\log\ell<0$ and let $\ell\to0$. This gives
$\zeta_r\ge\theta\zeta_p+(1-\theta)\zeta_q$.

(b) If $0\le S_p\le C_p$ for small $\ell$, then $\zeta_p\ge0$ by
\cref{lem:calculus}(iii). A concave function on $[0,\infty)$ that is
bounded below is nondecreasing. Indeed, suppose that
$\zeta_p>\zeta_q$ for some $p<q$. For $r>q$ concavity then gives
$\zeta_r\le\zeta_q-(r-q)(\zeta_p-\zeta_q)/(q-p)$. This bound tends to
$-\infty$ as $r\to\infty$. If $\abs{X_\ell}\le M$ then $S_p\le M^p$.

(c) We have $c\ell\le\abs{\E X_\ell^3}\le S_3(\ell)$. Take logarithms
and divide by $\log\ell<0$ to obtain
$\log S_3(\ell)/\log\ell\le1+\log c/\log\ell$. Hence $\zeta_3\le1$.
The bound $S_3\le C\ell$ gives $\zeta_3\ge1$ in the same way.
\end{proof}

The convention $S_0=1$ gives $\zeta_0=0$, and H\"older's inequality
at each separation gives concavity whenever the exponents exist. Both
hold for the limiting exponents of any flow, measurement or model.

The four-fifths law enters only through order three. It measures the
imbalance between positive and negative increments, while the
absolute third moment measures their combined magnitude. Measurements
of both quantities therefore show how much cancellation occurs at
small separations. A bound on the velocity constrains the highest
orders: it excludes decreasing exponents, such as those of the
log-normal model at high orders.

\subsection{Consequences of concavity}

\begin{definition}\label{def:admissible}
A function $\zeta\colon[0,\infty)\to\R$ is \emph{flux-admissible} if
it is concave with $\zeta_0=0$ and $\zeta_3\le1$, and
\emph{admissible} if it is concave with $\zeta_0=0$ and $\zeta_3=1$.
\end{definition}

Monotonicity is a separate condition, which we state where it is
used. By \cref{thm:constraints}, the exponents of a family with a flux
bound are flux-admissible. They are admissible if in addition
$S_3(\ell)\le C\ell$. Then $c\ell\le\abs{B_3(\ell)}\le S_3(\ell)\le
C\ell$, so that the absolute third moment scales like the signed
one.

\begin{proposition}\label{prop:convex}
Let $\zeta$ be flux-admissible.
\begin{enumerate}
\item[\textup{(i)}] \emph{Cross-order inequality.} $\zeta_p\le p/3$
  for $p\ge3$, and for $0\le a<3<b$
  \begin{equation}\label{eq:cross}
    \frac{\zeta_a-a/3}{3-a}\ \le\ \frac{b/3-\zeta_b}{b-3}.
  \end{equation}
  In particular $\zeta_p\le p/3-(p-3)(\zeta_2-2/3)$ for $p>3$.
\end{enumerate}
Let $\zeta$ be admissible.
\begin{enumerate}
\item[\textup{(ii)}] \emph{Two-sided bounds.} $\zeta_p\ge p/3$ for
  $0\le p\le3$ and $\zeta_p\le p/3$ for $p\ge3$. If $\zeta$ is
  nondecreasing, then
  \begin{equation}\label{eq:bowtie}
    \min(p/3,1)\ \le\ \zeta_p\ \le\ \max(p/3,1)\qquad(p\ge0),
  \end{equation}
  and for every $p>0$ each bound is attained by a nondecreasing
  admissible function.
\item[\textup{(iii)}] \emph{Equality at one order.} If $\zeta_{p_0}=p_0/3$ for
  some $p_0\in(0,3)$, then $\zeta_p=p/3$ on $[0,3]$. If
  $\zeta_{p_0}=p_0/3$ for some $p_0>3$, then $\zeta_p=p/3$ on
  $[0,p_0]$.
\item[\textup{(iv)}] \emph{Growth of the anomaly.} If
  $\zeta_{p_1}>p_1/3$ for some $p_1\in[0,3]$, then $\zeta_p<p/3$ for
  every $p>3$. If $p_1>3$, then for all $p\ge p_1$
  \[
    \frac p3-\zeta_p\ \ge\ \frac{p-3}{p_1-3}\Bigl(\frac{p_1}3-\zeta_{p_1}\Bigr).
  \]
\item[\textup{(v)}] \emph{Saturation.} If $\zeta$ is nondecreasing
  and $\zeta_b\le c\le\zeta_a$ for some $0\le a<b$, then $\zeta_p=c$
  for all $p\ge a$.
\end{enumerate}
\end{proposition}

\begin{figure}[t]
\fig{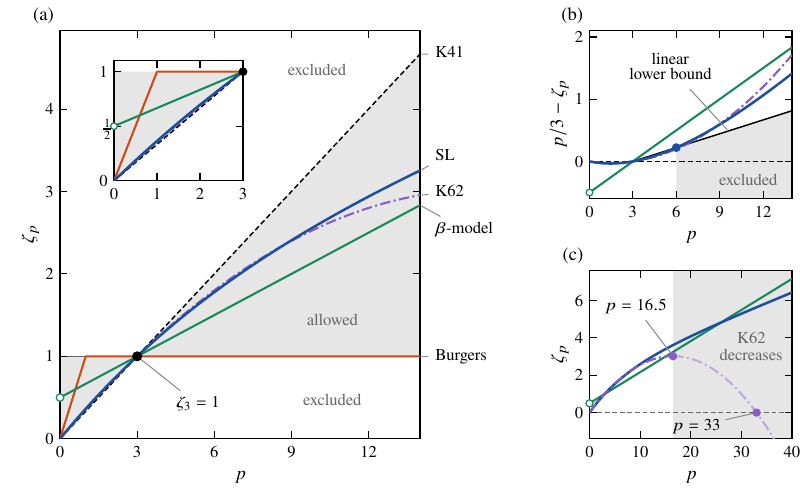}
\caption{Constraints on the exponents. (a) The $(p,\zeta_p)$ plane.
The shaded region gives the allowed values \cref{eq:bowtie} for
nondecreasing admissible exponents at each order $p>0$. At
every fixed $p>0$, some nondecreasing admissible function attains each
bound. The dashed line is Kolmogorov's $p/3$ (K41). The other curves
show the She--Leveque (SL), log-normal (K62) \citep{k62}, $\beta$-model
and Burgers exponents. We use $\mu=0.2$ for K62 and $D=2.5$ for the
$\beta$-model. The Burgers exponents are $\min(p,1)$. The open circle
marks the limit $3-D$ of the $\beta$-model exponents as $p\to0^+$. The
inset magnifies $0\le p\le3$, where the bounds change sides. (b) The
anomaly $p/3-\zeta_p$ of the SL, K62 and $\beta$-model exponents,
coloured as in (a). The dashed line marks zero anomaly. The dot
fixes $\zeta_6$ at its SL value. For $p\ge6$, the black ray is the
lower bound of \cref{prop:convex}(iv) on the anomaly for this value of
$\zeta_6$. The shaded region is excluded. The other models are shown for comparison.
(c) Higher orders. For $\mu=0.2$, the log-normal exponents reach
their maximum at $p=16.5$, decrease beyond it (shaded) and become
negative for $p>33$. Exponents of increments with bounded moments are
nondecreasing (\cref{thm:constraints}(b)), so a family with these
exponents has some structure function that is unbounded as
$\ell\to0$. All curves are given by explicit formulae.}
\label{fig:admissible}
\end{figure}

The proof uses the monotonicity of the slopes of chords of a concave
function and is in \cref{app:setting}.
Part (i) needs only $\zeta_3\le1$, while parts (ii)--(iv) use the
equality $\zeta_3=1$. Part (v) uses concavity and monotonicity alone.
\Cref{fig:admissible} shows the bounds together with the model
exponents of \cref{sec:cascade}.

Under the flux bound, a measurement below order three can thus
constrain the contribution of intense fluctuations at much higher
orders. In particular, a
second-order exponent greater than $2/3$ forces every exponent above
order three below $p/3$. At fourth order this gives
$\zeta_4<2\zeta_2$, so the flatness grows towards small separations.
When $\zeta_3=1$, a measured departure below $p/3$ at one order above
three sets a minimum rate of growth of the departure at higher
orders.

\begin{corollary}[growth of the flatness]\label{cor:flatness}
Let $X$ have exponents $\zeta$.
\begin{enumerate}
\item[\textup{(a)}] If $\zeta_4<2\zeta_2$, then
  $S_4(\ell)/S_2(\ell)^2\to\infty$ as $\ell\to0$.
\item[\textup{(b)}] If the flux bound \cref{eq:flux} holds and
  $\zeta_2>2/3$, then $S_4(\ell)/S_2(\ell)^2\to\infty$.
\item[\textup{(c)}] If $0<p<q$, $\zeta_q<(q/p)\zeta_p$ and $S_p$,
  $S_q$ are positive for small $\ell$, then
  $S_q(\ell)/S_p(\ell)^{q/p}\to\infty$.
\end{enumerate}
\end{corollary}

Part (b) follows from (a) and the cross-order inequality, which gives
$\zeta_4\le4/3-(\zeta_2-2/3)<2\zeta_2$ when $\zeta_2>2/3$
(\cref{app:setting}). A second-order exponent above Kolmogorov's value
thus forces the flatness to grow without bound as the separation
decreases. Growth of the flatness is the classical signature of
intermittency.

\begin{remark}\label{rem:numbers}
For every family with exponents and a flux bound, the exponents
satisfy the cross-order inequality \cref{eq:cross}. For
illustration, take $\zeta_2=0.72$, the value approached in the
simulations of \citet{dns}. The cross-order inequality then gives
$\zeta_4\le1.28$, $\zeta_6\le1.84$ and $\zeta_{12}\le3.52$, and
\cref{cor:flatness}(b) gives growth of the flatness without bound.

For bounded increments with $\zeta_2=0.72$ and $\zeta_3=1$, the
possible values of $\zeta_6$ form exactly the interval $[1,1.84]$.
Monotonicity gives $\zeta_6\ge1$. Conversely, let $1\le v\le1.84$.
Join the points $(0,0)$, $(2,0.72)$, $(3,1)$ and $(6,v)$ by straight
lines, and continue the function at the constant value $v$ for
$p\ge6$. The slopes are $0.36$, $0.28$, $(v-1)/3$ and $0$. These slopes are
nonnegative and nonincreasing, so \cref{thm:realisation} gives bounded
increments with these exponents and with $\E X_\ell^3=-c\ell$, for
every $c>0$.

The evidence for high-order saturation in transverse increments
\citep{dns} and longitudinal increments \citep{exp} is compatible with
concavity and monotonicity. If two distinct orders $a<b$ have the
same exponent, concavity and monotonicity give $\zeta_p=\zeta_a$ for
every $p\ge a$ (\cref{prop:convex}(v)). Saturation can also be
approached gradually. The function
$(1-\mathrm{e}^{-p})/(1-\mathrm{e}^{-3})$ is admissible, strictly
increasing and strictly concave, and it tends to
$1/(1-\mathrm{e}^{-3})\approx1.052$ as $p\to\infty$ without reaching
this value. For every $c>0$, \cref{thm:realisation} constructs
bounded increments with these exponents and $\E X_\ell^3=-c\ell$.
\end{remark}

\section{Increments with prescribed exponents}\label{sec:real}

The necessary conditions of \cref{sec:setting} leave a large set of
exponent functions. We now show that this set is exact. For every
concave nondecreasing $\zeta$ with $\zeta_0=0$ and $\zeta_3\le1$ we
construct bounded increments with zero mean, the signed third moment
$-c\ell$ and the exponents $\zeta$. The construction also gives the
probability of large increments in closed form.

\subsection{The characterisation}

\begin{theorem}[increments with prescribed exponents]\label{thm:realisation}
Let $\zeta\colon[0,\infty)\to\R$ be concave and nondecreasing with
$\zeta_0=0$ and $\zeta_3\le1$, and let $c>0$. There is a family
$(X_\ell)_{0<\ell<1}$ of random variables on the unit square with
Lebesgue measure and with exponents $\zeta$. This family satisfies,
for every $\ell\in(0,1)$,
\[
  \abs{X_\ell}\le 2\,(c/2)^{1/3},\qquad \E X_\ell=0,\qquad
  \E X_\ell^{3}=-c\,\ell .
\]
\end{theorem}

\begin{corollary}[characterisation]\label{cor:char}
For a function $\zeta\colon[0,\infty)\to\R$ the following are
equivalent.
\begin{enumerate}
\item[\textup{(i)}] There is a family $X$ of random variables with
  exponents $\zeta$. For this family there are constants $M$ and
  $c>0$ such that, for small $\ell$, $\abs{X_\ell}\le M$ almost
  surely, $\E X_\ell=0$ and $\E X_\ell^3=-c\ell$.
\item[\textup{(ii)}] $\zeta$ is concave and nondecreasing, with
  $\zeta_0=0$ and $\zeta_3\le1$.
\end{enumerate}
\end{corollary}

\begin{proof}
\Cref{thm:constraints} gives (ii) from (i). Conversely,
\cref{thm:realisation} gives (i) from (ii), with
$M=2\,(c/2)^{1/3}$.
\end{proof}

The implication from (i) to (ii) holds on any probability space, and
the family in (i) can always be taken on the unit square. The
condition at order three is an inequality because the third absolute
moment may be much larger than the magnitude of the signed one. For
$\zeta_3<1$ the family of \cref{thm:realisation} has
$\E X_\ell^3=-c\ell$ exactly, while $S_3(\ell)/(c\ell)\to\infty$ as
$\ell\to0$. The condition becomes $\zeta_3=1$ when
$S_3(\ell)=O(\ell)$.

Any measured exponents that extend to a concave nondecreasing
function with $\zeta_0=0$ and $\zeta_3\le1$ are therefore consistent
with the four-fifths law and bounded increments. This includes
exponents that saturate at a finite order. At the same value of $c$,
the Kolmogorov and She--Leveque predictions for $\zeta_6$ are $2$ and
$16/9$. A physical choice between such predictions therefore needs
further information. Moments of higher order and the probabilities of
large increments can distinguish them, and so can the dependence of
the increments across scales and the dynamics.

\begin{corollary}\label{cor:two}
For every $\varepsilon>0$ there are two uniformly bounded families $X$
and $Y$ with zero mean on the unit square such that
\[
  \E X_\ell^3=\E Y_\ell^3=-\tfrac45\,\varepsilon\,\ell
  \qquad(0<\ell<1).
\]
The family $X$ has the Kolmogorov exponents $p/3$, and $Y$ has the
She--Leveque exponents
$\zeta^{\mathrm{SL}}_p=p/9+2\bigl(1-(2/3)^{p/3}\bigr)$. In particular
$2/3=\zeta^{X}_2<\zeta^{Y}_2$.
\end{corollary}

\begin{proof}
Both sets of exponents are concave and nondecreasing and take the
values $0$ at $p=0$ and $1$ at $p=3$, so \cref{thm:realisation}
applies with $c=4\varepsilon/5$. The She--Leveque exponents are
strictly concave and agree with $p/3$ at $p=0$ and $p=3$, so
$\zeta^{\mathrm{SL}}_p>p/3$ for $0<p<3$, in particular at $p=2$.
\end{proof}

The two sets of exponents differ at every order other than $0$ and
$3$, by \cref{prop:convex}(iii). At order six the difference is
exactly $2/9$, since $\zeta^{\mathrm{SL}}_6=16/9$. The same signed
third moment is therefore compatible with different second-order
exponents and different flatness. The constructed Kolmogorov family
has flatness $S_4/S_2^2=3/2$ at every separation. The flatness of the She--Leveque
family grows without bound as $\ell\to0$, by \cref{cor:flatness}.

\begin{figure}[t]
\fig{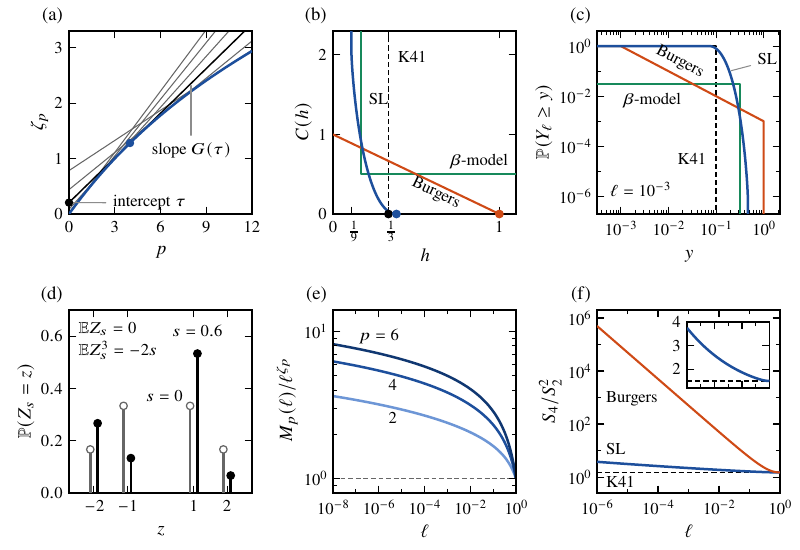}
\caption{The construction of \cref{thm:realisation}. (a) Supporting
lines of the She--Leveque exponents (blue). Each line has intercept
$\tau$ and slope $G(\tau)$, and the exponents are their lower
envelope, $\zeta_p=\min_\tau[\tau+p\,G(\tau)]$. The event of a line has
probability $\ell^{\tau}$, and on it the amplitude is at least
$\ell^{G(\tau)}$. (b) The function
$C(h)=\sup_q(\zeta_q-qh)$ of \cref{prop:tail} for the Kolmogorov
(dashed), She--Leveque and Burgers exponents and for the $\beta$-model
with $D=2.5$. For the Kolmogorov, She--Leveque and $\beta$-model
exponents, a vertical segment marks the smallest $h$ with
$C(h)<\infty$, and $C(h)=\infty$ to its left. For the Burgers
exponents, $C$ is finite for every $h\ge0$. For the $\beta$-model,
$C(h)=3-D=0.5$ for $h\ge1/6$. For the other
exponents, $C$ vanishes to the right of the dots. (c) The tail law
$\Prob(Y_\ell\ge y)=\ell^{C(h)}$, $y=\ell^{h}$, at $\ell=10^{-3}$.
Vertical segments mark jumps of the probability, and where it vanishes
the curve leaves the logarithmic axis. (d) The distribution of the
factor $Z_s$ of \cref{lem:sign} for $s=0$ (grey open circles) and
$s=0.6$ (black filled circles). Both distributions have the support
$\{-2,-1,1,2\}$, and the symbols are displaced horizontally for
visibility.
(e) Compensated amplitude moments $M_p(\ell)/\ell^{\zeta_p}$ of the
constructed She--Leveque increments for $p=2$, $4$ and $6$. The
dashed line marks the value $1$. (f) Flatness of the constructed
Kolmogorov, She--Leveque and Burgers increments, which have the same
$\E X_\ell^3=-c\ell$. The dashed line marks the Kolmogorov value
$3/2$. The inset shows the first two on a linear axis, over the same
range of $\ell$. Panels (e) and (f) use Gauss--Legendre quadrature of
\cref{eq:amplitude}. All other curves are given by explicit
formulae.}
\label{fig:realisation}
\end{figure}

For the family constructed from the Burgers exponents $\min(p,1)$, the
flatness is $(4\ell-\ell^4)/\bigl(2(2\ell-\ell^2)^2\bigr)$, which is
asymptotic to $1/(2\ell)$. Every uniformly bounded family with a flux
bound has flatness $O(\ell^{-1})$. Indeed, if
$\abs{X_\ell}\le M$ and $\abs{\E X_\ell^3}\ge c\ell$, then
$S_4\le M^2S_2$ and $c\ell\le\E\abs{X_\ell}^3\le MS_2$, so that
\begin{equation}\label{eq:flatness-bound}
  \frac{S_4(\ell)}{S_2(\ell)^2}\ \le\ \frac{M^3}{c\,\ell}.
\end{equation}
\Cref{fig:realisation}(f) compares the three families.

\subsection{Construction}

At each positive order, $\zeta$ is the minimum of its supporting
lines. These are the straight lines that touch the graph of $\zeta$
from above. To the line with intercept $\tau$ and slope $h$ we assign
an event of probability $\ell^{\tau}$ on which the amplitude is at
least $\ell^{h}$. Rare events with large amplitudes thus correspond to
lines with large intercepts and small slopes.

For an intercept $\tau\ge0$, define the set of allowed slopes by
\[
  H(\tau)=\bigl\{h\ge0:\ \zeta_q\le\tau+qh\ \text{ for all }q\ge0\bigr\}.
\]
These are the slopes of the lines through $(0,\tau)$ that lie above
the graph of $\zeta$. Let $G(\tau)=\inf H(\tau)$, with
$G(\tau)=+\infty$ when $H(\tau)$ is empty. The set $H(\tau)$ is
closed, contains every number larger than one of its elements, and
grows with $\tau$. Hence $G(\tau)\in H(\tau)$ whenever $H(\tau)$ is
nonempty, and $G$ is nonincreasing.

In this section $u$ denotes a random coordinate, uniform on
$(0,1]$. For $0<\ell<1$ put
$\tau(u)=\log u/\log\ell\ge0$ and
\begin{equation}\label{eq:amplitude}
  Y_\ell(u)=\ell^{\,G(\tau(u))},\qquad\text{with }\ell^{+\infty}=0 .
\end{equation}
Then $0\le Y_\ell\le1$, and $Y_\ell$ is a nonincreasing function of
$u$, hence measurable. Since $u=\ell^{\tau(u)}$, we have
$\Prob(\tau(u)\ge s)=\ell^{s}$ for $s\ge0$. Write $M_p(\ell)=\int_0^1Y_\ell(u)^p\dd u$.

\begin{lemma}[moments of the amplitude]\label{lem:moments}
Let $\zeta$ be concave and nondecreasing on $[0,\infty)$ with
$\zeta_0=0$. For $p>0$ and $0<\ell<1$,
\[
  \ell^{\zeta_p}\ \le\ M_p(\ell)\ \le\
  (1+\zeta_p)\,(1+\abs{\log\ell})\,\ell^{\zeta_p}.
\]
\end{lemma}

The lower bound comes from the supporting line at the order $p$, and
the upper bound from integrating the bound
$Y_\ell^p\le\min(1,\ell^{\zeta_p}/u)$ over $u$ (\cref{app:real}).

\begin{lemma}[a skewed four-point variable]\label{lem:sign}
For $s\in[0,1]$ let $Z_s$ be a random variable that takes the values
$-2$, $2$, $1$, $-1$ with probabilities $(1+s)/6$, $(1-s)/6$,
$(1+s)/3$, $(1-s)/3$. Then
\[
  \E Z_s=0,\qquad \E Z_s^3=-2s,\qquad
  \E\abs{Z_s}^p=\frac{2^p+2}{3}\quad(p\ge0).
\]
\end{lemma}

\begin{proof}
The stated probabilities give $\E Z_s=0$ and $\E Z_s^3=-2s$. Since
$\Prob(\abs{Z_s}=2)=1/3$, the absolute moments do not depend on $s$.
\end{proof}

The factor $Z_s$ carries the sign of the increment. The parameter $s$
controls the imbalance between the signs: the skewness of $Z_s$ is
$-s/\sqrt2$, while its absolute moments do not depend on $s$. This
separates the signed third moment, which the four-fifths law fixes,
from the absolute moments, which define the exponents.

\begin{proof}[Proof of \cref{thm:realisation}]
Let $(u,v)$ be the coordinates on the unit square, so that $u$ and
$v$ are independent and uniform. By \cref{lem:moments} and
$\zeta_3\le1$ we have $M_3(\ell)\ge\ell^{\zeta_3}\ge\ell$, so
$s(\ell)=\ell/M_3(\ell)$ lies in $(0,1]$. Let $Z_{s}(v)$ be a
function of $v$ that has the distribution of the variable of
\cref{lem:sign}, and define
\[
  X_\ell(u,v)=A\,Y_\ell(u)\,Z_{s(\ell)}(v),\qquad A=(c/2)^{1/3}.
\]
Then $\abs{X_\ell}\le2A$. By independence,
$\E X_\ell=A\,M_1(\ell)\,\E Z_{s(\ell)}=0$ and
\[
  \E X_\ell^3=A^3M_3(\ell)\,\bigl(-2s(\ell)\bigr)=-2A^3\ell=-c\,\ell,
  \qquad
  S_p(\ell)=A^p\,M_p(\ell)\,\frac{2^p+2}{3}.
\]
For $p>0$ the bounds of \cref{lem:moments} and
\cref{lem:calculus}(v) show that $S_p$ has exponent $\zeta_p$; for
$p=0$ this is trivial.
\end{proof}

\subsection{The probability of large amplitudes}\label{sec:tail}

For $h\ge0$ let
\[
  C(h)=\sup_{q\ge0}\,(\zeta_q-qh)\in[0,\infty]\qquad(h\ge0).
\]

\begin{proposition}[exact tail law]\label{prop:tail}
Let $\zeta$ be concave and nondecreasing with $\zeta_0=0$. For all
$\ell\in(0,1)$ and $h\ge0$,
\[
  \Prob\bigl(Y_\ell\ge\ell^{h}\bigr)=\ell^{\,C(h)},
\]
with the convention $\ell^{\infty}=0$. Moreover
$\zeta_p=\min_{h\ge0}\bigl(ph+C(h)\bigr)$ for every $p>0$.
\end{proposition}

\begin{proof}
The inequality $Y_\ell(u)\ge\ell^{h}$ is equivalent to
$G(\tau(u))\le h$, hence to $h\in H(\tau(u))$, because $H(\tau)$ is
either empty or a closed half-line with left endpoint $G(\tau)$. By
definition $h\in H(\tau)$ means $\zeta_q-qh\le\tau$ for all $q\ge0$,
that is, $\tau\ge C(h)$. Therefore
$\{Y_\ell\ge\ell^{h}\}=\{\tau(u)\ge C(h)\}$, which has probability
$\ell^{C(h)}$. For the second statement, $ph+C(h)\ge\zeta_p$ for
every $h\ge0$ by the definition of $C$. For the slope $h_p$ of the
supporting line at the order $p$,
$\zeta_q-qh_p\le\zeta_p-ph_p$ for all $q\ge0$. Equality holds at
$q=p$, so $C(h_p)=\zeta_p-ph_p$, and the minimum is attained at
$h_p$.
\end{proof}

In the multifractal model, $D(h)$ is the dimension of the set of
points with H\"older exponent $h$ \citep{pf85,bppv84,frisch}. An
increment of size $\ell^{h}$ has a probability of order
$\ell^{3-D(h)}$, and a steepest-descent estimate gives
$\zeta_p=\inf_h(ph+3-D(h))$. \Cref{prop:tail} is an exact statement of
the same type for the amplitude \cref{eq:amplitude}, in cumulative
form.

The probability that the amplitude is at least $\ell^{h}$ equals
$\ell^{C(h)}$. For every $p>0$, the minimum of $ph+C(h)$ over $h\ge0$
gives $\zeta_p$; this is the concave Legendre transform. Where $C(h)$ is finite, it is
the scaling exponent of this probability, the counterpart of the
codimension $3-D(h)$. The value $C(h)=\infty$ means that the
probability vanishes. Because the law is cumulative, $C$ is
nonincreasing.

For small $\ell$, a smaller $h$ specifies a larger amplitude
threshold. The function $C(h)$ measures how rapidly the fraction of
samples at or above that threshold decreases as the separation
decreases.
For the constructed amplitude, exceedance probabilities at several
separations therefore give $C(h)$ directly, and \cref{prop:tail}
converts them into exponents. For measured increments these
distributions serve as reference models.

The law holds for $Y_\ell$, and it also gives the tail of the
increments. In $\abs{X_\ell}=A\,Y_\ell\abs{Z_{s(\ell)}}$ the two
factors are independent, and $\abs{Z_{s(\ell)}}$ equals $2$ with
probability $1/3$ and $1$ otherwise. Hence
\begin{equation}\label{eq:tail-increment}
  \Prob(\abs{X_\ell}\ge y)=\tfrac23\,\Prob(Y_\ell\ge y/A)
  +\tfrac13\,\Prob\bigl(Y_\ell\ge y/(2A)\bigr)\qquad(y\in\R).
\end{equation}
\Cref{fig:realisation} illustrates four cases.

\begin{example}\label{ex:spectra}
(a) For $\zeta_p=p/3$, $C(h)=0$ for $h\ge1/3$ and $C(h)=\infty$
otherwise, and $Y_\ell=\ell^{1/3}$ almost surely.

(b) For the $\beta$-model with $2\le D\le3$, $\zeta_p=p/3+(3-D)(1-p/3)$ for
$p>0$, one finds $C(h)=3-D$ for $h\ge(D-2)/3$ and $C(h)=\infty$
otherwise: $Y_\ell=\ell^{(D-2)/3}$ with probability $\ell^{3-D}$ and
$Y_\ell=0$ otherwise.

(c) For the Burgers exponents $\min(p,1)$, $C(h)=\max(1-h,0)$ and
$Y_\ell=\min(1,\ell/u)$.

(d) For the She--Leveque exponents, with $a=(2/3)\log(3/2)$,
\[
  C(h)=2\,(1-\sigma+\sigma\log\sigma),\qquad
  \sigma=\frac{h-1/9}{a},\qquad \tfrac19\le h\le\tfrac19+a\approx0.381,
\]
where $0\log0=0$, with $C(h)=\infty$ for $h<1/9$ and $C(h)=0$ for
$h>1/9+a$. The largest amplitudes have $h=1/9$ and probability
exactly $\ell^{2}$. The exponent two is the codimension of filaments
in three dimensions, which is the assumption from which \citet{sl}
started.
\end{example}

In the Burgers case (c) the amplitude is of order one on an event of
probability $\ell$, and $M_1(\ell)=\ell\,(1+\abs{\log\ell})$. The
logarithmic factor in the upper bound of \cref{lem:moments} therefore
occurs.

Logarithmic factors of this kind affect exponents fitted over a finite
range of separations. For the constructed She--Leveque family at
$\ell=10^{-3}$, quadrature gives the local slopes
$\dd\log S_p/\dd\log\ell\approx0.640$, $1.209$ and $1.704$ for $p=2$,
$4$ and $6$. The limiting exponents are approximately $0.696$, $1.280$
and $1.778$
(\cref{fig:realisation}(e)). At second
order the shortfall is about twice the difference between the
She--Leveque and Kolmogorov values. The increments are nevertheless
bounded and satisfy the signed third-moment law exactly.

The size of such corrections depends on the construction: the family of
\cref{prop:bernstein}(b) below has the same exponents and exact power
laws. \Citet{fmmy} analysed logarithmic prefactors in the multifractal
model with the theory of large deviations.

\subsection{Logarithmic limits and exact power laws}\label{sec:exact}

\Cref{cor:char} rests on the definition of the exponents as
logarithmic limits. Exact power laws impose additional conditions. As
\citet{kraichnan97} noted, the prescribed values at each separation
must be the moments of a probability distribution.

\begin{proposition}[exact power laws]\label{prop:analytic}
Let $X$ and $X'$ be random variables, and suppose that there are
numbers $0<\ell<\ell'$ and $A_p>0$ such that
\[
  \E\abs{X}^{p}=A_p\,\ell^{\,\zeta_p}\qquad\text{and}\qquad
  \E\abs{X'}^{p}=A_p\,\ell'^{\,\zeta_p}\qquad\text{for all }p>0 .
\]
Then $p\mapsto\zeta_p$ is real-analytic on $(0,\infty)$.
\end{proposition}

Dividing the two power laws gives
$\zeta_p=\log\bigl(\E\abs{X'}^p/\E\abs{X}^p\bigr)/\log(\ell'/\ell)$.
Each moment is an integral of $\mathrm{e}^{p\log\abs{X}}$ over the
event $X\ne0$. Finiteness at every positive order makes this integral
real-analytic on $(0,\infty)$ (\cref{app:real}).

Exact power laws at two separations, with the same
prefactors, thus make the exponent function analytic. Such a function is differentiable at every positive order, so it has
no corner. If it is constant on an interval of orders of positive
length, it is constant on all of $(0,\infty)$. Logarithmic
limits allow corners and plateaux. \Cref{thm:realisation} supplies
examples, and Burgers flow gives the exponents $\min(p,1)$, with a
corner at $p=1$ (\cref{sec:burgers}). The corner therefore
distinguishes the Burgers exponents from those of exact power laws
with common positive prefactors at two separations.

For prefactors equal to one the exact power laws can be characterised
completely. A Bernstein function is a function
$\zeta\colon(0,\infty)\to[0,\infty)$ that is infinitely
differentiable with $(-1)^{n-1}\zeta^{(n)}\ge0$ for all $n\ge1$
\citep{ssv12}.

\begin{proposition}[unit prefactors]\label{prop:bernstein}
Let $\zeta\colon(0,\infty)\to\R$.
\begin{enumerate}
\item[\textup{(a)}] Consider the requirement that, for every
  $\ell\in(0,1)$, some random variable $Y_\ell$ with values in $[0,1]$
  satisfies $\E Y_\ell^{\,p}=\ell^{\zeta_p}$ for all $p>0$. This
  requirement holds if and only if $\zeta$ is a Bernstein function.
  In that case
  $\Prob(Y_\ell>0)=\ell^{\zeta_{0+}}$, where
  $\zeta_{0+}=\lim_{p\to0^+}\zeta_p$.
\item[\textup{(b)}] If $\zeta$ is a Bernstein function with
  $\zeta_3\le1$ and $c>0$, there is a family $(X_\ell)_{0<\ell<1}$ with
  $\abs{X_\ell}\le2\,(c/2)^{1/3}$, $\E X_\ell=0$,
  $\E X_\ell^3=-c\,\ell$ and
  \[
    \E\abs{X_\ell}^{p}=\Bigl(\frac c2\Bigr)^{p/3}\,\frac{2^p+2}{3}\;
    \ell^{\,\zeta_p}\qquad(p>0,\ 0<\ell<1).
  \]
\end{enumerate}
\end{proposition}

Put $\lambda=\abs{\log\ell}$ and, on the event $Y_\ell>0$,
$T=-\log Y_\ell$. Then
$\ell^{\zeta_p}=\mathrm{e}^{-\lambda\zeta_p}=\E[\mathrm{e}^{-pT};Y_\ell>0]$
in (a), the Laplace transform of a measure of total mass
$\Prob(Y_\ell>0)$. A function $g$ on $(0,\infty)$ is completely
monotone if $(-1)^ng^{(n)}\ge0$ for all $n\ge0$. Since
$0\le Y_\ell\le1$, the exponents in (a) are nonnegative. For a
nonnegative $\zeta$, the function $\mathrm{e}^{-\lambda\zeta}$ is
completely monotone for every $\lambda>0$ exactly when $\zeta$ is a
Bernstein function, and this gives part (a) (\cref{app:real}). Part
(b) adds the sign factor of \cref{lem:sign}.

The Bernstein functions are the functions
$\zeta_p=\alpha+\gamma p+\int_{(0,\infty)}(1-e^{-ps})\,\nu(\dd s)$
with $\alpha,\gamma\ge0$ and a measure $\nu$ that integrates
$\min(1,s)$ \citep{ssv12}. Here $\alpha=\zeta_{0+}$, so
$\ell^{\alpha}$ is the probability that $Y_\ell\ne0$.

For $0<\ell,\ell'<1$, the amplitude $Y_{\ell\ell'}$ has the
distribution of the product of independent variables with the laws of
$Y_\ell$ and $Y_{\ell'}$, as in a multiplicative cascade. With
$\lambda=\abs{\log\ell}$, define the measures
$\mu_\lambda(B)=\Prob(-\log Y_\ell\in B,\ Y_\ell>0)$. In these
logarithmic variables the product rule reads
$\mu_{\lambda+\lambda'}=\mu_\lambda*\mu_{\lambda'}$, with
$\lambda'=\abs{\log\ell'}$ and the star denoting convolution. This
agrees with the relation between scale similarity and infinitely
divisible distributions noted by \citet{novikov94}.

For Kolmogorov scaling, $\gamma=1/3$. The $\beta$-model with
$2\le D\le3$ has $\alpha=3-D$ and $\gamma=(D-2)/3$. For She--Leveque
scaling, $\gamma=1/9$ and $\nu$ is a point mass of weight $2$ at
$\tfrac13\log\tfrac32$. In each case the parameters not listed vanish,
and all three functions are Bernstein functions with $\zeta_3=1$.

For
the She--Leveque exponents, the amplitude
$Y_\ell=\ell^{1/9}(2/3)^{N/3}$, with $N$ a Poisson variable of mean
$2\abs{\log\ell}$, has the properties of (a). It is the continuous
form of the log-Poisson cascade of \citet{dub} and \citet{sw}. Part
(b) then gives bounded increments with zero mean and the signed third
moment $-c\ell$. Their structure functions follow exact power laws
with the She--Leveque exponents at every positive order and every
$0<\ell<1$. The log-normal exponents of \cref{sec:cascade} with
$\mu>0$ fall outside this class. So does every exponent function with
a corner at a positive order.

\subsection{One-scale statistics and velocity fields}\label{sec:onescale}

The hypotheses of \cref{cor:char} concern the distribution of the
increment at each separation. A velocity field imposes further
relations between separations. For example, the increments of any
function $u$ satisfy
$\delta_{2\ell}u(x)=\delta_\ell u(x)+\delta_\ell u(x+\ell)$. The
construction of \cref{thm:realisation} uses common random coordinates
and imposes no such relation. The following proposition shows that
these relations restrict the possible families.

\begin{proposition}[one-scale statistics]\label{prop:onescale}
Let $c>0$, and let $X$ be the explicit family constructed in the proof
of \cref{thm:realisation} for the Kolmogorov exponents $\zeta_p=p/3$. There is no random function $u$
on a probability space such that, for every $x\in\R$ and every
$\ell\in(0,1/2)$, the increment $u(x+\ell)-u(x)$ has the distribution
of $X_\ell$.
\end{proposition}

\begin{proof}
Fix $0<\ell<1/4$, so that $\ell$ and $2\ell$ lie in $(0,1/2)$. For
the Kolmogorov exponents $Y_\ell=\ell^{1/3}$ and $s(\ell)=1$, so
$X_\ell$ takes values in $A\ell^{1/3}\{-2,1\}$, with
$A=(c/2)^{1/3}$. If $u$ existed, the identity above would place
$\delta_{2\ell}u(x)$ almost surely in $A\ell^{1/3}\{-4,-1,2\}$. This
set is disjoint from $A(2\ell)^{1/3}\{-2,1\}$, which contains the
values of $X_{2\ell}$.
\end{proof}

The characterisation of \cref{cor:char} is therefore a statement about
one-scale statistics, that is, about the distribution of the
increment at each separation taken separately. A velocity field imposes
additional constraints on the joint distributions of adjacent
increments, and \cref{prop:onescale} gives an explicit family that
violates them. Which exponent functions remain possible for the
increments of a single random field is a sharper question. The
cascades of \cref{sec:cascade} prescribe the dependence between scales
along a branch, and \cref{sec:burgers,sec:preshock} derive all
increments from a single velocity field.

\section{Large increments and their probabilities}\label{sec:events}

The exponents describe how the moments of each order vary with the
separation. Many models describe intermittency through rare intense
events instead. Examples are the active regions of the $\beta$-model
and the sets of points with a given H\"older exponent in the
multifractal model. An event on which $\abs{X_\ell}\ge\ell^{h}$
contributes at least $\ell^{ph}$ times its probability to $S_p$.
Conversely, a moment estimate bounds the probability of such an
event. This section uses these two inequalities to connect the
exponents with the probabilities of large increments, without any
spatial assumption.

\begin{proposition}[exceedance probabilities]\label{prop:exceed}
Let $p\ge0$ and suppose that $S_p$ is finite for small $\ell$ and has
scaling exponent $\zeta_p$.
\begin{enumerate}
\item[\textup{(a)}] If $\Prob(\abs{X_\ell}\ge\ell^{h})\ge c\,\ell^{F}$
  for small $\ell$, with $c>0$ and real $h$, $F$, then
  $\zeta_p\le ph+F$.
\item[\textup{(b)}] If $p>0$, then for all real $h$ and all
  $\eta>0$, $\Prob(\abs{X_\ell}\ge\ell^{h})\le\ell^{\,\zeta_p-ph-\eta}$
  for small $\ell$.
\end{enumerate}
\end{proposition}

\begin{proof}
Markov's inequality gives
$\ell^{ph}\,\Prob(\abs{X_\ell}\ge\ell^{h})\le S_p(\ell)$. In (a) the
left-hand side is at least $c\,\ell^{ph+F}$, and
\cref{lem:calculus}(iii) applies. In (b), $S_p(\ell)\le\ell^{\zeta_p-\eta}$
for small $\ell$ by the definition of the exponent.
\end{proof}

Part (b) bounds exceedance probabilities without a multifractal
assumption. Suppose that $S_p$ has an exponent for every $p>0$, and
let $C(h)=\sup_{p>0}(\zeta_p-ph)$. Suppose first that $C(h)$ is
finite, and apply part (b) at an order where $\zeta_p-ph$ is close to
$C(h)$. The probability of an increment of size at least $\ell^{h}$
is then at most $\ell^{C(h)-\eta}$ for small $\ell$, for every
$\eta>0$. If
$C(h)$ is infinite, this probability is smaller than every power of
$\ell$.

\Citet{jaffard97}
obtained related upper bounds for the singularity spectrum of
arbitrary functions. For every $\zeta$ that satisfies the hypotheses
of \cref{thm:realisation}, the exponent $C(h)$ is sharp at each
$h\ge0$ with $C(h)<\infty$. Indeed, the family of
\cref{thm:realisation} with $c=2$ has $\abs{X_\ell}\ge Y_\ell$, and
therefore $\Prob(\abs{X_\ell}\ge\ell^{h})\ge\ell^{C(h)}$ by
\cref{prop:tail}.

For an event $A$ we write $\E[V;A]=\E[V\mathbf 1_A]$ for the
expectation of $V$ restricted to $A$.

\begin{proposition}[concentration of the third absolute moment]\label{prop:concentration}
Let $p\ge3$ and suppose that $S_p$ is finite for small $\ell$ and has
scaling exponent $\zeta_p$. If there are events $A_\ell$ and constants
$c,C>0$, $\kappa\in\R$ such that, for small $\ell$,
\[
  \Prob(A_\ell)\le C\,\ell^{\kappa}\qquad\text{and}\qquad
  \E\bigl[\abs{X_\ell}^{3};A_\ell\bigr]\ge c\,\ell ,
\]
then
\[
  \zeta_p\ \le\ \frac p3-\frac{\kappa\,(p-3)}{3}.
\]
\end{proposition}

\begin{proof}
By H\"older's inequality on $A_\ell$,
\[
  \E[\abs{X_\ell}^3;A_\ell]\le S_p(\ell)^{3/p}\,\Prob(A_\ell)^{1-3/p},
\]
so that
\[
  S_p(\ell)\ge(c\ell)^{p/3}(C\ell^{\kappa})^{1-p/3},
\]
where the exponent $1-p/3$ is not positive. \Cref{lem:calculus}(iii) gives
$\zeta_p\le p/3+\kappa(1-p/3)$.
\end{proof}

With $\kappa=3-D$ the bound is the $\beta$-model exponent
$p/3+(3-D)(1-p/3)$. For bounded increments the hypothesis forces
$\kappa\le1$, because $\E[\abs{X_\ell}^3;A_\ell]\le M^3\Prob(A_\ell)$
when $\abs{X_\ell}\le M$. For $0\le\kappa\le1$ the bound is attained.
The $\beta$-model exponents with $D=3-\kappa$ are concave and
nondecreasing, and \cref{thm:realisation} realises them with
$\E X_\ell^3=-c\ell$. By \cref{ex:spectra}(b), the amplitude of this
family equals $\ell^{(1-\kappa)/3}$ on an event of probability
$\ell^{\kappa}$ and vanishes elsewhere, so this event carries the
whole third moment.

For $\kappa>0$, a vanishing fraction of the samples contributes at
least $c\ell$ to the third absolute moment. If also
$S_3(\ell)\le C_3\ell$, these samples carry a fraction of at least
$c/C_3$ of it. A larger $\kappa$ tightens the upper bound on
$\zeta_p$ for $p>3$. By H\"older's inequality on $A_\ell$, these
samples also contribute
$\E[\abs{X_\ell}^p;A_\ell]\ge(c\ell)^{p/3}(C\ell^{\kappa})^{1-p/3}$ to
$S_p$ for $p\ge3$, and this lower bound is nondecreasing in $\kappa$.
In the $\beta$-model,
$\kappa$ is the codimension of the active regions \citep{fsn}. Here
the same restriction on the exponents follows from the increment
statistics alone, without a spatial picture.

For orders below three, a bound on increments outside a rare event
gives a lower bound on the exponents. When $\kappa>0$, the events in
the next proposition become rare as $\ell\to0$.

\begin{proposition}[increments outside rare events]\label{prop:active}
Let $0\le p\le3$. Suppose that there are constants $C_3,C>0$ and
$\kappa,a\in\R$ and events $B_\ell$ such that, for small $\ell$,
$S_3(\ell)\le C_3\ell$, $\Prob(B_\ell)\le C\ell^{\kappa}$ and
$\abs{X_\ell}\le\ell^{1/3+a}$ outside $B_\ell$. If
$S_p$ is positive for small $\ell$ and has scaling exponent
$\zeta_p$, then
\[
  \zeta_p\ \ge\ \frac p3+\min\Bigl(pa,\ \kappa\bigl(1-\frac p3\bigr)\Bigr).
\]
\end{proposition}

\begin{proof}
Split the expectation over $B_\ell$ and its complement, and apply
H\"older's inequality on $B_\ell$. This gives
\[
  S_p(\ell)\le\ell^{p(1/3+a)}+S_3(\ell)^{p/3}\,\Prob(B_\ell)^{1-p/3}
  \le\ell^{p/3+pa}+C_3^{p/3}C^{1-p/3}\,\ell^{p/3+\kappa(1-p/3)}.
\]
By \cref{lem:calculus}(vi) the right-hand side has exponent equal to
the smaller of the two powers, and \cref{lem:calculus}(iii) gives
the claim.
\end{proof}

We next consider finitely many events whose union contains every
nonzero increment. On each event the size of the increment and the
probability of the event satisfy two-sided power bounds. We call these
events amplitude classes.

\begin{theorem}[finitely many amplitude classes]\label{thm:finite}
Let $I$ be a finite nonempty set and let $A_i(\ell)$, $i\in I$, be
events. For each $i$ let $\kappa_i$, $h_i$ be real and $c_i$, $C_i$,
$a_i$, $b_i$ positive. Suppose that, for small $\ell$ and all $i$,
\[
  c_i\,\ell^{\kappa_i}\le\Prob(A_i(\ell))\le C_i\,\ell^{\kappa_i},
  \qquad
  a_i\,\ell^{h_i}\le\abs{X_\ell}\le b_i\,\ell^{h_i}\ \text{ on }A_i(\ell),
\]
and that $X_\ell=0$ outside $\bigcup_iA_i(\ell)$. Then for every $p>0$
the structure function $S_p$ has scaling exponent
\[
  \zeta_p=\min_{i\in I}\,(\kappa_i+p\,h_i).
\]
\end{theorem}

\begin{proof}
For each $i$,
\[
  S_p(\ell)\ge\E[\abs{X_\ell}^p;A_i(\ell)]\ge a_i^pc_i\,\ell^{\kappa_i+ph_i},
\]
and $S_p(\ell)\le\sum_i b_i^pC_i\,\ell^{\kappa_i+ph_i}$. The sum has
exponent $\min_i(\kappa_i+ph_i)$ by \cref{lem:calculus}(vi), and the
two bounds give the same exponent for $S_p$.
\end{proof}

The events may overlap and need not be nested. The formula is the
finite form of $\zeta_p=\inf_h(ph+C(h))$. The Burgers exponent
functions have the algebraic form of a minimum over two classes. The
pairs $(\kappa,h)=(0,1)$ and $(1,0)$ give the exponents $\min(p,1)$
after breaking (\cref{sec:burgers}). Replacing $(1,0)$ by $(1,1/3)$
gives the exponents $\min(p,1+p/3)$ at a nondegenerate preshock
(\cref{sec:preshock}). The first class describes the smooth part of
the velocity, and the second a shock or a preshock.

Each amplitude class contributes a power of $\ell$ set by its
frequency and its typical increment. A change of the dominant class
appears as a change of slope in the exponent function. In the Burgers
sawtooth, most pairs of points lie on a ramp and have increments
proportional to $\ell$. A fraction $\ell$ of the pairs straddle a
shock and have increments of order one. The two contributions
exchange dominance at $p=1$. The sawtooth solution of
\cref{prop:sawtooth} has exactly these two classes: at time $t$ its
increment is $\ell/t$ with probability $1-\ell$ and $-(1-\ell)/t$
with probability $\ell$.

The proof of \cref{thm:finite} gives more than the exponent: each
$S_p$ lies between two constant multiples of $\ell^{\zeta_p}$. At a
nondegenerate preshock the structure function of order $3/2$ carries
the factor $\abs{\log\ell}$ (\cref{thm:preshock}), which lies outside
this two-sided form. \Cref{sec:burgers,sec:preshock} therefore derive the exponents of Burgers flow from the dynamics.

\section{Random multiplicative cascades}\label{sec:cascade}

Multiplicative cascades model the transfer of energy from large
eddies to smaller ones. The refined similarity hypotheses of
\citet{k62} and \citet{obukhov} motivate the scaling
$(\ell\varepsilon_\ell)^{1/3}$ for an increment over the separation
$\ell$. Here $\varepsilon_\ell$ is the dissipation rate averaged over a
cell of size $\ell$. The cascade model represents it by a product of
independent random multipliers, one for each step of scale ratio
$\lambda>1$ \citep{mandelbrot,fsn,ms87}. \Citet{similar} tested the
refined similarity hypothesis against simulation data. \Citet{kp}
established convergence results for the associated random measures,
and \citet{cascade} study the action of multiplicative cascades on
measures.

The cascade is the classical mechanism by which a physical model
produces anomalous exponents. We keep a single branch of such a
cascade, for which the structure functions are exact at every
separation. The variables of this section are therefore amplitudes
along one branch. Their joint distribution prescribes how an amplitude
changes from one scale to the next, and they define no velocity field.
This makes the
link between the law of the multipliers and the exponents explicit.
Let $W_0,W_1,\dots$ be random variables, let
\[
  n(\ell)=\Bigl\lfloor\frac{-\log\ell}{\log\lambda}\Bigr\rfloor
  \qquad(0<\ell\le1)
\]
be the number of cascade steps completed at the scale $\ell$, and
define
\begin{equation}\label{eq:cascade}
  X_\ell=\Bigl(\lambda^{-n(\ell)}\prod_{i<n(\ell)}\abs{W_i}\Bigr)^{1/3}.
\end{equation}

\begin{theorem}[exact structure functions]\label{thm:cascade}
Let $\lambda>1$ and $p\ge0$, and let the $W_i$ be independent with
$\E\abs{W_i}^{p/3}=m\in(0,\infty)$ for all $i$. Then
\[
  S_p(\ell)=\bigl(\lambda^{-p/3}\,m\bigr)^{n(\ell)}\qquad(0<\ell\le1),
\]
and $S_p$ has scaling exponent $p/3-\log m/\log\lambda$. If the $W_i$
are independent with a common distribution such that
$0<\E\abs{W}^{q}<\infty$ for all $q\ge0$, the family
\cref{eq:cascade} has exponents
\begin{equation}\label{eq:cascade-zeta}
  \zeta_p=\frac p3-\log_\lambda\E\abs{W}^{p/3}\qquad(p\ge0).
\end{equation}
\end{theorem}

\begin{proof}
By independence
$\E\prod_{i<n}\abs{W_i}^{p/3}=m^{n}$, which gives the formula for
$S_p$. For $0<\ell<1$,
$\log S_p(\ell)/\log\ell=n(\ell)\log(\lambda^{-p/3}m)/\log\ell$. As
$\ell\to0$, $n(\ell)/\log\ell\to-1/\log\lambda$.
\end{proof}

\begin{figure}[t]
\fig{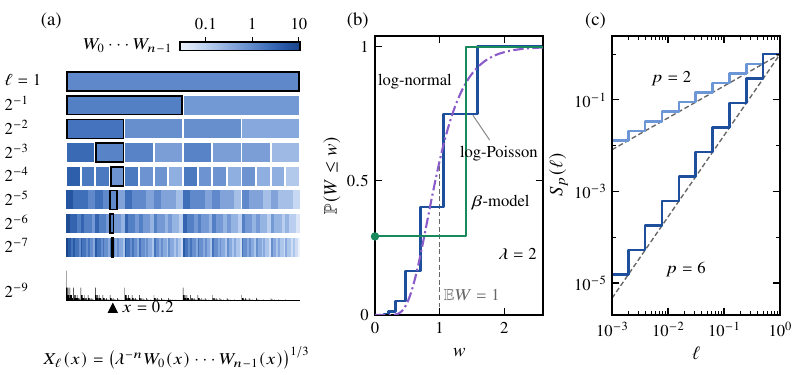}
\caption{Multiplicative cascades. (a) A cascade on the unit interval
with $\lambda=2$. The $(i+1)$-th binary digit of a uniform $x$
determines $W_i(x)$, which equals $1.4$ for the digit $0$ and $0.6$
for the digit $1$. These multipliers are independent and have mean
one. Row $n$, for $n=0,\dots,7$, shows the products
$W_0\cdots W_{n-1}$ on the $2^n$ dyadic cells of generation $n$,
shaded according to the key. The outlined cells form the branch that
contains $x=0.2$, and the bottom row shows the products of generation
$9$ as heights on a linear scale. At $\ell=2^{-n}$ the amplitude at
$x$ is $X_\ell(x)=\bigl(2^{-n}W_0(x)\cdots W_{n-1}(x)\bigr)^{1/3}$, so
a uniformly chosen $x$ selects one branch. (b) Distribution
functions of the three multipliers of \cref{thm:models} for
$\lambda=2$: log-normal with $\mu=0.2$, $\beta$-model with $D=2.5$,
and log-Poisson. All have mean one. (c) The exact structure functions
of the log-Poisson cascade for $p=2$ and $6$,
$S_p(\ell)=\lambda^{-\zeta_p n(\ell)}$, are staircases that touch the power law $\ell^{\zeta_p}$ (dashed) at
$\ell=\lambda^{-n}$. All values follow from explicit formulae.}
\label{fig:cascade}
\end{figure}

For positive multipliers, $\log\E W^{p/3}$ in \cref{eq:cascade-zeta}
is the cumulant generating function of $\log W$, evaluated at $p/3$.
With $\zeta_p=p/3-\log m/\log\lambda$, the formula reads
$S_p(\ell)=\lambda^{-\zeta_p n(\ell)}$. The structure functions are
therefore staircases in $\ell$, constant between consecutive cascade
scales. At $\ell=\lambda^{-n}$ they equal $\ell^{\zeta_p}$ exactly,
and the compensated function $S_p(\ell)/\ell^{\zeta_p}$ is periodic
in $\log\ell$ with period $\log\lambda$ (\cref{fig:cascade}(c)).
\Cref{def:exponent} uses a
logarithmic limit so that it applies to such staircases.

The scale ratio sets the number of transfer steps between two
scales. The multiplier law determines the fluctuations at each step.
At a fixed scale ratio, independent multipliers with the same moments
$\E\abs{W}^{p/3}$ give the same structure functions.

The variables \cref{eq:cascade} are nonnegative amplitudes, so their
signed and absolute third moments coincide. Suppose that the
multipliers are independent and $\E\abs{W_i}=1$ for every $i$. Then
$S_3(\ell)=\lambda^{-n(\ell)}$, which satisfies
$\ell\le S_3(\ell)<\lambda\ell$. The flux bound \cref{eq:flux}
follows, with a positive third moment that equals $\ell$ at the
cascade scales. A signed increment with zero mean and a negative third
moment needs a sign factor in addition, as in \cref{lem:sign}.

\begin{corollary}\label{cor:anomalous}
In the setting of \cref{eq:cascade-zeta}, $\E\abs{W}=1$ implies
$\zeta_3=1$. If moreover $\abs{W}$ is not almost surely equal to
$1$, then $\zeta_p<p/3$ for every $p>3$.
\end{corollary}

\begin{proof}
The first claim is \cref{eq:cascade-zeta} at $p=3$. The second is
the strict form of Jensen's inequality, $\E\abs{W}^{q}>(\E\abs{W})^{q}=1$
for $q>1$ when $\abs{W}$ is not constant.
\end{proof}

When $\E\abs{W}=1$, Kolmogorov scaling at a single order above three
therefore requires multipliers of constant magnitude. Any fluctuation
of the energy transfer between steps lowers all exponents above order
three.

\begin{theorem}[three classical models]\label{thm:models}
Let $\lambda>1$ and let the multipliers be independent with one of
the following laws.
\begin{enumerate}
\item[\textup{(a)}] \emph{Log-normal.} $W=\exp(g-v/2)$ with $g$
  Gaussian of mean $0$ and variance $v\ge0$. Then
  \[
    \zeta_p=\frac p3-\frac{\mu}{18}\,p\,(p-3),\qquad
    \mu=\frac{v}{\log\lambda},
  \]
  for all $p\ge0$.
\item[\textup{(b)}] \emph{$\beta$-model.} $W=1/\beta$ with
  probability $\beta\in(0,1]$ and $W=0$ otherwise. Then, for $p>0$,
  \[
    \zeta_p=\frac p3+(3-D)\Bigl(1-\frac p3\Bigr),\qquad
    D=3+\log_\lambda\beta .
  \]
\item[\textup{(c)}] \emph{Log-Poisson.}
  $W=\lambda^{2/3}(2/3)^{N}$ with $N$ a Poisson variable of mean
  $2\log\lambda$. Then, for all $p\ge0$,
  \[
    \zeta_p=\frac p9+2\Bigl(1-\bigl(\tfrac23\bigr)^{p/3}\Bigr).
  \]
\end{enumerate}
\end{theorem}

\begin{proof}
By \cref{thm:cascade} it suffices to compute $\E W^{q}$ for
$q=p/3$. In case (a) this moment is $e^{vq(q-1)/2}$. In case (b) it is
$\beta^{1-q}$ for $q>0$. In case (c) it is
$\lambda^{2q/3}\exp\bigl(2\log\lambda\,((2/3)^{q}-1)\bigr)$.
\end{proof}

The log-normal exponents are due to \citet{k62}, and \citet{fsn}
introduced the $\beta$-model. The third set of exponents is due to
\citet{sl}. Its log-Poisson form was given by \citet{dub} and by
\citet{sw}. For collections of these formulae, see \citet{frisch} and
\citet{table}. In each case $\E W=1$, and once the parameters $\mu$
and $D$ are fixed, the exponents do not depend on the scale ratio.
\Cref{fig:cascade} shows the three distributions for $\lambda=2$.

The She--Leveque exponents also obey a recursion of the kind used in
the hierarchy of \citet{sl}. With $\tau_q=\zeta_{3q}-q$,
\[
  \tau_{q+2}-\tfrac53\,\tau_{q+1}+\tfrac23\,\tau_q+\tfrac29=0
  \qquad(q\ge0),
\]
and $(\tau_n)_{n\ge0}$ is the only sequence with $\tau_0=\tau_1=0$
that satisfies this relation at integer orders.

For $2\le D\le3$ the $\beta$-model exponents are concave and
nondecreasing on $[0,\infty)$, with the value $0$ at $p=0$ and the
limit $3-D$ as $p\to0^+$. \Cref{thm:realisation} therefore gives
bounded increments with these exponents and $\E X_\ell^3=-c\ell$. For
$D<2$ they decrease on $(0,\infty)$, and by \cref{thm:constraints}(b)
some structure function of increments with these exponents is
unbounded as $\ell\to0$.

\begin{proposition}[log-normal exponents and boundedness]\label{prop:k62}
Let $\mu>0$ and $\zeta_p=p/3-\mu p(p-3)/18$. Then $\zeta$ is
admissible. It increases on $[0,3/2+3/\mu]$, decreases on
$[3/2+3/\mu,\infty)$, and $\zeta_p<0$ for $p>3+6/\mu$. Consequently,
every family of random variables with these exponents at all orders
$p\ge0$ has a structure function that is unbounded for small $\ell$.
In particular, among the log-normal exponent functions with $\mu\ge0$,
uniformly bounded increments have only Kolmogorov's, $\mu=0$.

The She--Leveque exponents $\zeta^{\mathrm{SL}}_p$ are admissible and
nondecreasing. They satisfy $\zeta^{\mathrm{SL}}_p>p/3$ for $0<p<3$,
$\zeta^{\mathrm{SL}}_p<p/3$ for $p>3$ and
$\zeta^{\mathrm{SL}}_4<2\zeta^{\mathrm{SL}}_2$, and a bounded family
has these exponents (\cref{cor:two}).
\end{proposition}

The quadratic has its maximum at $p=3/2+3/\mu$ and its second zero at
$p=3+6/\mu$. The consequence for bounded structure functions is
\cref{thm:constraints}(b). The proof for the She--Leveque exponents is
in \cref{app:cascade}. The log-normal cascade of \cref{thm:models}(a)
realises the log-normal exponents with unbounded multipliers. Its
structure functions of order $p>3+6/\mu$ grow without bound as
$\ell\to0$.

For the illustrative choice $\mu=0.2$, the log-normal exponents
decrease beyond order $16.5$ and become negative beyond order $33$
(\cref{fig:admissible}(c)). A fit of the log-normal formula over
moderate orders therefore needs a separate assessment of its
continuation to high orders. The She--Leveque formula is consistent
with bounded increments at every order and still gives a flatness that
grows without bound.

Independent multipliers prescribe how the amplitude fluctuates from one
scale to the next. At fixed $\lambda$, the common multiplier law fixes
each exponent for which $\E\abs{W}^{p/3}$ is finite and positive. The
next two sections turn to a velocity field whose
evolution determines both the magnitude and the sign of each
increment.

\section{Burgers flow before and after breaking}\label{sec:burgers}

The inviscid Burgers equation in conservation form,
\begin{equation}\label{eq:burgers}
  \partial_tu+\partial_x\bigl(\tfrac12u^2\bigr)=0,
\end{equation}
is the simplest model of a wave that steepens into a shock. In smooth
regions it reads $\partial_tu+u\,\partial_xu=0$. Along a
characteristic, a curve with $\dd x/\dd t=u$, the value of $u$ stays
constant while the solution remains smooth. In a region of
compression, faster characteristics approach slower ones, so the
profile steepens and the characteristic lines meet after a finite
time. When $u$ is a fluid velocity, the characteristics are the paths
of fluid particles.
Related equations for the characteristic speed govern simple waves in
gas dynamics \citep{whitham}.

In this flow the exponents follow from the dynamics. Before and after
breaking, two properties of the periodic solutions considered here
determine them. One is a one-sided bound on velocity increments. The
other is Lipschitz continuity before breaking or a shock after
breaking.

For periodic profiles we take the period as the reference length, so
that the period is one. We first consider a measurable profile
$u\colon\R\to\R$, which need not be periodic. We average its
increments over $x\in(0,1]$ with the uniform distribution. The family
of \cref{def:family} is then the increment
\[
  X_\ell(x)=\del u(x)=u(x+\ell)-u(x),\qquad
  S_p(\ell)=\int_0^1\abs{u(x+\ell)-u(x)}^p\dd x .
\]
For a periodic profile these integrals are spatial averages over one
period at a fixed time, as in a measurement along a line in a single
realisation.

In the estimates below, $U$ is a bound on the velocity and $L$ is a H\"older or
Lipschitz constant. They are not the reference scales of
\cref{sec:setting}.

\subsection{Profiles with a shock and regular profiles}

\begin{definition}\label{def:shock}
The function $u$ has a \emph{shock} of strength $J_0>0$ and radius
$r>0$ at $x_0$ if $u(b)-u(a)\le-J_0$ whenever
$x_0-r<a<x_0<b<x_0+r$.
\end{definition}

Here $J_0$ is a lower bound on the velocity drop across the
neighbourhood of $x_0$. It need not equal the magnitude of the jump at
$x_0$.

\begin{theorem}[profile with a shock]\label{thm:shock}
Let $\abs{u}\le U$. Suppose that $u(x+\ell)-u(x)\le K\ell$ for all
$x$ and all $\ell\ge0$, with $K\ge0$. Let $u$ have a shock of
strength $J_0$ and radius $r$ at a point $x_0\in(0,1]$.
\begin{enumerate}
\item[\textup{(a)}] For all $\ell\ge0$,
  $S_p(\ell)\le(2U)^{p-1}\,2(K+U)\,\ell$ if $p\ge1$ and
  $S_p(\ell)\le\bigl(2(K+U)\ell\bigr)^{p}$ if $0\le p\le1$.
\item[\textup{(b)}] For $0<\ell<r$ with $\ell\le x_0$,
  \[
    S_p(\ell)\ge J_0^{p}\ell\quad(p\ge0)\qquad\text{and}\qquad
    \int_0^1(\del u)^3\dd x\ \le\ K^3\ell^3-J_0^3\ell .
  \]
\item[\textup{(c)}] Consequently $S_p$ has scaling exponent $1$ for
  every $p\ge1$, the signed third moment is at most $-(J_0^3/2)\,\ell$ for
  small $\ell$, and $S_4(\ell)/S_2(\ell)^2\to\infty$.
\item[\textup{(d)}] If in addition $u$ is $1$-periodic and $K>0$,
  then $S_p(\ell)\ge(J_0/2)K^{p-1}\ell^{p}$ for $0<p\le1$ and $\ell$ as
  in \textup{(b)}, and the increments have exponents
  \[
    \zeta_p=\min(p,1)\qquad(p\ge0).
  \]
\end{enumerate}
\end{theorem}

The proof is in \cref{app:burgers}. Pairs of points that straddle the
shock have increments of at most $-J_0$, and they fill a set of length
$\ell$. This gives $S_p\ge J_0^p\ell$ and the signed third moment of
order $-\ell$. Periodicity makes the mean increment vanish, so the
positive increments balance the drop across the shock. Each of them is
at most $K\ell$, and these many small increments set the exponents
below order one. A single shock therefore fixes all exponents above order one,
whatever the smooth part of the profile.

\begin{proposition}[regular profiles]\label{prop:regular}
Let $L\ge0$.
\begin{enumerate}
\item[\textup{(a)}] If $\abs{u(x)-u(y)}\le L\abs{x-y}^{\alpha}$ for
  all $x,y$, with $\alpha>0$, then $S_p(\ell)\le(L\ell^{\alpha})^p$
  for $p\ge0$ and
  $\bigabs{\int_0^1(\del u)^3\dd x}\le L^3\ell^{3\alpha}$. If
  $\alpha>1/3$, then $S_3(\ell)/\ell\to0$ as $\ell\to0$, so that a
  flux bound \cref{eq:flux} requires $\alpha\le1/3$.
\item[\textup{(b)}] If $\abs{u(x)-u(y)}\le L\abs{x-y}$ for all
  $x,y$ and $u(a)\ne u(b)$ for some $0\le a\le b\le1$, then
  \[
    \int_0^1\abs{\del u}\dd x\ \ge\ \ell\,\bigl(\abs{u(b)-u(a)}-2L\ell\bigr)
    \qquad(\ell\ge0).
  \]
  The increments have exponents $\zeta_p=p$ for all $p\ge0$. For
  small $\ell$, the flatness satisfies
  $S_4(\ell)/S_2(\ell)^2\le\bigl(2L/\abs{u(b)-u(a)}\bigr)^4$.
\end{enumerate}
\end{proposition}

Part (a) is a kinematic analogue of Onsager's regularity condition
\citep{onsager49,cet}. Suppose that $S_3(\ell)\ge c\ell$ for small
$\ell$, with $c>0$. If $\abs{u(x)-u(y)}\le L\abs{x-y}^\alpha$ for all
$x$ and $y$, then $\alpha\le1/3$.

\subsection{The Hopf--Lax solution}

Let $\psi$ be the initial potential. For a bounded measurable initial
velocity $u_0$, we take
\[
  \psi(x)=\psi(0)+\int_0^x u_0(s)\dd s .
\]
At positive times the entropy solution then agrees almost everywhere
with $u=\partial_x\varphi$, where the potential $\varphi$ is given by
the variational formula of \citet{hopf} and \citet{lax},
\begin{equation}\label{eq:hopflax}
  \varphi(x,t)=\inf_{z\in\R}\Bigl[\psi(z)+\frac{(x-z)^2}{2t}\Bigr]
  \qquad(t>0).
\end{equation}

\Citet{evans} and \citet{burg} give accounts of this formula. For
continuous bounded potentials it also defines a flow when $\psi'$ does
not exist as a function. We take it as the definition of the flow.
The formula is exact after shocks have formed and needs no
regularisation, which is why we use it.

\begin{figure}[t]
\fig{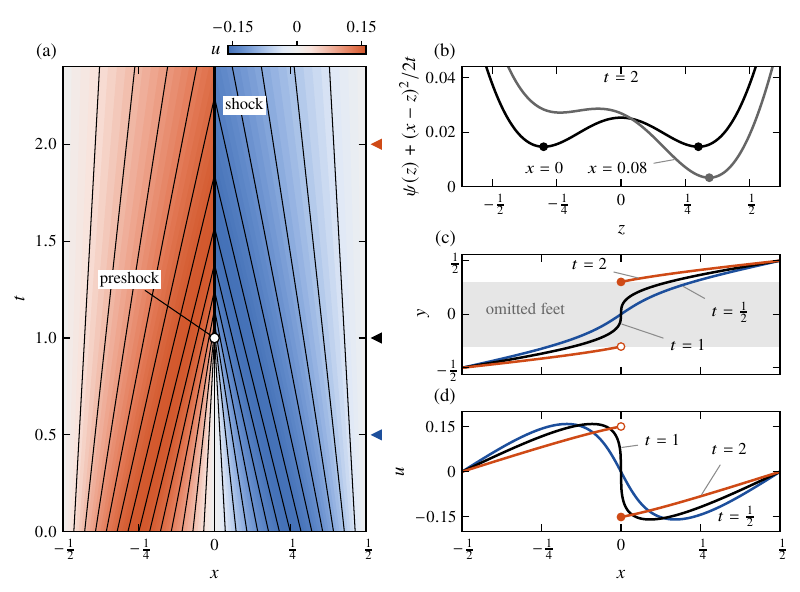}
\caption{The Hopf--Lax solution for the potential
$\psi(z)=\cos(2\pi z)/(4\pi^2)$, for which
$u_0(z)=-\sin(2\pi z)/(2\pi)$ and the breaking time is $\tstar=1$.
(a) Velocity $u(x,t)$ in colour and characteristics in black. The
incoming characteristics are straight until they meet the shock at
$x=0$. The open circle marks the preshock at $(0,\tstar)$, and the
triangles mark the times shown in (c) and (d). (b) The function of $z$
minimised in \cref{eq:hopflax} at $t=2$, for two positions. At $x=0$
it has two minima of equal depth. At $x=0.08$ its global minimum
lies in the right-hand well. The global minimiser switches wells as
$x$ crosses the shock. (c) The foot $y(x,t)$ of the characteristic through $x$ at
$t=1/2$ (blue), $1$ (black) and $2$ (orange). At $t=2$ the selected
initial positions skip the shaded interval. (d) The velocity
$u=(x-y)/t$ at the three times marked in (a). In (c) and (d), filled
circles give the selected values at the shock and open circles the
other one-sided limits; the selected minimiser at $x=0$ is positive.
At each $(x,t)$ we solve
$x=y+t\,u_0(y)$ by bisection on the branch that contains the
minimiser.}
\label{fig:hopflax}
\end{figure}

A \emph{Hopf--Lax selection} at time $t$ chooses a minimiser at each
position. It is a function $y\colon\R\to\R$ such that $y(x)$ attains
the infimum in \cref{eq:hopflax} for every $x$. The associated
velocity is
\[
  u(x,t)=\frac{x-y(x)}{t}.
\]
When $\psi$ is differentiable, $y(x)$ is the foot of a characteristic
that reaches $x$ at time $t$, that is, its initial position
(\cref{fig:hopflax}).

For a periodic potential we require the selection to respect the
spatial period. A selection is \emph{equivariant} if $y(x+1)=y(x)+1$
for all $x$. For a $1$-periodic potential this makes the velocity
$1$-periodic. The theorems on exponents below hold for every
equivariant selection.

\begin{proposition}[properties of the Hopf--Lax solution]\label{prop:hopflax}
Let $t>0$. In the statements about $y$, let $y$ be any Hopf--Lax
selection at time $t$ and put $u=(x-y(x))/t$.
\begin{enumerate}
\item[\textup{(a)}] $y$ is nondecreasing, $u$ is measurable, and
  $u(x+\ell)-u(x)\le\ell/t$ for all $x$ and $\ell\ge0$.
\item[\textup{(b)}] If $\abs{\psi}\le B$, then
  $(x-y(x))^2\le4Bt$ and $\abs{u}\le(4B/t)^{1/2}$.
\item[\textup{(c)}] If $\psi$ is continuous and bounded, a Hopf--Lax
  selection exists. If $\psi$ is also $1$-periodic, there is an
  equivariant selection, and for every equivariant selection $u$ is
  $1$-periodic.
\item[\textup{(d)}] $\varphi(x,t)=\psi(y(x))+(x-y(x))^2/(2t)$. If
  $\abs{\psi}\le B$, then $\partial_x\varphi=u$ wherever $\varphi$ is
  differentiable in $x$, and $\partial_t\varphi=-u^2/2$ wherever
  $\varphi$ is differentiable in $t$. Thus
  $\partial_t\varphi+\tfrac12(\partial_x\varphi)^2=0$ wherever both
  derivatives exist. If $\psi$ is continuous and bounded, then
  $\varphi(x,t)\to\psi(x)$ as $t\to0^+$.
\end{enumerate}
\end{proposition}

The one-sided bound in (a) is the entropy condition of
\citet{oleinik} with constant $K=1/t$. At a fixed time $t>0$ the
velocity may jump downwards across a shock, but its increase over any
distance $\ell$ is at most $\ell/t$. The bound holds for every
selection, with no regularity assumption on $\psi$, and part (c) gives
sufficient conditions for existence. By \cref{thm:shock}, the
exponents after breaking follow once a shock is present. For an
equivariant selection, a shock is present when some initial position
is not a value of $y$ (\cref{lem:jump}). \Cref{lem:omitted} gives two
conditions that exclude a position from every Hopf--Lax selection.

\begin{lemma}[initial positions excluded by the minimisation]\label{lem:omitted}
Let $t>0$ and let $y$ be a Hopf--Lax selection at time $t$.
\begin{enumerate}
\item[\textup{(a)}] If $\psi$ is $1$-periodic and
  $\psi(b)>\psi(a)+1/(8t)$, then $y(x)\ne b$ for all $x$.
\item[\textup{(b)}] If
  $\psi(y_0+s)+\psi(y_0-s)-2\psi(y_0)<-s^2/t$ for some $s$, then
  $y(x)\ne y_0$ for all $x$.
\end{enumerate}
\end{lemma}

\begin{lemma}[a missing initial position implies a shock]\label{lem:jump}
Let $y$ be nondecreasing with $y(x+1)=y(x)+1$ for all $x$, and
suppose that some $y_0$ is not a value of $y$. Then there are
$x_0\in(0,1]$ and $\Delta>0$ with $y(b)-y(a)\ge\Delta$ whenever
$a<x_0<b$. For every $t>0$ the function $u=(x-y(x))/t$ therefore has
a shock of strength $\Delta/(2t)$ and radius $\Delta/4$ at $x_0$.
\end{lemma}

In (a) of \cref{lem:omitted}, a sufficiently high potential at $b$
makes the point $b$ more expensive than the nearest period copy of
$a$. In (b), a sufficiently concave potential at $y_0$ makes at least
one of the two neighbours $y_0\pm s$ cheaper than $y_0$. In both cases
the minimising positions omit an initial position, and for an
equivariant selection \cref{lem:jump} then gives a shock. The proofs
are in \cref{app:burgers}.

\subsection{Exponents before and after breaking}

\begin{theorem}[late times]\label{thm:late}
Let $\psi$ be bounded and $1$-periodic with $\psi(a)<\psi(b)$ for
some $a,b$, and let
\[
  t>\frac{1}{8\,(\psi(b)-\psi(a))}.
\]
Let $y$ be an equivariant Hopf--Lax selection at time $t$ and
$u=(x-y(x))/t$. Then the increments of $u$ have exponents
$\zeta_p=\min(p,1)$ for all $p\ge0$, and the flatness
$S_4(\ell)/S_2(\ell)^2$ tends to infinity. There is also $c>0$ with
$\int_0^1(\del u)^3\dd x\le-c\ell$ for small $\ell$. If $\psi$ is
continuous, such a selection exists.
\end{theorem}

\begin{proof}
By \cref{lem:omitted}(a) the point $b$ is not a value of $y$, and by
\cref{lem:jump} the velocity has a shock at some $x_0\in(0,1]$. By
\cref{prop:hopflax}, $u$ is measurable, bounded, $1$-periodic and
satisfies the one-sided bound with $K=1/t$. \Cref{thm:shock} gives
the conclusions.
\end{proof}

\Cref{thm:late} applies to every bounded nonconstant periodic
potential that admits an equivariant selection, so it covers rough
initial data. Continuity of the potential ensures that such a
selection exists. For a Lipschitz initial velocity that attains its
maximum compression at a point of differentiability,
\cref{thm:transition} below replaces the threshold by the breaking
time.

\begin{theorem}[before breaking]\label{thm:early}
Let $\psi$ be differentiable with derivative $u_0$. Suppose that
$\abs{u_0(a)-u_0(b)}\le L\abs{a-b}$ and
$u_0(b)-u_0(a)\ge-m\,(b-a)$ for all $a\le b$, and that $u_0$ is not
constant. Let $0<t$ with $tm<1$, let $y$ be an equivariant Hopf--Lax
selection at time $t$ and put $u=(x-y(x))/t$. Then $u(x)=u_0(y(x))$,
and the velocity is Lipschitz with constant $L/(1-tm)$. Its
increments have exponents $\zeta_p=p$ for all $p\ge0$, and
$S_4(\ell)/S_2(\ell)^2$ is bounded for small $\ell$.
\end{theorem}

Before breaking the characteristic map $y\mapsto y+t\,u_0(y)$ is
strictly increasing, so each position has a single foot and the
velocity is transported from it (\cref{app:burgers}). For smooth
initial data the classical gradient formula along characteristics is
$u_x=u_0'(y)/\bigl(1+t\,u_0'(y)\bigr)$ \citep{whitham,burg}. If
$m=-\min u_0'>0$, this equals $-m/(1-tm)$ at a point of maximum
compression, and it tends to $-\infty$ as $t\uparrow1/m$.

\begin{theorem}[exponents on the two sides of the breaking time]\label{thm:transition}
Let $\psi$ be bounded and differentiable with derivative $u_0$.
Suppose that $\abs{u_0(a)-u_0(b)}\le L\abs{a-b}$ and
$u_0(b)-u_0(a)\ge-m\,(b-a)$ for all $a\le b$, with $m>0$. Suppose
also that $u_0$ is differentiable at some point $y_0$ with
$u_0'(y_0)=-m$. Let $\tstar=1/m$. For $t>0$ let $y$ be an equivariant
Hopf--Lax selection at time $t$ and $u=(x-y(x))/t$.
\begin{enumerate}
\item[\textup{(i)}] If $t<\tstar$, the increments of $u$ have
  exponents $\zeta_p=p$ for all $p\ge0$, and the flatness
  $S_4(\ell)/S_2(\ell)^2$ is bounded for small $\ell$.
\item[\textup{(ii)}] If $t>\tstar$, they have exponents
  $\zeta_p=\min(p,1)$ for all $p\ge0$, the flatness tends to
  infinity as $\ell\to0$, and there is $c>0$ with
  $\int_0^1(\del u)^3\dd x\le-c\ell$ for small $\ell$.
\end{enumerate}
\end{theorem}

\begin{proof}
(i) is \cref{thm:early}; $u_0$ is not constant because
$u_0'(y_0)\ne0$. (ii) Since $\psi'=u_0$ and $u_0'(y_0)=-m$,
\[
  \psi(y_0+s)+\psi(y_0-s)-2\psi(y_0)=-m\,s^2+o(s^2)\qquad(s\to0),
\]
and $m>1/t$, so the hypothesis of \cref{lem:omitted}(b) holds for
small $s\ne0$. The initial position $y_0$ is therefore excluded,
\cref{lem:jump} gives a shock, and \cref{thm:shock} applies as in the
proof of \cref{thm:late}.
\end{proof}

Every exponent of order $p>1$ thus takes different values on the two
sides of $\tstar$, and $\zeta_3$ drops from $3$ to $1$. Before
$\tstar$ the velocity is Lipschitz, so the signed third moment is
$O(\ell^3)$ by \cref{prop:regular}(a). After $\tstar$ it is at most
$-c\ell$, with $c$ depending on $t$.

At each fixed time before breaking, however large the gradient, the
increments have the exponents $p$ of a smooth field. Once a shock
forms, even a weak one fixes the exponent at every order above one.
In a transient flow the measured exponents therefore depend on
whether shocks are present at the time of measurement.

We use the cosine potential of \cref{fig:hopflax} as the running
example because it has one point of maximum compression per period,
and this point is nondegenerate. Its preshock lies at $x=0$, and for
every $t>1$ its shock lies there too. Its slope $u_0'$ attains the
minimum $-1$ at the integers, so that $m=1$ and $\tstar=1$. The
potential-gap condition of \cref{thm:late} guarantees shocks for
$t>\pi^2/4$, and \cref{thm:transition} guarantees them for every
$t>1$. \Cref{sec:preshock} treats the instant $t=\tstar$.

\subsection{An exact solution}

\begin{proposition}[sawtooth]\label{prop:sawtooth}
Let $w(x)=x-\lfloor x\rfloor-\tfrac12$ and $u(x,t)=w(x)/t$ for
$t>0$.
\begin{enumerate}
\item[\textup{(a)}] At every $(x,t)$ with $x$ not an integer, $u$ is
  differentiable in $x$ and $t$ and
  $\partial_tu+u\,\partial_xu=0$. At each integer, $u(\cdot,t)$ has
  the left limit $1/(2t)$ and the right limit $-1/(2t)$, whose mean
  is zero.
\item[\textup{(b)}] For $0<\ell<1$ and real $p$,
  \[
    \int_0^1\abs{w(x+\ell)-w(x)}^p\dd x=(1-\ell)\,\ell^{p}+\ell\,(1-\ell)^{p}.
  \]
  For every $p\ge0$ this structure function has scaling exponent
  $\min(p,1)$, and the flatness of the increments tends to infinity.
\item[\textup{(c)}] The energy is
  $\tfrac12\int_0^1u(x,t)^2\dd x=1/(24t^2)$, and it decays at the
  rate $\varepsilon(t)=1/(12t^3)$.
\item[\textup{(d)}] For $0<\ell<1$,
  \[
    \int_0^1\bigl(u(x+\ell,t)-u(x,t)\bigr)^3\dd x
    =-12\,\varepsilon(t)\,\ell\,(1-\ell)(1-2\ell),
  \]
  so that the signed third moment divided by $\ell$ tends to
  $-12\,\varepsilon(t)$ as $\ell\to0$.
\end{enumerate}
\end{proposition}

\begin{proof}
For $x\in(0,1-\ell)$ the increment of $w$ is $\ell$, and for
$x\in(1-\ell,1)$ it is $\ell-1$. This gives (b), and (d) follows
from $(1-\ell)\ell^3-\ell(1-\ell)^3=-\ell(1-\ell)(1-2\ell)$ and the
factor $t^{-3}=12\,\varepsilon(t)$. Parts (a) and (c) are direct
computations.
\end{proof}

The jump in (a) is downward, as the entropy condition requires. Its
Rankine--Hugoniot speed is the mean of the two limits, which is zero
\citep{evans}. In this solution the two contributions of
\cref{thm:shock} are explicit, and so is the energy dissipated in the
shock.

\begin{figure}[t]
\fig{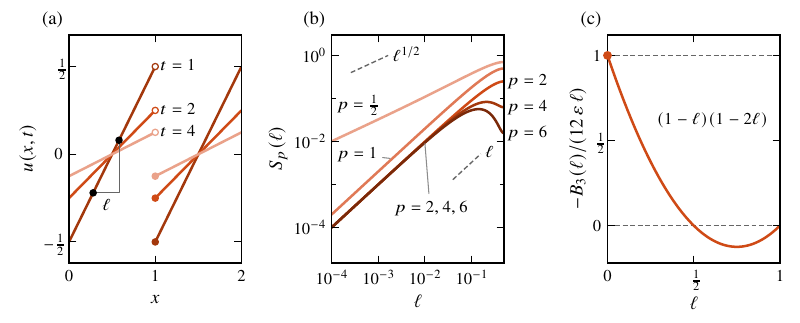}
\caption{The sawtooth solution of \cref{prop:sawtooth}. (a) Velocity
at three times. At $x=1$, the filled dots give the selected velocities
$-1/(2t)$ and the open dots the left limits $1/(2t)$. A pair of points at separation
$\ell$ on one ramp, such as the marked pair, has the increment $\ell/t$. A pair that
straddles a shock has the increment $-(1-\ell)/t$. (b) The exact
structure functions of $w$ for $p=\tfrac12,1,2,4,6$. For $p>1$ they
are asymptotic to $\ell$, and $S_1(\ell)\sim2\ell$. The dashed guides
show the powers $\ell^{1/2}$ and $\ell$. (c) The ratio
$-B_3(\ell)/(12\,\varepsilon\,\ell)$, where
$B_3(\ell)=\int_0^1(\del u)^3\dd x$. It tends to one as $\ell\to0$,
and the filled point at $\ell=0$ marks this limit.}
\label{fig:sawtooth}
\end{figure}

For $w$, part (b) gives $S_1(\ell)/\ell\to2$ and
$S_p(\ell)/\ell\to1$ for $p>1$. For $u=w/t$ these limits are $2/t$
and $t^{-p}$. Part (d) is the exact third-order law of this solution.
As $\ell\to0$, the coefficient of $\varepsilon\ell$ tends to $-12$,
the Burgers counterpart of $-4/5$. At finite separation the factors
$1-\ell$ and $1-2\ell$ remain (\cref{fig:sawtooth}).

At each
separation the structure function in (b) is an analytic function of
$p$, while its exponent $\min(p,1)$ has a corner at $p=1$. This is
consistent with \cref{prop:analytic}, because the prefactors in
$(1-\ell)\ell^{p}+\ell(1-\ell)^{p}$ depend on the separation.

\subsection{Jumps and the third-order law}\label{sec:jumps}

For orders above one the leading coefficients of the structure
functions are determined by the jumps. A $1$-periodic function of
bounded variation is a difference $u=g-h$ of two nondecreasing
functions with $g(x+1)=g(x)+c$ and $h(x+1)=h(x)+c$ for some $c$. Its
jump at $x$ is $J(x)=u(x^+)-u(x^-)$, and its jumps in a period form a
countable family $J_k=J(x_k)$.

\begin{proposition}[jumps]\label{prop:jumps}
Let $u$ be $1$-periodic and of bounded variation on a period, with
jumps $J_k$ in a period.
\begin{enumerate}
\item[\textup{(a)}] For every $p>1$,
  \[
    \lim_{\ell\to0^+}\frac{S_p(\ell)}{\ell}=\sum_k\abs{J_k}^{p}
    \qquad\text{and}\qquad
    \lim_{\ell\to0^+}\frac1\ell\int_0^1(\del u)^3\dd x=\sum_kJ_k^{3}.
  \]
\item[\textup{(b)}] Let $t>0$ and let $y$ be nondecreasing with
  $y(x+1)=y(x)+1$, for example an equivariant Hopf--Lax selection.
  Then $u=(x-y(x))/t$ is of this form, all its jumps are negative, and
  \[
    \frac1\ell\int_0^1(\del u)^3\dd x\ \to\ -12\,\varepsilon,
    \qquad \varepsilon=\frac1{12}\sum_k\abs{J_k}^3 .
  \]
\item[\textup{(c)}] For velocities $u_-$ and $u_+$ on the two sides of
  a shock and its Rankine--Hugoniot speed $s=(u_-+u_+)/2$,
  \[
    s\,\Bigl[\frac{u^2}{2}\Bigr]-\Bigl[\frac{u^3}{3}\Bigr]
    =\frac{(u_--u_+)^3}{12},
    \qquad [f]=f(u_+)-f(u_-).
  \]
\end{enumerate}
\end{proposition}

The first identity in (a) is the one-dimensional case of a formula of
\citet{poliakovsky18} for functions of bounded variation. The proof
replaces $u$ by its right-continuous representative, which leaves the
integrals unchanged. It then writes the increment as the measure of
an interval, $\del u(x)=\mu((x,x+\ell])$, where $\mu$ is the
distributional derivative. As
$\ell\to0$, the measure of a short interval that contains $y$ tends to
the atom $\mu(\{y\})$, and dominated convergence picks out the jumps
(\cref{app:burgers}).

Part (c) is the rate at which a shock removes the energy
$\tfrac12\int u^2$ in a piecewise smooth entropy solution
\citep{evans,whitham}. In smooth regions, multiplication of
\cref{eq:burgers} by $u$ gives $\partial_t(u^2/2)+\partial_x(u^3/3)=0$.
Energy is therefore lost only at shocks, each at the rate
$\abs{J_k}^3/12$.

In (b), $\varepsilon$ is defined by the jumps of the profile
at a fixed time. For a piecewise smooth entropy solution, it is
therefore the rate of energy dissipation per period between shock
interactions. Part (b) is then the exact Burgers counterpart of the
four-fifths law. The sawtooth has one shock per
period with $\abs{J_k}=1/t$, and $\varepsilon=1/(12t^3)$ agrees with
\cref{prop:sawtooth}(c).

The leading coefficient of each structure function above order one
thus measures a moment of the velocity jumps in a period. In a
Hopf--Lax flow all jumps are downward, so their signed cubes add with
the same sign. A shock with twice the velocity drop contributes eight
times as much to the dissipation and to the leading signed third
moment.

\section{Burgers flow at the breaking time}\label{sec:preshock}

The breaking time separates smooth flow, with exponents $p$, from
flow with shocks, with exponents $\min(p,1)$. This section determines
the statistics at the first singularity. For nondegenerate maximum
compression we also show that the energy retains its initial value at
breaking. As in
\cref{thm:transition}, $m=1/\tstar$ is the maximum compression of the
initial velocity. The structure of the set where $u_0'=-m$ decides
what happens at $\tstar$.

\begin{proposition}[degenerate maximum compression]\label{prop:degenerate}
Let $\psi$ be differentiable with derivative $u_0$, let $m>0$ and
suppose that $u_0(b)-u_0(a)\ge-m\,(b-a)$ for all $a\le b$. Suppose
that $u_0(s)=u_0(a)-m\,(s-a)$ for all $s$ in an interval $I=[a,b]$
with $a<b$. Let $y$ be a Hopf--Lax selection at time $\tstar=1/m$ and
$u=(x-y(x))/\tstar$. Then the map $s\mapsto s+\tstar u_0(s)$ is
constant on $I$, with value $x_0=a+\tstar u_0(a)$. For every $J_0$
with $0<J_0<m\,(b-a)$, the velocity $u$ has a shock of strength $J_0$
and some radius $r>0$ at $x_0$.
\end{proposition}

All characteristics from $I$ meet at one point at time $\tstar$, and
the velocity drop across that point is at least $m\abs{I}$. A shock of
finite strength is therefore already present at the breaking time,
and \cref{thm:shock} gives the exponents $\min(p,1)$ there, for
periodic data and an equivariant selection. The proof compares the
selected initial positions on the two sides of $x_0$
(\cref{app:preshock}).

We now assume that every point of maximum compression is
nondegenerate. The velocity at $\tstar$ then has a cube-root
singularity at each preshock and remains continuous. Its exponents
form a third set, which this section determines together with the
limits of the compensated structure functions.

For the remainder of this section, $\psi$ is $1$-periodic and four
times continuously
differentiable. The velocity $u_0=\psi'$ is nonconstant. Write $-m<0$
for the minimum of $u_0'$ and put $\tstar=1/m$. We assume that
\begin{equation}\label{eq:nondeg}
  u_0'''(y)>0\qquad\text{at every point $y$ with }u_0'(y)=-m .
\end{equation}
Since $u_0''$ vanishes at these points, the assumption makes them
isolated, so that there are finitely many of them in a period,
$y_1,\dots,y_N$. This is the generic situation for smooth initial
data \citep{preshock,burg}.

We write
\[
  F(y)=y+\tstar\,u_0(y),\qquad x_i=F(y_i),\qquad
  b_i=\tfrac16\,u_0'''(y_i),\qquad a_i=\bigl(m^4/b_i\bigr)^{1/3},
\]
and cube roots of negative numbers are real. For the cosine potential
of \cref{fig:hopflax} there is one such point per period, $y_1=0$, with
$m=1$, $b_1=2\pi^2/3$ and $a_1=\bigl(3/(2\pi^2)\bigr)^{1/3}\approx0.534$.

\subsection{The velocity at the breaking time}

\begin{lemma}[cube-root singularities]\label{lem:preshock}
\begin{enumerate}
\item[\textup{(a)}] The map $F$ is a strictly increasing bijection of
  $\R$ with $F(y+1)=F(y)+1$. At time $\tstar$ there is exactly one
  Hopf--Lax selection, $y=F^{-1}$, and the velocity is
  $u=u_0\circ F^{-1}$. It is continuous and $1$-periodic, and it is
  continuously differentiable away from the points $x_i+k$,
  $k\in\mathbb Z$.
\item[\textup{(b)}] As $r\to0$,
  \[
    u(x_i+r)-u(x_i)=-a_i\,r^{1/3}\,\bigl(1+o(1)\bigr),\qquad
    u_x(x_i+r)=-\frac{a_i}{3}\,\abs{r}^{-2/3}\,\bigl(1+o(1)\bigr).
  \]
\item[\textup{(c)}] The velocity is locally absolutely continuous.
  There are $\delta>0$ and $C$ with the following properties. The
  intervals $[x_i-2\delta,x_i+2\delta]+k$ are pairwise disjoint, and
  \[
    \begin{gathered}
      \abs{u_x(x_i+r)}\le C\abs{r}^{-2/3}\qquad(0<\abs{r}\le2\delta),\\
      \abs{u(x)-u(x')}\le6C\abs{x-x'}^{1/3}\qquad
      (x,x'\in[x_i-2\delta,x_i+2\delta]).
    \end{gathered}
  \]
  Moreover $\abs{u_x(x)}\le C$ whenever $x$ is at distance at least
  $\delta/2$ from every point $x_i+k$.
\item[\textup{(d)}] The velocity is H\"older continuous on $\R$ with
  exponent $1/3$, and $1/3$ is the largest such exponent.
\end{enumerate}
\end{lemma}

The cube-root singularity is the classical preshock, analysed by
\citet{ff83}; see also \citet{preshock} and \citet{burg}. Near $y_i$
the characteristic map has a vanishing derivative and a cubic leading
term, $F(y_i+s)-x_i\simeq(b_i/m)s^3$. Inverting it gives (b), as
shown in \cref{app:preshock}. The velocity profile has a vertical
tangent at $x_i$ but no jump, and a shock forms immediately
afterwards. At $\tstar$ the H\"older exponent is exactly $1/3$, the
threshold in \cref{prop:regular}(a). The spatial extent of this
singular behaviour, as well as its strength, determines its
contribution to the structure functions.

\subsection{The exponents}\label{sec:breakexp}

\begin{theorem}[exponents at the breaking time]\label{thm:preshock}
Under the assumptions of this section let
$S_p(\ell)=\int_0^1\abs{\del u}^p\dd x$ be the structure functions of
the velocity $u=u(\cdot,\tstar)$, and let
\[
  I_p=\int_{\R}\bigl((X+1)^{1/3}-X^{1/3}\bigr)^{p}\dd X ,
\]
which is finite for $p>3/2$.
\begin{enumerate}
\item[\textup{(i)}] If $0<p<3/2$, then
  $S_p(\ell)/\ell^{p}\to\int_0^1\abs{u_x}^p\dd x\in(0,\infty)$.
\item[\textup{(ii)}]
  $S_{3/2}(\ell)/\bigl(\ell^{3/2}\abs{\log\ell}\bigr)\to
  2\sum_i(a_i/3)^{3/2}$.
\item[\textup{(iii)}] If $p>3/2$, then
  $S_p(\ell)/\ell^{1+p/3}\to I_p\sum_ia_i^{\,p}$.
\item[\textup{(iv)}]
  $\ell^{-2}\int_0^1(\del u)^3\dd x\to-I_3\sum_ia_i^{3}$, and
  $\int_0^1u(x,\tstar)^2\dd x=\int_0^1u_0(y)^2\dd y$.
\end{enumerate}
All limits are taken as $\ell\to0^+$. In particular the increments
have exponents
\begin{equation}\label{eq:preshock}
  \zeta_p=\min\Bigl(p,\ 1+\frac p3\Bigr)\qquad(p\ge0),
\end{equation}
and $\ell\,S_4(\ell)/S_2(\ell)^2\to
I_4\sum_ia_i^4\big/\bigl(I_2\sum_ia_i^2\bigr)^{2}$.
\end{theorem}

The proof divides the period into the neighbourhoods of the preshocks
and the smooth remainder and uses \cref{lem:preshock} in each part
(\cref{app:preshock}). The exponents \cref{eq:preshock} lie between
those of \cref{thm:transition}, $\min(p,1)\le\min(p,1+p/3)\le p$.
They are concave and nondecreasing, with $\zeta_3=2$. Below order
$3/2$ the ordinary velocity gradients determine the leading moment,
and above it the neighbourhoods of the preshocks dominate.

We call the increments intermittent when their flatness
$S_4/S_2^2$ diverges as $\ell\to0$. At breaking, $\ell S_4/S_2^2$ has
a positive limit, so the flatness diverges as $\ell^{-1}$, as rapidly
in powers of $\ell$ as after shocks form. At the same instant the
signed third moment is negative and of order $\ell^2$, so that
$\ell^{-1}\int_0^1(\del u)^3\dd x\to0$, and by (iv) the energy still
equals its initial value. At every later time the signed third moment
is at most $-c\ell$ for small $\ell$ (\cref{thm:transition}(ii)). In
this flow the increments thus become intermittent at the instant of
breaking, before any energy has been dissipated.

In the language of \cref{sec:real,sec:events}, the exponents
\cref{eq:preshock} have the algebraic form of the minimum in
\cref{thm:finite}, with the pairs $(\kappa,h)=(0,1)$ and $(1,1/3)$,
and $C(h)=\tfrac32(1-h)$ for $\tfrac13\le h\le1$. Finitely many
amplitude classes keep each $S_p$ between two multiples of
$\ell^{\zeta_p}$, so the factor $\abs{\log\ell}$ in (ii) lies beyond
their reach.

A scaling argument explains the two pairs and the logarithm.
Characteristics that start within a distance of order $s$ of $y_i$
reach an interval of width of order $s^3$, while their velocities
differ by order $s$. By \cref{lem:preshock}(b), the velocity gradient
at a distance $\abs{r}$ from a preshock is therefore close to
$-(a_i/3)\abs{r}^{-2/3}$ when $\abs{r}$ is small. For $\ell\ll\abs{r}\ll1$ the increment is then close to
$\ell\,u_x$, of order $\ell\abs{r}^{-2/3}$. An increment of order
$\ell^{h}$ thus arises at distances of order $\ell^{3(1-h)/2}$, and a
single point singularity produces every $h$ between $1/3$ and $1$. The
limiting values $h=1/3$ and $h=1$ correspond to the preshock region
and to the smooth region.

\begin{figure}[t]
\fig{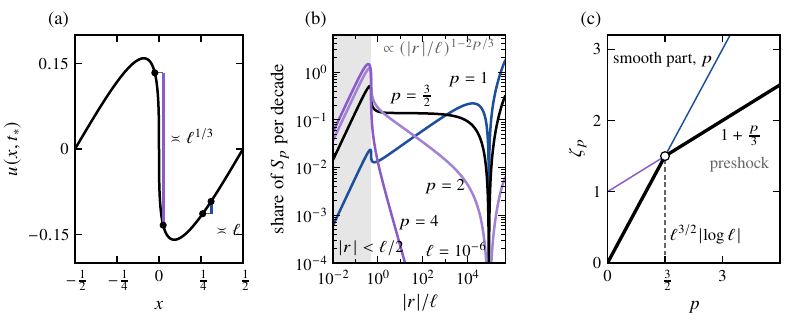}
\caption{Origin of the exponents at the breaking time, for the
potential of \cref{fig:hopflax} at $t=\tstar=1$. (a) The velocity
$u(x,\tstar)$ and two increments over the same separation
$\ell=0.05$. One straddles the preshock at $x=0$, and the other lies
where $u_x\ne0$. The scaling argument of \cref{sec:breakexp} assigns
them the orders $\ell^{1/3}$ and $\ell$. (b) Computed contributions
to $S_p(\ell)$ per decade of the distance $\abs{r}$ from the preshock,
at $\ell=10^{-6}$ and for $p=1$, $3/2$, $2$ and $4$. For $0<r\le1/2$
we plot
$(\log10)\,r\bigl[\abs{\del u(r-\ell/2)}^p+\abs{\del u(-r-\ell/2)}^p\bigr]/S_p(\ell)$.
Some plotted values exceed one. The
increment at distance $r$ extends from $r-\ell/2$ to $r+\ell/2$, and in
the shaded band it crosses the preshock. The notch occurs near an
extremum of $u$, where the computed centred increment changes sign.
The axis ends at the half
period, $\abs{r}=1/2$, so the curves account for almost all of each
$S_p$. For $\ell\ll\abs{r}\ll1$ the scaling argument of
\cref{sec:breakexp} gives a share proportional to
$(\abs{r}/\ell)^{1-2p/3}$. At $p=3/2$ the nearly horizontal part of the
curve illustrates the logarithmic contribution in
\cref{thm:preshock}(ii). (c) The powers associated with the smooth
region and with the preshock are $\ell^{p}$ and $\ell^{1+p/3}$. The
smaller exponent gives \cref{eq:preshock} (thick line). At their
intersection, $p=3/2$, an additional logarithmic factor occurs. We
evaluate the velocity by bisection at fixed time and $S_p$ by
Gauss--Legendre quadrature.}
\label{fig:anatomy}
\end{figure}

In the same approximation, the distances between $\abs{r}$ and
$\abs{r}+\dd r$ contribute about $\ell^{p}\abs{r}^{-2p/3}\dd r$ to
$S_p$. For $p>3/2$ the preshock region dominates, and for $p<3/2$ the
smooth region dominates. At $p=3/2$ the contribution is about
$\ell^{3/2}\dd r/\abs{r}$, so equal logarithmic intervals of distance
contribute equally. The decades between $\ell$ and $1$ then give the
factor $\abs{\log\ell}$ of \cref{thm:preshock}(ii)
(\cref{fig:anatomy}).

Part (iii) with $p=2$ gives $\zeta_2=5/3$. For a single preshock this
corresponds to the decay $k^{-4/3}$ of the Fourier amplitudes found by
\citet{ff83}. The corresponding energy spectrum is proportional to
$k^{-8/3}$, and \citet{pelinovsky13} obtained this spectrum for
breaking Riemann waves.

The steep gradients near the preshocks also have a simple
description at the breaking time.

\begin{proposition}[steep gradients at the breaking time]\label{prop:gradients}
Under the assumptions of this section, the length of the set of
$x\in[0,1)$ with $u_x(x,\tstar)<-g$ is asymptotic to
\[
  2\sum_i\Bigl(\frac{a_i}{3g}\Bigr)^{3/2}\qquad(g\to\infty).
\]
\end{proposition}

The proof sandwiches the set near each preshock between two intervals
given by \cref{lem:preshock}(b), and uses the bound $\abs{u_x}\le C$
away from the preshocks (\cref{app:preshock}).

The length in \cref{prop:gradients} is the fraction of a period that
a spatial measurement at the instant of breaking assigns to gradients
below $-g$. Each preshock contributes on both sides of its point of
maximum compression, with a coefficient set by its cube-root profile.

In statistical Burgers turbulence, preshocks produce a tail
proportional to $g^{-7/2}$ in the probability density of large
negative gradients. The probability of a gradient below $-g$ is then
proportional to $g^{-5/2}$. \Citet{ekms97} predicted this tail for the
forced equation, \citet{eve00} derived it in the inviscid limit, and
\citet{bf00} found it in the decaying case. That law concerns an
ensemble of flows and combines the neighbourhoods of preshocks in
space and in time. \Cref{prop:gradients} concerns one profile at one
instant, and there the fraction decreases as $g^{-3/2}$.

\subsection{Compensated structure functions for the cosine potential}\label{sec:numerics}

The limits of \cref{thm:preshock} describe the smallest separations.
To show how they are approached, we evaluate the structure functions
of the cosine potential numerically. We compute the velocity at each
$(x,t)$ from the scalar equation $x=y+t\,u_0(y)$. We solve it by
bisection on the branch that contains the minimiser of
\cref{eq:hopflax}, with $64$ steps. Near the preshock
a series expansion of $y+t\,u_0(y)$ avoids cancellation.

The structure function $S_p(\ell)$ is a one-dimensional integral. We
evaluate it by Gauss--Legendre quadrature with $12$ nodes on each
panel. The panel widths decrease by the factor $0.7$ towards the
singular points and towards the zeros of the increment. For $I_p$ we
replace the integrand beyond $\abs{X}=10^{6}$ by
$3^{-p}\abs{X}^{-2p/3}$ and integrate this term exactly.

A second rule, with $16$ nodes on a different set of panels, changes the
quantities in \cref{tab:check} by less than $10^{-10}$ in relative
terms. An independent calculation uses 30-digit arithmetic and
tanh--sinh quadrature in the Lagrangian variable $y$. It reproduces
every entry of \cref{tab:check} and the local exponents quoted below
to the digits shown.

\Cref{tab:check} compares the compensated quantities of
\cref{thm:preshock} at three separations with the theoretical values.
All entries approach the values in the last column as $\ell$
decreases.

\begin{table}[t]
\caption{The compensated quantities of \cref{thm:preshock} and the
theoretical values, for the potential of \cref{fig:hopflax} at $t=\tstar$, where
$a_1\approx0.5337$. For $p=3/2$ the table gives the change in
$S_{3/2}/\ell^{3/2}$ between $10\ell$ and $\ell$, divided by $\log10$.
For this row the last column gives the coefficient of
\cref{thm:preshock}(ii) as the theoretical comparison value, and the
approach to it is a numerical observation. The entries at finite
separations are numerical evaluations.}
\label{tab:check}
\centering\small
\begin{tabular}{@{}lrrrl@{}}
\toprule
Quantity & $\ell=10^{-4}$ & $10^{-5}$ & $10^{-6}$ & Theory\\
\midrule
$S_{1/2}/\ell^{1/2}$ & $0.6699$ & $0.6697$ & $0.6696$ &
  $\int_0^1\abs{u_x}^{1/2}\dd x\approx0.6696$\\
$\Delta\bigl(S_{3/2}/\ell^{3/2}\bigr)/\Delta\abs{\log\ell}$ &
  $0.15074$ & $0.15020$ & $0.15008$ & $2\,(a_1/3)^{3/2}\approx0.15005$\\
$S_2/\ell^{5/3}$ & $0.8592$ & $0.8841$ & $0.8956$ & $a_1^2I_2\approx0.9056$\\
$S_4/\ell^{7/3}$ & $0.4240$ & $0.4273$ & $0.4281$ & $a_1^4I_4\approx0.4283$\\
$\ell^{-2}\int_0^1(\del u)^3\dd x$ & $-0.5463$ & $-0.5502$ & $-0.5511$ &
  $-a_1^3I_3\approx-0.5513$\\
$\ell\,S_4/S_2^2$ & $0.5743$ & $0.5467$ & $0.5336$ & $I_4/I_2^2\approx0.5222$\\
\bottomrule
\end{tabular}
\end{table}

\begin{figure}[t]
\fig{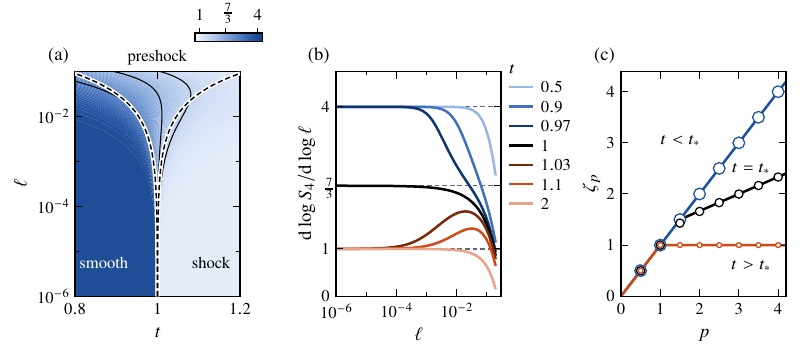}
\caption{Exponents through the breaking time, for the potential of
\cref{fig:hopflax} ($\tstar=1$). (a) Estimates of the local exponent of
$S_4$ against time and separation. Thin black contours mark the levels
$3$, $2$ and $3/2$, from left to right where they are
distinguishable, and the dashed curves show
$\ell=\abs{t-\tstar}^{3/2}$. Well below these curves, the estimates
approach $4$ before breaking and $1$ afterwards. At $t=\tstar$ they
approach $7/3$, the limiting exponent at breaking, as $\ell$
decreases. The range of times with intermediate values narrows as
$\ell$ decreases.
(b) Estimates of the local exponent of $S_4$
against the separation at the seven times indicated. Darker shades
are closer to $\tstar$, and dashed lines give $4$, $7/3$ and $1$. (c) The limiting exponents before breaking (blue),
at breaking (black) and afterwards (orange), from
\cref{thm:transition,thm:preshock}. The three curves coincide for
$0\le p\le1$, and the curves before and at breaking also coincide for
$1<p\le3/2$. The open circles give estimates of the local exponents
at $\ell=10^{-5}$ for $t=0.5$ (large), $1$ (medium) and $2$ (small).
We evaluate the Hopf--Lax velocity independently at each time and
integrate the absolute powers of its increments as in
\cref{sec:numerics}. We estimate the derivatives by centred
differences with
$r=10^{0.1}$ in (a), $1.25$ in (b) and $1.5$ in (c).}
\label{fig:transition}
\end{figure}

We estimate the local exponent $\dd\log S_p/\dd\log\ell$ by the
centred difference
\[
  \frac{\log S_p(r\ell)-\log S_p(\ell/r)}{2\log r}
\]
with a ratio $r>1$. \Cref{fig:transition}(c) shows these estimates at
$\ell=10^{-5}$ with $r=1.5$. At $t=\tstar$ the estimates and the
limiting exponents \cref{eq:preshock} are
\[
  \begin{array}{lcccccccc}
    p & 1/2 & 1 & 3/2 & 2 & 5/2 & 3 & 7/2 & 4\\
    \text{estimated local} & 0.50 & 1.00 & 1.43 & 1.66 & 1.83 & 2.00 & 2.17 & 2.33\\
    \text{limiting} & 0.5 & 1 & 1.5 & 1.667 & 1.833 & 2 & 2.167 & 2.333
  \end{array}.
\]
At $t=0.5$ and $t=2$ the estimates agree with the exponents $p$ and
$\min(p,1)$ of \cref{thm:transition} to within $0.002$.

The logarithmic correction accounts closely for the observed shortfall
at $p=3/2$. For a function of the form
$f(\ell)=A\,\ell^{3/2}(\abs{\log\ell}+K)$ with $A>0$, the local
exponent at each $0<\ell<1$ with $\abs{\log\ell}+K>0$ is exactly
$3/2-1/(\abs{\log\ell}+K)$. For the cosine potential the effective
offset
\[
  K_{\mathrm{eff}}(\ell)=\frac{S_{3/2}(\ell)}{2\,(a_1/3)^{3/2}\ell^{3/2}}
  -\abs{\log\ell}
\]
has the numerical value $K_{\mathrm{eff}}(10^{-6})\approx2.74$. With
$K=2.74$ the formula gives the local exponent $1.5-0.070=1.43$ at
$\ell=10^{-5}$, in agreement with the estimate above.

\subsection{Continuity in time}\label{sec:continuity}

At a fixed separation, the structure functions change continuously
through the breaking time, although the limiting exponents of orders
$p>1$ change discontinuously.

\begin{proposition}[continuity in time]\label{prop:continuity}
Let $\psi$ be continuous with $\abs{\psi}\le B$, let $t_0>0$, and
suppose that for every $x$ the function minimised in
\cref{eq:hopflax} at time $t_0$ has a unique minimiser $y_0(x)$. For
each $t>0$ let $y(\cdot,t)$ be a Hopf--Lax selection and
$u=(x-y(x,t))/t$. Then, as $t\to t_0$, $y(x,t)\to y_0(x)$ and
$u(x,t)\to(x-y_0(x))/t_0$ for every $x$, and $S_p(\ell,t)$ tends to
the structure function of $(x-y_0(x))/t_0$ for every $p\ge0$ and
every $\ell$. Under the assumptions of this section the hypothesis
holds at $t_0=\tstar$. With equivariant selections and
$Q_p(\ell,t)=\log S_p(\ell,t)/\log\ell$, every $p>0$ then has
\[
  \lim_{t\uparrow\tstar}\,\lim_{\ell\to0^+}Q_p=p,\qquad
  \lim_{t\downarrow\tstar}\,\lim_{\ell\to0^+}Q_p=\min(p,1),\qquad
  \lim_{\ell\to0^+}\,\lim_{t\to\tstar}Q_p=\min\Bigl(p,\ 1+\frac p3\Bigr).
\]
\end{proposition}

The bound $(x-y)^2\le4Bt$ of \cref{prop:hopflax}(b) confines the
minimisers for $t$ near $t_0$. Every cluster point of $y(x,t)$
minimises the function at $t_0$, so it equals $y_0(x)$, and dominated
convergence gives the structure functions (\cref{app:preshock}).
\Cref{lem:preshock}(a) supplies the uniqueness at $\tstar$, and the
iterated limits follow from \cref{thm:transition,thm:preshock}. For
$p>3/2$ the last limit is $1+p/3$, which differs from both limits
taken in the other order.

Fix $p>0$ and $r>0$ with $r\ne1$. For every sufficiently small $\ell$,
the fitted slope $\log\bigl(S_p(r\ell,t)/S_p(\ell,t)\bigr)/\log r$ is
therefore continuous in time at a nondegenerate breaking time. The order in which
the temporal and spatial resolutions increase matters for its
interpretation. At fourth order, for example, the limiting exponent at
a fixed time is $4$ before breaking and $1$ afterwards. At $\tstar$,
\cref{thm:preshock}(iii) gives $S_4(r\ell)/S_4(\ell)\to r^{7/3}$, so
the fitted slope tends to $7/3$ as $\ell\to0$.

\subsection{Similarity near the breaking time}\label{sec:similarity}

A single nondegenerate preshock has a self-similar neighbourhood in
space and time. In this subsection $N=1$, so that $y_1$ is the only
point of maximum compression in a period. Let $\theta=t-\tstar$,
$x_1(t)=y_1+t\,u_0(y_1)$ and $s=y-y_1$. Near the preshock the
relation $x=y+t\,u_0(y)$ reads $x-x_1(t)\simeq-m\theta s+(b_1/m)s^3$.
Both terms are of order $\abs{\theta}^{3/2}$ when $s$ is of order
$\abs{\theta}^{1/2}$.

\Citet{ff83} derived this cubic approximation of the characteristic
map, which we call the cubic normal form. They found a range
$k^{-4/3}$ in the Fourier amplitudes on either side of $\tstar$, with
an upper wavenumber proportional to $\abs{\theta}^{-3/2}$. We write
$U_-$ before breaking and $U_+$ after it, with
\[
  U_\pm(X)=-m\,\sigma_\pm(X),
\]
where $\sigma_-(X)$ is the real root of $(b_1/m)\sigma^3+m\sigma=X$.
For $X\ne0$, $\sigma_+(X)$ is the root of $(b_1/m)\sigma^3-m\sigma=X$
that has the sign of $X$, and $\sigma_+(0)=0$.

The profile $U_+$ has a jump at $X=0$, from $m^2/b_1^{1/2}$ on the
left to $-m^2/b_1^{1/2}$ on the right. Both profiles are asymptotic
to $-a_1X^{1/3}$ as $\abs{X}\to\infty$. For $p>3/2$ and $\xi>0$ the
integral in
\begin{equation}\label{eq:collapse}
  \Phi_p^{\pm}(\xi)=\xi^{-1-p/3}\int_{\R}
  \bigabs{U_\pm(X+\xi)-U_\pm(X)}^{p}\dd X
\end{equation}
is finite, and $\Phi_p^\pm(\xi)>0$. The value $U_+(0)$ does not
affect $\Phi_p^+$.

\begin{theorem}[similarity near the breaking time]\label{thm:similarity}
Under the assumptions of this section, let $N=1$, let $p>3/2$ and
$\xi>0$, and let $y(\cdot,t)$ be a Hopf--Lax selection at each time
$t>0$. As $\theta\to0$,
\[
  \abs{\theta}^{-1/2}\bigl(u(x_1(t)+\abs{\theta}^{3/2}X,\,t)-u_0(y_1)\bigr)
  \to U_\pm(X)
\]
for every $X$ ($X\ne0$ after breaking), and
\[
  \frac{S_p\bigl(\xi\abs{\theta}^{3/2},\,\tstar+\theta\bigr)}
  {\bigl(\xi\abs{\theta}^{3/2}\bigr)^{1+p/3}}\ \to\ \Phi_p^{\pm}(\xi),
\]
with the sign $-$ for $\theta\to0^-$ and $+$ for $\theta\to0^+$.
Moreover $\Phi_p^\pm(\xi)\to a_1^pI_p$ as $\xi\to\infty$,
$\Phi_p^{-}(\xi)/\xi^{2p/3-1}\to\int_{\R}\abs{U_-'}^p\dd X$ and
$\Phi_p^{+}(\xi)/\xi^{-p/3}\to\bigl(2m^2/b_1^{1/2}\bigr)^p$ as
$\xi\to0^+$.
\end{theorem}

The selection may differ from one time to another, and it need not
be equivariant. Two Hopf--Lax selections at the same time differ at
most at countably many points, so the structure functions do not
depend on the choice. At small $\xi$, the functions
$\xi^{1+p/3}\Phi_p^-(\xi)$ and $\xi^{1+p/3}\Phi_p^+(\xi)$ behave as
$\xi^p$ and $\xi$, in agreement with the exponents $p$ and $1$ of
\cref{thm:transition}. As $\xi\to\infty$, both $\Phi_p^-(\xi)$ and
$\Phi_p^+(\xi)$ tend to the prefactor $a_1^pI_p$ of
\cref{thm:preshock}.
The proofs of \cref{thm:similarity,cor:simflat} are in
\cref{app:preshock}.

\begin{corollary}[flatness near the breaking time]\label{cor:simflat}
Under the assumptions of \cref{thm:similarity}, put
$R^\pm(\xi)=\Phi_4^\pm(\xi)/\Phi_2^\pm(\xi)^2$ and
$\ell=\xi\abs{\theta}^{3/2}$. As $\theta\to0^\pm$,
\[
  \frac{\ell\,S_4(\ell,\tstar+\theta)}{S_2(\ell,\tstar+\theta)^2}
  \to R^\pm(\xi).
\]
As $\xi\to\infty$, $R^\pm(\xi)\to I_4/I_2^2$. As $\xi\to0^+$,
$R^+(\xi)\to1$ and
\[
  \frac{R^-(\xi)}{\xi}\to
  \frac{\int_{\R}\abs{U_-'}^4\dd X}{\bigl(\int_{\R}\abs{U_-'}^2\dd X\bigr)^2}.
\]
\end{corollary}

In the similarity limit, the compensated flatness $\ell S_4/S_2^2$ thus
depends, for fixed initial data, only on $\xi=\ell/\abs{t-\tstar}^{3/2}$
and on the side of the breaking time. As $\xi\to\infty$, both $R^+$ and $R^-$ tend to
$I_4/I_2^2$, the limit at breaking. As $\xi\to0$, $R^+$ tends to one,
the value for an isolated jump. Before breaking, $R^-$ is asymptotic
to a multiple of $\xi$, as for a velocity that is smooth on the scale
$\ell$.

The similarity variable identifies a crossover separation of order
$\abs{t-\tstar}^{3/2}$. The limit $t\to\tstar^-$ at fixed $\xi$,
followed by the limit $\xi\to\infty$, gives the compensated flatness
at breaking. In this order of limits, the $\ell^{-1}$ scaling
of the flatness appears before any singularity forms. At each fixed
earlier time, by contrast, the flatness remains bounded as $\ell\to0$
(\cref{thm:transition}). For small $\xi$ the two limiting functions
distinguish smooth flow from flow with shocks. The crossover moves to
smaller separations as $t$ approaches $\tstar$.

\begin{figure}[t]
\fig{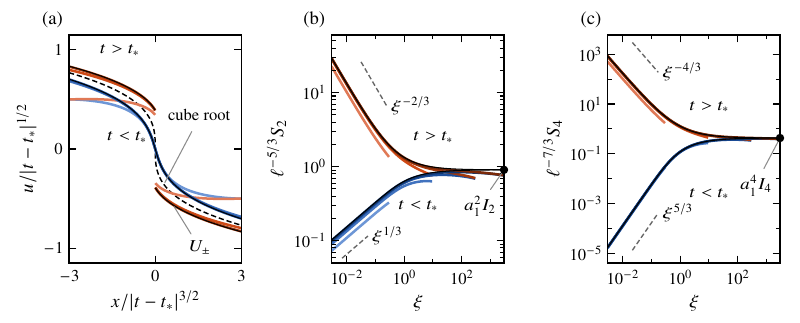}
\caption{Similarity near the breaking time, for the potential of
\cref{fig:hopflax}. (a) Rescaled velocities before breaking (blue) and
afterwards (orange). The three time differences $\abs{t-\tstar}$ are
$10^{-1}$, $10^{-2}$ and $10^{-3}$, from light to dark. For this
potential $x_1(t)=0$ and $u_0(y_1)=0$, so the rescaled variables are
$x/\abs{t-\tstar}^{3/2}$ and $u/\abs{t-\tstar}^{1/2}$. Thin black
curves give $U_-$ and the two branches of $U_+$ for $X\ne0$. After
breaking, the velocity limit of \cref{thm:similarity} holds for
$X\ne0$. The dashed curve gives the cube-root law $-a_1X^{1/3}$.
(b,~c) Structure functions of orders
$2$ and $4$ divided by $\ell^{1+p/3}$, against
$\xi=\ell/\abs{t-\tstar}^{3/2}$. The four time differences are
$10^{-1}$, $10^{-2}$, $10^{-3}$ and $10^{-4}$, from light to dark, and
only separations $\ell\le10^{-2}$ are shown. Thin black curves give the
functions $\Phi_p^{\pm}$ of \cref{eq:collapse}. Short dashed segments
show the slopes of the limits as $\xi\to0$. Dots at the right edge
mark the common limit $a_1^pI_p$ as $\xi\to\infty$
(\cref{thm:similarity}), equal to the prefactor at breaking
(\cref{thm:preshock}). We evaluate the Hopf--Lax structure
functions as in \cref{fig:transition} and compute $\Phi_p^\pm$ from
\cref{eq:collapse}.}
\label{fig:collapse}
\end{figure}

\Cref{fig:collapse} compares these limits with structure functions
computed from the Hopf--Lax velocity by quadrature, at four distances
from $\tstar$ on each side. The rescaled velocity profiles approach
$U_\pm$, and at fixed $\xi$ the compensated structure functions of
orders $2$ and $4$ approach $\Phi_p^{\pm}$ as $t\to\tstar$. We
measure the agreement by the relative difference
$\bigabs{S_p(\ell,t)/\bigl(\ell^{1+p/3}\Phi_p^{\pm}(\xi)\bigr)-1}$. For
$\abs{t-\tstar}=10^{-4}$ the range $0.1\le\xi\le100$ corresponds to
$10^{-7}\le\ell\le10^{-4}$. At the points evaluated in this range, the
largest relative differences are about $1$ per cent for $p=4$ and $5$
per cent for $p=2$. At $\xi=3\times10^{3}$, where $\ell=3\times10^{-3}$,
they reach about $9$ and $16$ per cent.

Near the breaking time, a fitted exponent can differ from both
limiting exponents. At $t=0.9999$, the slope of $\log S_4$ against $\log\ell$ between
$8\times10^{-4}$ and $1.25\times10^{-3}$ is about $2.311$, and the
local exponent at $\ell=10^{-3}$ has the same value. Both lie below
$7/3$, the exponent at breaking, and below $4$, the exponent at this
fixed time.

\section{Discussion}\label{sec:discussion}

\subsection{What the four-fifths law constrains}

Under the classical inertial-range assumptions the ratio
$B_3(\ell)/\ell$ fixes the mean energy flux. The contributions of
positive and negative increments to $B_3$ can compensate one another
to different degrees. For the families of \cref{thm:realisation}
with $\zeta_3<1$, their combined absolute third moment exceeds
$c\ell$ by a factor that diverges as $\ell\to0$. An upper bound of
order $\ell$ on this absolute moment gives $\zeta_3=1$.

For one-scale statistics, \cref{cor:char} specifies the full
restriction on the exponents. The convention $S_0=1$ gives
$\zeta_0=0$ and H\"older's inequality gives concavity. Bounded
increments give monotonicity, and the signed law adds $\zeta_3\le1$.
At fixed $c$ the construction realises every exponent function that
satisfies these conditions. This includes both Kolmogorov scaling and the strictly
concave exponents of \citet{sl}.

The range of possible flatness illustrates the physical freedom
that these conditions allow. At the same $B_3=-c\ell$, the
constructed Kolmogorov family has flatness $3/2$. The family with
Burgers exponents has flatness asymptotic to $1/(2\ell)$, the largest
growth in powers of the separation that the bound
\cref{eq:flatness-bound} allows. The flatness of the constructed
She--Leveque family has the exponent $\zeta_4-2\zeta_2\approx-0.11$,
between these two cases (\cref{fig:realisation}(f)).

Saturation also takes two forms. For concave nondecreasing exponents,
equality at two positive orders implies a plateau from the lower order
onwards (\cref{prop:convex}(v)). A strictly increasing exponent
function can instead approach a finite limit without reaching it
(\cref{rem:numbers}).
Bounded increments with the exact signed law realise both forms.

Further information about the frequency of intense events can
restrict the exponents. For the amplitude of \cref{prop:tail},
the entire cumulative law is available. At each order $p>0$,
the minimum of $ph+C(h)$ specifies the balance between the size
of an increment and its probability. For finitely many amplitude
classes, changes in the dominant class give piecewise linear
exponents (\cref{thm:finite}).

A less detailed measurement can also be useful. Suppose that
events of probability at most $K\ell^\kappa$ contribute at least
$a\ell$ to $S_3$, with $a,K>0$. For $0<\kappa\le1$ this
concentration reduces the upper bound on $\zeta_p$ by
$\kappa(p-3)/3$ at every $p>3$ (\cref{prop:concentration}).
In a spatial interpretation of the $\beta$-model, the same
reduction follows from the dimension of the active regions.
The probability formulation applies directly to samples of
increments.

Exact similarity and the dependence between successive scales
supply different information. Common prefactors at two distinct
separations make the exponents real-analytic on $(0,\infty)$
(\cref{prop:analytic}). For amplitudes in $[0,1]$, unit prefactors at
every separation $0<\ell<1$ characterise the Bernstein functions
(\cref{prop:bernstein}). Within this class the She--Leveque
exponents arise from a log-Poisson distribution \citep{dub,sw}.
For independent identically distributed multipliers, the multiplier
law and the scale ratio determine each exponent for which the required
moment is finite and positive (\cref{thm:cascade}).

The dynamics of Burgers flow give a further way to select the
exponents. A single downward jump, together with the bound on
positive increments and periodicity, suffices for
$\zeta_p=\min(p,1)$. The jump formula also fixes the coefficient
of the signed third moment. At a nondegenerate breaking time the
velocity has H\"older exponent $1/3$ at isolated points.
The scaling argument of \cref{sec:breakexp} explains how the
shrinking neighbourhoods of the preshocks influence the third
moment.
\Cref{thm:preshock} gives the resulting signed third moment, of order
$\ell^2$.

The connection between energy transfer and regularity also
underlies Onsager's conjecture for weak solutions of the Euler
equations \citep{onsager49}. Spatial regularity above one third,
with suitable time integrability, implies energy conservation
\citep{eyink,cet}. Below this threshold, \citet{onsager} constructed
weak solutions whose total kinetic energy varies in time. The Burgers preshock
illustrates the additional role of the spatial extent of the
singularities at the threshold itself.

For the Navier--Stokes equations, rigorous forms of the four-fifths
law specify the averages under which the signed moment measures
energy transfer. The results below use averages over positions and
directions on the three-dimensional torus. They take the limit of
vanishing viscosity before the upper end of the inertial range
tends to zero.

\Citet{four} consider stationary martingale solutions with a
Gaussian forcing that is white in time, and they assume weak
anomalous dissipation. They prove that the expected signed third moment divided by $\ell$ tends
uniformly over the inertial range to $-4\varepsilon/5$, where
$\varepsilon$ is the mean energy input.

For forced Leray--Hopf solutions with suitable uniform bounds,
\citet{hpzz25} prove a time-integrated law. Let $E_\nu(t)$ be the
initial energy plus the work of the forcing up to time $t$, less the
energy at $t$, for the solution at viscosity $\nu$. The time integral
of the averaged ratio up to $t$ then differs from $-(4/5)E_\nu(t)$ by
an error that vanishes in $L^q(0,1)$ for every $1\le q<\infty$. The
error is uniform over the inertial range in the limits described
above.

For weak Euler solutions the local energy balance of \citet{dr}
identifies the energy dissipation associated with rough velocities.
Under suitable integrability assumptions, the direction-averaged
longitudinal third moment divided by $\ell$ converges in
distributions to $-4/5$ times the local dissipation
\citep{eyink03,exact}.

Each form of the law identifies a choice of averages for the
study of intermittency. For example, the local Euler law gives
the flux bound \cref{eq:flux} after averaging with a smooth
nonnegative space-time weight of unit integral and nonzero
weighted dissipation. With the same averaging procedure one can
measure the absolute third moment and the share contributed by
rare events. These are the quantities that enter
\cref{thm:constraints,prop:concentration}.

\subsection{Implications for measurements and models}
\label{sec:practice}

The moment inequalities give consistency tests for measured or
modelled limiting exponents. For bounded increments with a flux
bound, the exponents must be concave and nondecreasing, with
$\zeta_0=0$ and $\zeta_3\le1$. A test across orders on opposite
sides of three is particularly useful. By \cref{eq:cross}, a
measurement of $\zeta_2$ gives
\[
  \zeta_p\le\frac p3-(p-3)\Bigl(\zeta_2-\frac23\Bigr)
  \qquad(p>3).
\]

For $\zeta_2=0.72$, the value approached in the simulations of
\citet{dns}, this bound and monotonicity confine $\zeta_6$ to the
interval $[1,1.84]$ for bounded one-scale increments with $\zeta_3=1$.
Every value in this interval occurs at each fixed $c$
(\cref{rem:numbers}), and the bound also implies divergent flatness
(\cref{cor:flatness}).

The width of this interval matters for synthetic turbulent inflows
and models of unresolved fluctuations. For example, \citet{wind}
compared intermittent and Gaussian inflows with the same
second-order statistics in aeroelastic simulations of a 10~MW
wind turbine. With intermittent inflow, short-lived extreme loads
were on average 20 to 30 per cent more frequent across the wind
speeds considered. Such comparisons give a reason to test
high-order moments and exceedance probabilities alongside the
second-order statistics of a model.

The construction in \cref{sec:real} supplies reference models for
these tests. For prescribed exponents and $c$, \cref{prop:tail} gives
the frequency of large amplitudes in the constructed family.
\Cref{eq:tail-increment} gives the exact distribution of
$\abs{X_\ell}$. A complementary test
measures the fraction of $S_3$ carried by a prescribed fraction of the
largest increments.

A measured exponent usually comes from a fit over a finite interval
of separations. The bounds above concern the limit in
\cref{eq:intro-exponent}. A scale-dependent prefactor can shift a
fitted slope enough to affect a comparison between models.
The choice of interval and its distance from the dissipation
range therefore enter the interpretation of such a comparison.

An exact example is the amplitude constructed for the Burgers
exponents $\min(p,1)$. Its first moment is
\[
  M_1(\ell)=\ell\,(1+\abs{\log\ell}).
\]
The exponent is one, and the logarithm changes the slope at every
finite separation. The structure function at order $3/2$ in
Burgers flow at a nondegenerate breaking time provides a second
example of a logarithmic correction.

The size of this effect can be compared with the difference between
two classical predictions. For the constructed She--Leveque family
at $\ell=10^{-3}$, the local slope at second order falls short of the
limiting exponent by $0.0555$ (\cref{sec:tail}). The She--Leveque and
Kolmogorov predictions at this order differ by about $0.0293$.
\Cref{prop:bernstein} gives a second She--Leveque family with exact
power laws and the same signed third moment. Applying the same
estimator to these two families isolates the effect of the
scale-dependent prefactor.

Other examples test different features of an estimator. For the
discrete cascade of \cref{thm:cascade}, the compensated structure
function $S_p/\ell^{\zeta_p}$ is periodic in $\log\ell$ with period
$\log\lambda$. The endpoints of a fitting interval can therefore lie
at different positions within the cascade steps. For the Burgers sawtooth,
\cref{prop:sawtooth} gives the structure functions at every
separation and the exact correction to the third-order law.

The breaking wave provides a test in which the velocity profile
itself evolves. The limiting exponents and the leading coefficients
at breaking are known at every positive order
(\cref{thm:preshock}). For the cosine potential, the numerical
evaluations in \cref{tab:check} allow a comparison of compensated
moments at several separations with their limiting values.
The estimates in \cref{fig:transition} also illustrate the effect
of the logarithm at order $3/2$.

In a transient flow the time of observation matters as much as the
interval of separations. For example, at a nondegenerate breaking
time the fourth-order exponent is $7/3$. At any fixed earlier time
it is $4$, and at any fixed later time it is $1$.
The structure functions at fixed separation pass continuously
through the transition (\cref{prop:continuity}).
For a single nondegenerate preshock, \cref{thm:similarity} gives a
crossover separation of order $\abs{t-\tstar}^{3/2}$ for $p>3/2$.
Comparisons at fixed $\ell/\abs{t-\tstar}^{3/2}$ separate this
effect of temporal resolution from the change in the limiting
exponents.

In this flow the increments become intermittent before any energy is
dissipated. At breaking the flatness
already grows as $\ell^{-1}$, while $B_3(\ell)/\ell$ tends to zero
and the energy equals its initial value. After breaking the flatness
has the same power of $\ell$, while $B_3(\ell)/\ell$ tends to
$-12\varepsilon$. Here $12\varepsilon$ is the sum of the cubed jump
magnitudes, and for a piecewise smooth entropy solution $\varepsilon$
is the rate of energy dissipation between shock interactions.

Before breaking, the similarity limit followed by the limit
$\xi\to\infty$ gives the compensated flatness at breaking
(\cref{cor:simflat}). In this order of limits, the $\ell^{-1}$ scaling
of the flatness appears before any singularity forms.
A simultaneous measurement of flatness and the signed third moment
can distinguish these stages of the evolution.

\subsection{Directions for further work}

The next step from one-scale statistics to a spatial field is to
impose consistency between adjacent increments.
\Cref{prop:onescale} gives an explicit family that violates this
condition. For the constructed Kolmogorov family, sums of two adjacent
increments at separation $\ell$ take values outside the support of the
distribution at $2\ell$.

A natural extension is to characterise the families of centred
distributions that occur as the increment laws of a stationary
ergodic random function on $\R$. One can prescribe a common bound
on their supports and a third moment $-c\ell$ at each separation
$0<\ell<1$. The increment identity in \cref{sec:onescale} gives a
first condition on the joint distributions at neighbouring points.
Ergodicity would allow a comparison with spatial averages along a
single realisation.

In three dimensions the corresponding problem concerns homogeneous
isotropic incompressible velocity fields with finite mean kinetic
energy. One objective is to determine which exponents in
\cref{cor:char} occur for bounded longitudinal increments of such
fields. A joint description of longitudinal and transverse
increments would permit a comparison of their saturation at high
orders. The measurements of \citet{exp} and the simulations of
\citet{dns} suggest such saturation.

For exact power laws a further problem is to characterise the pairs
of functions $(A_p,\zeta_p)$ for which bounded increments satisfy
\[
  \E\abs{X_\ell}^{p}=A_p\,\ell^{\zeta_p}
  \qquad(p>0,\ 0<\ell<1),
\]
with $A_p>0$ independent of separation. Real analyticity gives a
necessary condition on the exponents (\cref{prop:analytic}).
The Bernstein characterisation for unit prefactors provides a
class against which to compare more general choices of $A_p$.

The breaking-time analysis suggests an extension to scalar
conservation laws with a strictly convex flux. The local form of
the characteristic map provides a starting point for the
calculation of the structure functions. For strictly hyperbolic,
genuinely nonlinear systems, \citet{acg25} describe the local
structure of nondegenerate shock formation. A corresponding
calculation for the increments of individual physical variables
would identify how their exponents depend on the characteristic
family in which the shock forms.

For viscous Burgers flow a natural objective is to obtain estimates
at a fixed time near $\tstar$, uniform in the viscosity $\nu$.
\Citet{cg23} constructed matched asymptotic expansions at
nondegenerate shock formation, with an inner region of width
proportional to $\nu^{3/4}$. The time-averaged estimates of
\citet{borit} give a further point of comparison. The proposed
calculation concerns the structure functions that follow from such
expansions: how viscosity rounds the preshock and changes the
logarithmic contribution at $p=3/2$. The inviscid similarity
functions provide reference profiles for the competition between the
viscous scale and $\abs{t-\tstar}^{3/2}$.

Other models offer routes from dynamics to anomalous scaling.
In the passive-scalar model of \citet{kraichnan}, perturbative
calculations relate anomalous exponents to zero modes of the
equations for scalar correlations \citep{scalar,modes}.
Perturbative theories of stochastic shell models provide a
nonlinear setting for this question \citep{mt,shell}.
In each case the distribution of large increments offers a way
to relate the dynamical calculation to the bounds in
\cref{sec:events}.

A further objective is to formalise the averaged four-fifths laws
of \citet{four} and \citet{hpzz25}, together with the local energy
balance of \citet{dr}. This would make the averaging operations
and the order of the viscosity and separation limits explicit in
the formal statements. A subsequent step would connect these laws
to estimates of the concentration of the third absolute moment.

\section{Conclusions}\label{sec:conclusion}

For one-scale statistics we have characterised the
structure-function exponents compatible with bounded centred
increments and the four-fifths law. At each fixed $c>0$, the
signed law $B_3(\ell)=-c\ell$ admits precisely the concave
nondecreasing exponent functions with $\zeta_0=0$ and
$\zeta_3\le1$. The inequality at order three allows for cancellation
between positive and negative increments. An upper bound of order
$\ell$ on the third absolute moment gives $\zeta_3=1$.

At fixed $c$, the same signed third-moment law admits Kolmogorov
scaling, anomalous scaling and saturation at high orders. With
$\zeta_2=0.72$ and $\zeta_3=1$, the sixth-order exponent can take any
value from $1$ to $1.84$. The distribution of large increments
provides further information. Suppose that events of probability at
most $K\ell^\kappa$ contribute at least $a\ell$ to $S_3$, with $a$,
$K$ and $\kappa$ positive. The upper bound $p/3$ on $\zeta_p$ then
decreases by $\kappa(p-3)/3$ at every order $p>3$.

The construction gives an exact relation between amplitude
probabilities and moment exponents. Exact power laws impose
additional restrictions. For amplitudes in $[0,1]$, unit prefactors at
every separation $0<\ell<1$ characterise the Bernstein functions. In a
cascade with independent identically distributed multipliers, their
distribution and the scale ratio determine the exponents wherever the
required moments are finite and positive. Among the log-normal exponent functions
only Kolmogorov's case is consistent with bounded increments at
all orders.

In periodic inviscid Burgers flow the dynamics select the
exponents. For smooth nonconstant initial potentials they change
from $p$ before breaking to $\min(p,1)$ afterwards. Once shocks
form, the velocity jumps determine the leading structure functions
above order one. Their signed cubes give the third-order law
$B_3(\ell)\sim-12\varepsilon\ell$, where $12\varepsilon$ is the sum of
the cubed jump magnitudes in one period. For a piecewise smooth
entropy solution, $\varepsilon$ is the rate at which the shocks
dissipate energy in one period, between shock interactions.

At a nondegenerate breaking time, cube-root preshocks give
$\zeta_p=\min(p,1+p/3)$, with explicit prefactors and a logarithmic
factor at $p=3/2$. The flatness then diverges as $\ell^{-1}$, while
the signed third moment has order $\ell^2$ and the energy retains its
initial value. At every
fixed later time the shocks give $B_3(\ell)/\ell$ a nonzero limit. The
increments thus become intermittent at the instant of breaking,
before any energy has been dissipated.

At fixed separation the structure functions are continuous through
breaking, while the limiting exponents of orders $p>1$ change
discontinuously. For $p>3/2$ the value at breaking differs from both
one-sided limits. Near a single preshock, fix
$\xi=\ell/\abs{t-\tstar}^{3/2}$. Then $S_p/\ell^{1+p/3}$ for $p>3/2$
and $\ell S_4/S_2^2$ converge as $t\to\tstar$, to different functions
of $\xi$ on the two sides. As $\xi\to\infty$, these functions tend to
the values at breaking. In this order of limits, the $\ell^{-1}$
scaling of the flatness appears before any singularity forms.

We proved every numbered result in Lean~4 with Mathlib, together
with the mathematical statements of the running text, the examples,
the remarks and the figure captions. The Lean kernel and the
independently implemented kernel nanoda checked the proofs.
\Cref{app:map,app:lean,sec:formal} provide the correspondence between the numbered results and their formal
statements, together with the details of the verification.

\backsection[Declaration on the use of AI tools]{The author used the
language models Claude Fable~5.2 and Claude Opus~5.5 (Anthropic)
through Claude Code. These models helped with the Lean development,
the plotting scripts for the figures, the verification scripts and
the drafting of the manuscript. The author
used the model gpt-6.3-astra (OpenAI), through Codex, to review the
manuscript and to suggest changes of wording. All three models were
used in December 2026. The Lean kernel and the
independent checker nanoda checked every formal proof. The author
checked the content of the paper and takes full responsibility for
it.}

\backsection[Declaration of interests]{The author reports no conflict
of interest.}

\backsection[Data availability statement]{The Lean sources, the Python
scripts and the logs of a complete verification run are openly
available at
\href{https://github.com/Arahamz/turbulence-intermittency}{\nolinkurl{github.com/Arahamz/turbulence-intermittency}}.
The file \texttt{README.md} of the repository explains how to reproduce the
results, including the axiom audit and the kernel checks.

All curves and numerical values follow from explicit formulae and
deterministic calculations. Bisection gives the foot of a
characteristic, Gauss--Legendre quadrature gives the integrals in one
variable, and finite differences in the separation give the local
slopes. For integrals over the real line, the tails are
replaced by their leading asymptotic terms. The scripts in
\texttt{analysis/verification} evaluate the explicit examples
independently, in 30-digit arithmetic and with tanh--sinh quadrature
for the Burgers integrals. They also check that every declaration
named in \cref{app:map} exists in the stated module. Citations
identify the experimental and simulation results of other studies.}

\appendix
\crefalias{section}{appendix}
\crefalias{subsection}{subappendix}
\section{Proofs}\label{app:proofs}

\subsection{Proofs for \texorpdfstring{\S\,\ref{sec:setting}}{section \ref{sec:setting}}}\label{app:setting}

\begin{proof}[Proof of \cref{lem:calculus}]
(i) and (ii) Limits are unique, and the logarithm of a product of
nonzero numbers is the sum of the logarithms.

(iii) Divide $\log f\le\log C+\log g$ by $\log\ell<0$ and pass to the
limit. This gives $a\ge b$. For the second assertion, a zero of $f$
gives the quotient $0$. At other points,
$\log f(\ell)/\log\ell\ge\log C/\log\ell\to0$.

(iv) For small $\ell$, $\log f(\ell)\ge(a/2)\log\ell$, and the
right-hand side is positive and tends to infinity.

(v) Here
$\log c+e\log\ell\le\log h(\ell)\le\log C+\log(1+\abs{\log\ell})+e\log\ell$,
and $\log(1+\abs{\log\ell})/\log\ell\to0$.

(vi) Let $e$ be the smallest of the $e_i$, attained at $i_0$. Then
$w_{i_0}\ell^{e}\le\sum_iw_i\ell^{e_i}\le\bigl(\sum_iw_i\bigr)\ell^{e}$
for $\ell<1$, and (v) applies.
\end{proof}

\begin{proof}[Proof of \cref{prop:convex}]
(i) Concavity at $3$ between $0$ and $p$ gives
$\zeta_3\ge(3/p)\zeta_p$, hence $\zeta_p\le(p/3)\zeta_3\le p/3$.
Concavity at $3$ between $a$ and $b$ gives
$(b-3)\zeta_a+(3-a)\zeta_b\le(b-a)\zeta_3\le b-a$. Subtract
$(b-3)a/3+(3-a)b/3=b-a$ from both sides. The result is
$(b-3)(\zeta_a-a/3)\le(3-a)(b/3-\zeta_b)$, which is
\cref{eq:cross}. The last claim is the case $a=2$.

(ii) The function $g(p)=\zeta_p-p/3$ is concave and vanishes at $0$
and $3$, so $g\ge0$ on $[0,3]$ and $g\le0$ on $[3,\infty)$. If
$\zeta$ is nondecreasing, then $\zeta_p\le\zeta_3=1$ for $p\le3$ and
$\zeta_p\ge1$ for $p\ge3$. The bound $p/3$ is attained by
$q\mapsto q/3$ and the bound $1$ by $q\mapsto\min(q/\min(p,3),1)$.

(iii) In the first case $g\ge0$ on $[0,3]$ and $g(p_0)=0$. For
$p\in(0,p_0)$, write $p_0$ as a convex combination of $p$ and $3$.
Then $0=g(p_0)\ge\lambda g(p)$ with $\lambda>0$. Since $g(p)\ge0$, we
have $g(p)=0$. The same argument applies on $(p_0,3)$ with the
endpoint $0$.

In the second case of (iii), write $3$ as a convex combination
of $p\in(0,3)$ and $p_0$. This gives $g(p)=0$. On $[3,p_0]$, part
(ii) gives $g\le0$, and concavity between the zeros $3$ and $p_0$
gives $g\ge0$.

(iv) The first claim follows from \cref{eq:cross} with $a=p_1$,
where $p_1\ne3$ because $\zeta_3=1$. For the second, $-g$ is convex
and vanishes at $3$, so the slope $-g(p)/(p-3)$ of its chords from
$3$ is nondecreasing on $(3,\infty)$.

(v) Monotonicity gives $\zeta_a=\zeta_b=c$ and $\zeta_p=c$ on
$[a,b]$. For $p>b$, $\zeta_p\ge c$ by monotonicity, and concavity at
$b$ between $a$ and $p$ gives $c\ge\lambda c+(1-\lambda)\zeta_p$
with $\lambda<1$, hence $\zeta_p\le c$.
\end{proof}

\begin{proof}[Proof of \cref{cor:flatness}]
(c) By \cref{lem:calculus}(ii) the ratio has exponent
$\zeta_q-(q/p)\zeta_p<0$, and (iv) of the same lemma applies. (a) If
$\zeta_4<2\zeta_2$ the two exponents are not both zero, so
$\Prob(X_\ell\ne0)>0$ for small $\ell$ and (c) applies. (b)
By \cref{thm:constraints}, $\zeta$ is flux-admissible, and
\cref{eq:cross} with $a=2$, $b=4$ gives $\zeta_4\le2-\zeta_2$, which
is smaller than $2\zeta_2$ exactly when $\zeta_2>2/3$.
\end{proof}

\subsection{Proofs for \texorpdfstring{\S\,\ref{sec:real}}{section \ref{sec:real}}}\label{app:real}

\begin{proof}[Proof of \cref{lem:moments}]
\emph{Upper bound.} Fix $u$ and write $\tau=\tau(u)$. If
$H(\tau)\ne\emptyset$ then $G(\tau)\in H(\tau)$, so
$\zeta_p\le\tau+pG(\tau)$ and, because $\ell<1$,
$Y_\ell(u)^p=\ell^{pG(\tau)}\le\ell^{\zeta_p-\tau}=\ell^{\zeta_p}/u$.
Hence $Y_\ell(u)^p\le\min(1,\ell^{\zeta_p}/u)$ for every $u$, and
\[
  M_p(\ell)\le\int_0^1\min\bigl(1,\ell^{\zeta_p}/u\bigr)\dd u
  =\ell^{\zeta_p}\bigl(1+\zeta_p\abs{\log\ell}\bigr),
\]
where we used $\zeta_p\ge0$. The right-hand side is at most the bound
in the statement.

\emph{Lower bound.} By concavity there is a supporting line at $p$:
a number $h_p$ with $\zeta_q\le\zeta_p+h_p(q-p)$ for all $q\ge0$.
For $q>p$, monotonicity gives $h_p\ge0$. At $q=0$ the same inequality
shows that the intercept $\tau_p=\zeta_p-ph_p$ is nonnegative.
Thus $h_p\in H(\tau)$ for every $\tau\ge\tau_p$, so that
$G(\tau)\le h_p$ and $Y_\ell(u)\ge\ell^{h_p}$ whenever
$\tau(u)\ge\tau_p$. This event has probability $\ell^{\tau_p}$, and
therefore $M_p(\ell)\ge\ell^{\tau_p}\ell^{ph_p}=\ell^{\zeta_p}$.
\end{proof}

\begin{proof}[Proof of \cref{prop:analytic}]
For $p>0$ the hypothesis makes $\E\abs{X}^p=A_p\ell^{\zeta_p}$ finite
and positive, so $\Prob(X\ne0)>0$. On the event $X\ne0$ write
$\abs{X}^p=\mathrm{e}^{pT}$ with $T=\log\abs{X}$. The function
$F_X(p)=\E\bigl[\mathrm{e}^{pT};X\ne0\bigr]$ is the moment generating
function of $T$ under the restriction of the probability to
$\{X\ne0\}$. It is finite at every $p>0$ and hence real-analytic on
$(0,\infty)$. The same holds for $F_{X'}$.

Dividing the two identities gives $(\ell'/\ell)^{\zeta_p}=F_{X'}(p)/F_X(p)$, a positive
real-analytic function of $p>0$. Hence
$\zeta_p=\log\bigl(F_{X'}(p)/F_X(p)\bigr)/\log(\ell'/\ell)$ is
real-analytic on $(0,\infty)$.
\end{proof}

\begin{proof}[Proof of \cref{prop:bernstein}]
(a) Put $\lambda=\abs{\log\ell}$, which ranges over $(0,\infty)$. If
$Y_\ell$ exists, let $T=-\log Y_\ell\ge0$ on the event
$\{Y_\ell>0\}$. Then
$e^{-\lambda\zeta_p}=\E\bigl[e^{-pT};Y_\ell>0\bigr]$ for $p>0$, so
that $p\mapsto e^{-\lambda\zeta_p}$ is the Laplace transform of a
measure on $[0,\infty)$ of mass $\Prob(Y_\ell>0)\le1$. Thus
$\zeta\ge0$, and $e^{-\lambda\zeta}$ is completely monotone for every
$\lambda>0$. For nonnegative functions this property characterises
the Bernstein functions \citep{ssv12}. The limit $p\to0^+$ gives
$\Prob(Y_\ell>0)=\ell^{\zeta_{0+}}$.

Conversely, let $\zeta$ be a Bernstein function. Then
$e^{-\lambda\zeta}$ is completely monotone and at most one. Bernstein's
theorem gives a measure $\mu_\lambda$ on $[0,\infty)$ with this
Laplace transform. Its mass is $m_\lambda=e^{-\lambda\zeta_{0+}}\in(0,1]$.
Set $Y_\ell=0$ with probability $1-m_\lambda$. Otherwise put
$Y_\ell=e^{-T}$, where $T$ has the distribution $\mu_\lambda/m_\lambda$.

(b) Let $U$ and $V$ be independent and uniform on $(0,1)$. For each
$\ell$, let $Y_\ell$ be the quantile function of the law in (a),
evaluated at $U$. Put $s(\ell)=\ell^{1-\zeta_3}\in(0,1]$, realise the
variable $Z_{s(\ell)}$ of \cref{lem:sign} as a function of $V$, and put
$X_\ell=(c/2)^{1/3}\,Y_\ell\,Z_{s(\ell)}$. All these variables live on
one probability space. The claims follow from \cref{lem:sign} and
$\E Y_\ell^{3}=\ell^{\zeta_3}$.
\end{proof}

\subsection{Proofs for \texorpdfstring{\S\,\ref{sec:cascade}}{section \ref{sec:cascade}}}\label{app:cascade}

\begin{proof}[Proof of \cref{prop:k62}]
The quadratic has its maximum at $p=3/2+3/\mu$ and its second zero
at $p=3+6/\mu$, and the consequence is \cref{thm:constraints}(b).
For the She--Leveque exponents, concavity and monotonicity follow
from those of $p\mapsto-(2/3)^{p/3}$. The strict inequalities follow
from \cref{prop:convex}(ii) and (iii), since $\zeta^{\mathrm{SL}}$ is
strictly concave. The inequality
$\zeta^{\mathrm{SL}}_4<2\zeta^{\mathrm{SL}}_2$ reduces to
$(2/3)^{4/3}>2\,(2/3)^{2/3}-1$, which holds because $(x-1)^2>0$ for
$x=(2/3)^{2/3}$.
\end{proof}

\subsection{Proofs for \texorpdfstring{\S\,\ref{sec:burgers}}{section \ref{sec:burgers}}}\label{app:burgers}

\begin{proof}[Proof of \cref{thm:shock}]
Write $d=\del u$ and $d^{\pm}=\max(\pm d,0)$.

(a) Since $d\le K\ell$ we have $d^+\le K\ell$, and
$\int_0^1d\dd x=\int_1^{1+\ell}u-\int_0^{\ell}u\ge-2U\ell$. Hence
$\int_0^1\abs{d}=\int_0^1(2d^+-d)\le2(K+U)\ell$. For $p\ge1$ use
$\abs{d}^p\le(2U)^{p-1}\abs{d}$, and for $p\le1$ Jensen's
inequality.

(b) For $x\in(x_0-\ell,x_0)$ the points $a=x$ and $b=x+\ell$ lie on
either side of $x_0$ within distance $r$, so $d(x)\le-J_0$. This set
lies in $(0,1]$ and has length $\ell$, which gives the lower bound.
Also $d^3\le K^3\ell^3$ everywhere and $d^3\le-J_0^3$ on that set.

(c) Parts (a) and (b) bound $S_p$ between two positive multiples of
$\ell$ for $p\ge1$. For $\ell$ as in (b), the signed third moment is
at most $-(J_0^3/2)\ell$ whenever $K^3\ell^2\le J_0^3/2$. For the
flatness, (a) with $p=2$ and (b) with $p=4$ give
$S_4(\ell)/S_2(\ell)^2\ge J_0^4/\bigl(16\,U^2(K+U)^2\,\ell\bigr)$.

(d) By periodicity $\int_0^1d=0$, so
$\int_0^1d^+=\int_0^1d^-\ge J_0\ell$ by (b). Since $0\le d^+\le K\ell$
and $p\le1$, $(d^+)^p\ge(K\ell)^{p-1}d^+$, and therefore
$S_p(\ell)\ge\int_0^1(d^+)^p\ge J_0K^{p-1}\ell^{p}$, which is more than
stated. Together with (a) this gives the exponent $p$ for
$0<p\le1$; the case $p=0$ is trivial.
\end{proof}

\begin{proof}[Proof of \cref{prop:regular}]
(a) The bounds follow from $\abs{\del u}\le L\ell^\alpha$. For
$\alpha>1/3$ they give $S_3(\ell)/\ell\le L^3\ell^{3\alpha-1}\to0$,
whereas a flux bound gives $S_3(\ell)\ge\abs{B_3(\ell)}\ge c\ell$. (b) We have
$\int_a^b\del u=\int_b^{b+\ell}u-\int_a^{a+\ell}u$, and each of the
two integrals differs from $\ell u(b)$, respectively $\ell u(a)$, by
at most $L\ell^2/2$. Hence
$\int_0^1\abs{\del u}\ge\bigabs{\int_a^b\del u}\ge
\ell\abs{u(b)-u(a)}-L\ell^2$, which implies the stated bound. For
$p\ge1$ Jensen's inequality gives
$S_p\ge S_1^p$, and for $p\le1$ the bound $\abs{\del u}\le L\ell$
gives $S_p\ge(L\ell)^{p-1}S_1$; with $S_p\le(L\ell)^p$ the exponent
is $p$. Finally $S_4\le(L\ell)^4$ and $S_2\ge S_1^2$.
\end{proof}

\begin{proof}[Proof of \cref{prop:hopflax}]
(a) Let $x<x'$ and write $y=y(x)$, $y'=y(x')$. Add the minimality
inequality of $y$ at $x$ against $y'$ and that of $y'$ at $x'$ against
$y$. This gives $(x-y)^2+(x'-y')^2\le(x-y')^2+(x'-y)^2$, that is,
$(x'-x)(y'-y)\ge0$. Then
$u(x+\ell)-u(x)=\bigl(\ell-(y(x+\ell)-y(x))\bigr)/t\le\ell/t$.

(b) The competitor $z=x$ gives
$(x-y)^2\le2t\,(\psi(x)-\psi(y))\le4Bt$.

(c) The function minimised in \cref{eq:hopflax} is continuous and
tends to infinity as $\abs{z}\to\infty$. A minimiser therefore exists.
For a $1$-periodic potential, choose minimisers for $x\in[0,1)$ and
extend the selection by translation.

(d) The first identity is the definition. Fix $z=y(x)$. The smooth
function $(x',t')\mapsto\psi(z)+(x'-z)^2/(2t')$ lies above $\varphi$
and agrees with it at $(x,t)$. Where the partial derivatives of
$\varphi$ exist, they therefore equal those of this function, namely
$(x-z)/t$ and $-(x-z)^2/(2t^2)$.

Finally, suppose that $\psi$ is continuous and $\abs{\psi}\le B$. For
each $t>0$, choose a minimiser $y_t(x)$ by (c). The competitor $z=x$ and
part (b) give
\[
  \psi(y_t(x))\le\varphi(x,t)\le\psi(x),\qquad
  \abs{x-y_t(x)}\le(4Bt)^{1/2}.
\]
Continuity of $\psi$ at $x$ gives the initial limit.
\end{proof}

\begin{proof}[Proof of \cref{lem:omitted}]
(a) Suppose $y(x)=b$. Choose an integer $k$ with
$\abs{x-(a+k)}\le1/2$. By periodicity the competitor $z=a+k$ has
cost at most $\psi(a)+1/(8t)$. This is smaller than $\psi(b)$ and
hence smaller than the cost of $b$, a contradiction.

(b) Suppose $y(x)=y_0$. Add the minimality inequalities for the
competitors $z=y_0+s$ and $z=y_0-s$. This gives
$2\psi(y_0)+(x-y_0)^2/t\le\psi(y_0+s)+\psi(y_0-s)+\bigl((x-y_0)^2+s^2\bigr)/t$,
which contradicts the hypothesis.
\end{proof}

\begin{proof}[Proof of \cref{lem:jump}]
The periodicity relation makes $y$ unbounded above and below. Since
$y$ is nondecreasing, the set $\{x:y(x)<y_0\}$ is nonempty and bounded
above. Let $x_1$ be its supremum, and let $y^-\le y_0\le y^+$ be the
one-sided limits of $y$ at $x_1$. If $y^-=y^+$, then $y(x_1)=y_0$,
which is excluded. Hence $\Delta=y^+-y^->0$.

Choose $k\in\mathbb Z$ such that $x_0=x_1+k\in(0,1]$. By the
periodicity relation the one-sided limits of $y$ at $x_0$ also differ
by $\Delta$, and since $y$ is nondecreasing, $y(b)-y(a)\ge\Delta$
whenever $a<x_0<b$. If $x_0-\Delta/4<a<x_0<b<x_0+\Delta/4$, then
$u(b)-u(a)=\bigl((b-a)-(y(b)-y(a))\bigr)/t\le(\Delta/2-\Delta)/t$.
\end{proof}

\begin{proof}[Proof of \cref{thm:early}]
The derivative of the function minimised in \cref{eq:hopflax}
vanishes at $y(x)$, which gives $u_0(y(x))=(x-y(x))/t$, that is,
$x=y+t\,u_0(y)$. For $x<x'$, with $y\le y'$ the corresponding feet,
\[
  x'-x=(y'-y)+t\,\bigl(u_0(y')-u_0(y)\bigr)\ge(1-tm)\,(y'-y),
\]
so $y$ is Lipschitz with constant $1/(1-tm)$ and
$\abs{u(x')-u(x)}\le L\,(y'-y)\le L(x'-x)/(1-tm)$. The map $y$ is
continuous and nondecreasing, and $y(x+1)=y(x)+1$ makes it onto $\R$.
Thus $u=u_0\circ y$ is a nonconstant $1$-periodic function and takes
two different values on $[0,1]$. \Cref{prop:regular}(b) applies.
\end{proof}

\begin{proof}[Proof of \cref{prop:jumps}]
(a) Write $u=g-h$ as in \cref{sec:jumps}. Replace $g$ and $h$ by
their right-continuous representatives. This preserves their one-sided
limits, and hence the jumps of $u$, and it changes their values only
on countable sets, which leaves the integrals unchanged. Let $\mu_g$ and $\mu_h$ be their
Stieltjes measures and $\mu=\mu_g-\mu_h$. Then
$\del u(x)=\mu((x,x+\ell])$ and $\mu(\{y\})=J(y)$.

Let $f(s)=\abs{s}^p$ or
$f(s)=s^3$, and put $G(s)=f(s)/s$ for $s\ne0$ and $G(0)=0$. Since
$p>1$, $G$ is continuous, and
$f(\del u(x))=G(\del u(x))\,\mu((x,x+\ell])$. Fubini's theorem and
periodicity give
\[
  \frac1\ell\int_0^1f(\del u)\dd x
  =\int_{(0,1]}\int_0^1G\bigl(\del u(y-\ell r)\bigr)\dd r\,\mu(\dd y).
\]
For $0<r<1$ the interval $(y-\ell r,\,y-\ell r+\ell]$ contains $y$
and shrinks to $\{y\}$, so that $\del u(y-\ell r)\to J(y)$. The
increments are bounded, and dominated convergence for the finite
measures $\mu_g$ and $\mu_h$ on a period gives the limit
$\int_{(0,1]}G(J(y))\,\mu(\dd y)$. The integrand vanishes except at
the countably many jumps, so the limit equals
$\sum_kG(J_k)J_k=\sum_kf(J_k)$.

(b) Take $g(x)=x/t$ and $h=y/t$. Both are nondecreasing and increase
by $1/t$ over a period. The function $g$ is continuous, so each jump
of $u$ is minus a jump of $h$ and is negative. Part (a) with
$f(s)=s^3$ gives the limit $\sum_kJ_k^3=-\sum_k\abs{J_k}^3$.

(c) With $s=(u_-+u_+)/2$, the left-hand side equals
\[
  (u_+-u_-)\Bigl(\frac{(u_++u_-)^2}{4}-\frac{u_+^2+u_+u_-+u_-^2}{3}\Bigr)
  =-\frac{(u_+-u_-)^3}{12}.
\]
\end{proof}

\subsection{Proofs for \texorpdfstring{\S\,\ref{sec:preshock}}{section \ref{sec:preshock}}}\label{app:preshock}

\begin{proof}[Proof of \cref{prop:degenerate}]
The bound on the compression gives $F(s')-F(s)\ge(s'-s)(1-\tstar m)=0$
for $s\le s'$, where $F(s)=s+\tstar u_0(s)$, so $F$ is nondecreasing.
On $I$, $F(s)=a+\tstar u_0(a)=x_0$. A selected initial position is a
critical point of the function minimised in \cref{eq:hopflax}, so
$F(y(x))=x$ for every $x$. If $x<x_0$, then $y(x)<a$, since
$y(x)\ge a$ would give $x=F(y(x))\ge F(a)=x_0$. In the same way
$x>x_0$ gives $y(x)>b$.

Put $r=(m(b-a)-J_0)/(2m)$, and let
$x_0-r<a'<x_0<b'<x_0+r$. Then $y(b')-y(a')>b-a$ and $b'-a'<2r$, and
\[
  u(b')-u(a')=\frac{(b'-a')-(y(b')-y(a'))}{\tstar}
  <m\,\bigl(2r-(b-a)\bigr)=-J_0 .
\]
\end{proof}

\begin{proof}[Proof of \cref{lem:preshock}]
(a) We have $F'=1+u_0'/m\ge0$. Equality holds only at the isolated
points $y_i+k$, so $F$ is strictly increasing. The periodicity of $u_0$
gives $F(y+1)=F(y)+1$, and hence $F$ is onto. The function of $z$ minimised
in \cref{eq:hopflax} at time $\tstar$ has the derivative
$u_0(z)-(x-z)/\tstar=(F(z)-x)/\tstar$, which is negative for
$z<F^{-1}(x)$ and positive for $z>F^{-1}(x)$. The minimiser is
therefore unique and equal to $y=F^{-1}(x)$, and
$u(x)=(x-y)/\tstar=u_0(y)$. The inverse function theorem gives the
differentiability of $F^{-1}$ at the points $F(y)$ with $F'(y)\ne0$.

(b) Since $u_0'$ has a minimum at $y_i$, $u_0''(y_i)=0$, and Taylor's
formula gives $u_0'(y_i+s)=-m+3b_is^2+o(s^2)$. Hence
$F'(y_i+s)=(3b_i/m)\,s^2\,(1+o(1))$ and
$F(y_i+s)-x_i=(b_i/m)\,s^3\,(1+o(1))$, so that
$s(r)=F^{-1}(x_i+r)-y_i$ satisfies
$s(r)=(mr/b_i)^{1/3}(1+o(1))$ as $r\to0$. Then
\[
  u(x_i+r)-u(x_i)=u_0(y_i+s)-u_0(y_i)=-m\,s\,(1+o(1))
  =-a_i\,r^{1/3}\,(1+o(1)),
\]
and, since $u_x=(u_0'/F')\circ F^{-1}$,
\[
  u_x(x_i+r)=-\frac{m^2}{3b_i}\,s^{-2}\,(1+o(1))
  =-\frac{a_i}{3}\,\abs{r}^{-2/3}\,(1+o(1)).
\]

(c) The two bounds on $u_x$ follow from (b) and from the continuity
of $u_x$ away from the singular points. The function $u$ is
continuous, and its derivative is continuous away from the isolated
singular points and integrable near each of them. Hence $u$ is locally
absolutely continuous. For
$0<r_1<r_2\le2\delta$,
\[
  \abs{u(x_i+r_2)-u(x_i+r_1)}\le C\int_{r_1}^{r_2}r^{-2/3}\dd r
  =3C\,\bigl(r_2^{1/3}-r_1^{1/3}\bigr)\le3C\,(r_2-r_1)^{1/3},
\]
and the same holds on the other side of $x_i$. For two points on
opposite sides of $x_i$, add the two bounds and use
$\alpha^{1/3}+\beta^{1/3}\le2^{2/3}(\alpha+\beta)^{1/3}$.

(d) Let $x<x'$. If $x'-x\ge\delta/2$, then
$\abs{u(x')-u(x)}\le2\sup\abs{u}\le2\sup\abs{u}\,(2/\delta)^{1/3}(x'-x)^{1/3}$.
If $x'-x<\delta/2$ and one of the points lies within $\delta$ of a
singular point, both lie in its interval of (c), which gives the bound
$6C(x'-x)^{1/3}$. Otherwise the segment $[x,x']$ keeps a distance
$\delta/2$ from the singular points, so that
$\abs{u(x')-u(x)}\le C(x'-x)\le C(\delta/2)^{2/3}(x'-x)^{1/3}$. For
$\alpha>1/3$, (b) gives
$\abs{u(x_i+r)-u(x_i)}/r^{\alpha}=a_ir^{1/3-\alpha}(1+o(1))\to\infty$
as $r\to0^+$, so no H\"older bound with exponent $\alpha$ holds.
\end{proof}

\begin{proof}[Proof of \cref{thm:preshock}]
Let $\delta$ and $C$ be as in \cref{lem:preshock}(c), and let
$0<\ell<\delta/2$. Choose an interval of length one whose endpoints
lie outside the closed $\delta$-neighbourhoods of the points $x_i+k$.
By periodicity we may integrate over this interval. Translate each
$x_i$ by an integer so that $N_i=\{x:\abs{x-x_i}<\delta\}$ lies inside
it, and let $R$ be the remainder of the interval.
If $x\in R$, every point of $[x,x+\ell]$ is at distance at least
$\delta/2$ from the singular points, and therefore
\begin{equation}\label{eq:outer}
  \abs{\del u(x)}\le C\,\ell\qquad(x\in R).
\end{equation}

(i) Absolute continuity gives
$\del u(x)/\ell=\ell^{-1}\int_0^{\ell}u_x(x+s)\dd s$. By
\cref{lem:preshock}(c), the periodic function $u_x$ belongs to
$L^q(0,1)$ for every $q\in[1,3/2)$. For such $q$ the continuity of
translations in $L^q$ gives
\[
  \Bigl\|\frac{\del u}{\ell}-u_x\Bigr\|_{L^q(0,1)}
  \le\frac1\ell\int_0^{\ell}\bigl\|u_x(\cdot+s)-u_x\bigr\|_{L^q(0,1)}\dd s
  \longrightarrow0 ,
\]
which is the claim for $1\le p<3/2$. For $0<p<1$ we use
$\bigabs{\abs{\alpha}^p-\abs{\beta}^p}\le\abs{\alpha-\beta}^p$ and
Jensen's inequality:
$\bigabs{S_p(\ell)/\ell^p-\int_0^1\abs{u_x}^p}\le
\|\del u/\ell-u_x\|_{L^1(0,1)}^{\,p}\to0$. The limit is positive
because $u$ is not constant.

(iii) Let $p>3/2$. By \cref{eq:outer} the region $R$ contributes at
most $C^p\ell^p=o(\ell^{1+p/3})$. On $N_i$ we substitute
$x=x_i+\ell X$:
\[
  \int_{N_i}\abs{\del u}^p\dd x
  =\ell^{1+p/3}\int_{\abs{X}<\delta/\ell}\abs{g_\ell(X)}^p\dd X,
\]
where
\[
  g_\ell(X)=\frac{u(x_i+\ell(X+1))-u(x_i+\ell X)}{\ell^{1/3}} .
\]
By \cref{lem:preshock}(b),
$g_\ell(X)\to-a_i\bigl((X+1)^{1/3}-X^{1/3}\bigr)$ for every $X$.

Dominated convergence needs a bound that does not depend on $\ell$. The
H\"older bound of \cref{lem:preshock}(c) gives
$\abs{g_\ell(X)}\le6C$. If $\abs{X}\ge2$, the interval between
$x_i+\ell X$ and $x_i+\ell(X+1)$ stays at distance at least
$\ell\abs{X}/2$ from $x_i$, and the bound on $u_x$ gives
$\abs{g_\ell(X)}\le2^{2/3}C\abs{X}^{-2/3}$. Thus
$\abs{g_\ell(X)}^p\le C'(1+\abs{X})^{-2p/3}$ for all
$\abs{X}<\delta/\ell$, and the right-hand side is integrable over
$\R$ because $p>3/2$. Dominated convergence, applied to the
functions equal to $\abs{g_\ell}^p$ for $\abs{X}<\delta/\ell$ and to
zero elsewhere, gives
$\int_{N_i}\abs{\del u}^p\dd x=\ell^{1+p/3}\bigl(a_i^pI_p+o(1)\bigr)$.

(ii) The region $R$ contributes $O(\ell^{3/2})$ by \cref{eq:outer}.
For each $i$, the points with $\abs{x-x_i}\le2\ell$ contribute at
most $4\ell\,(6C\ell^{1/3})^{3/2}=O(\ell^{3/2})$. For $0<\abs{r}\le2\delta$
write $u_x(x_i+r)=-(a_i/3)\abs{r}^{-2/3}(1+\epsilon(r))$, and put
$\omega(\rho)=\sup_{0<\abs{r}\le\rho}\abs{\epsilon(r)}$ for
$0<\rho\le2\delta$. By \cref{lem:preshock}(b,c), $\omega$ is bounded
and tends to zero with $\rho$.

Let $2\ell<\abs{r}<\delta$ and $0\le s\le\ell$. Then $r+s$ has the
sign of $r$, and $\abs{r}/2\le\abs{r+s}\le3\abs{r}/2$. Integration
gives
\[
  \del u(x_i+r)=\int_0^{\ell}u_x(x_i+r+s)\dd s
  =-\frac{a_i}{3}\,\ell\,\abs{r}^{-2/3}\bigl(1+\eta_\ell(r)\bigr),
\]
where
\[
  \abs{\eta_\ell(r)}\le c\,\Bigl(\frac{\ell}{\abs{r}}+\omega(2\abs{r})\Bigr),
\]
with a constant $c$ that does not depend on $\ell$ and $r$. Hence
\[
  \int_{2\ell<\abs{r}<\delta}\abs{\del u(x_i+r)}^{3/2}\dd r
  =\Bigl(\frac{a_i}{3}\Bigr)^{3/2}\ell^{3/2}
  \Bigl(2\log\frac{\delta}{2\ell}+E_\ell\Bigr),
\]
where
\[
  \abs{E_\ell}\le c'\int_{2\ell}^{\delta}
  \Bigl(\frac{\ell}{r}+\omega(2r)\Bigr)\frac{\dd r}{r}.
\]
The first part of the last integral is at most $1/2$, and the second
is $o(\abs{\log\ell})$ because $\omega(2r)\to0$ as $r\to0$. The sum
over $i$ gives (ii).

(iv) The argument for (iii) applies to the signed cube: the region
$R$ contributes $O(\ell^3)$, and on $N_i$ dominated convergence
gives $\ell^{2}\bigl(-a_i^3I_3+o(1)\bigr)$, since
$(X+1)^{1/3}-X^{1/3}>0$. For the energy, the substitution $x=F(y)$
gives
\[
  \int_0^1u(x,\tstar)^2\dd x=\int_0^1u_0^2\,F'\dd y
  =\int_0^1u_0^2\dd y+\frac{1}{3m}\int_0^1\bigl(u_0^3\bigr)'\dd y
  =\int_0^1u_0^2\dd y .
\]

The exponents follow from (i) to (iii) and \cref{lem:calculus}(v),
and the limit of the flatness from (iii).
\end{proof}

\begin{proof}[Proof of \cref{prop:gradients}]
Let $\delta$ and $C$ be as in \cref{lem:preshock}(c), and let $g>C$.
Away from the $\delta/2$-neighbourhoods of the singular points
$\abs{u_x}\le C<g$. By periodicity we may count the set in a window
of length one that contains these neighbourhoods. Fix $\eta\in(0,1)$.
By \cref{lem:preshock}(b) there is $\rho\in(0,\delta/2)$ such that
\[
  (1-\eta)\,\frac{a_i}{3}\abs{r}^{-2/3}\le-u_x(x_i+r)
  \le(1+\eta)\,\frac{a_i}{3}\abs{r}^{-2/3}\qquad(0<\abs{r}<\rho)
\]
for every $i$.

The function $u_x$ is continuous, and hence bounded, on
the closed sets $\rho\le\abs{r}\le\delta/2$. For sufficiently large
$g$, therefore, $u_x(x_i+r)\ge-g$ on these sets. The set of $r$ with
$0<\abs{r}<\delta/2$ and $u_x(x_i+r)<-g$ then contains the punctured
interval
$0<\abs{r}<\bigl((1-\eta)a_i/(3g)\bigr)^{3/2}$ and lies in the
interval $\abs{r}<\bigl((1+\eta)a_i/(3g)\bigr)^{3/2}$. Its length
therefore lies between $2(1-\eta)^{3/2}\bigl(a_i/(3g)\bigr)^{3/2}$
and $2(1+\eta)^{3/2}\bigl(a_i/(3g)\bigr)^{3/2}$. We sum over $i$ and
let $\eta\to0$.
\end{proof}

\begin{proof}[Proof of \cref{prop:continuity}]
Fix $x$. For $t_0/2\le t\le2t_0$, \cref{prop:hopflax}(b) gives
$(x-y(x,t))^2\le8Bt_0$, so that the selected positions stay in a
compact interval. Let $z$ be the limit of $y(x,t_n)$ along a sequence
$t_n\to t_0$. Passing to the limit in the minimality inequality
\[
  \psi(y(x,t_n))+\frac{(x-y(x,t_n))^2}{2t_n}\le\psi(w)+\frac{(x-w)^2}{2t_n}
\]
for each $w$, with $\psi$ continuous, shows that $z$ is a minimiser at
time $t_0$. Hence $z=y_0(x)$. A bounded function with a single cluster
point converges, so $y(x,t)\to y_0(x)$ and
$u(x,t)\to(x-y_0(x))/t_0$.

For $t\ge t_0/2$, \cref{prop:hopflax}(b)
also gives $\abs{u}\le(8B/t_0)^{1/2}$, and dominated convergence on
$[0,1]$ gives the convergence of $S_p(\ell,t)$.

Under the nondegeneracy assumptions of \cref{sec:preshock},
\cref{lem:preshock}(a) gives the
unique minimiser $y_0=F^{-1}$ at $\tstar$. By \cref{thm:preshock},
$S_p(\ell,\tstar)>0$ for small $\ell$, so that
$Q_p(\ell,t)\to Q_p(\ell,\tstar)$ as $t\to\tstar$, and
$Q_p(\ell,\tstar)\to\min(p,1+p/3)$ as $\ell\to0^+$. For $t\ne\tstar$,
\cref{thm:transition} gives the inner limits $p$ and $\min(p,1)$,
which do not depend on $t$.
\end{proof}

\begin{proof}[Proof of \cref{thm:similarity}]
Write $r=\abs{\theta}^{1/2}$, $e=\theta/\abs{\theta}$,
$x=x_1(t)+r^3X$ and $y(x,t)=y_1+r\sigma$. Put
\[
  Q(s)=\psi(y_1+s)-\psi(y_1)-u_0(y_1)\,s+\tfrac m2\,s^2 .
\]
Since $u_0'\ge-m$, with equality only on $y_1+\mathbb Z$, and
$u_0'''(y_1)=6b_1>0$, Taylor's theorem gives
$Q(s)=(b_1/4)s^4+o(s^4)$, and $Q(s)>0$ for $s\ne0$.

Measured from its value at $y_1$, the Hopf--Lax functional at $(x,t)$
equals
\[
  Q(s)-\frac{m\theta}{2t}\,s^2-\frac{x-x_1(t)}{t}\,s .
\]
After the substitution $s=r\sigma$ and division by $r^4$, it
converges locally uniformly in $\sigma$ to
\[
  W(\sigma)=\frac{b_1}{4}\sigma^4-e\,\frac{m^2}{2}\sigma^2-mX\sigma .
\]
For $e=-1$ the unique minimiser of $W$ is $\sigma_-(X)$. For $e=1$
and $X\ne0$ it is $\sigma_+(X)$.

For bounded $X$, \cref{prop:hopflax}(b) confines $s=y-y_1$ to a fixed
bounded interval, on which $Q(s)\ge c\,s^4$ for some $c>0$. The value
of the functional at the foot is at most its value $0$ at $s=0$. For
small $\abs\theta$ this gives $c\sigma^4\le m^2\sigma^2+2m\abs{X\sigma}$,
so the rescaled feet are bounded.

Fix $X$, with $X\ne0$ after breaking. The minimiser $\sigma_\pm(X)$ of
$W$ is then unique and nondegenerate, and $W$ grows quartically. Hence
$W(\sigma)-W(\sigma_\pm(X))\ge\kappa_X(\sigma-\sigma_\pm(X))^2$ for
some $\kappa_X>0$. With the local uniform convergence, this bound
shows that the rescaled foot converges to $\sigma_\pm(X)$. Since
$u-u_0(y_1)=\bigl(x-x_1(t)-(y-y_1)\bigr)/t$, the rescaled velocity
$V_\theta(X)=r^{-1}\bigl(u(x_1(t)+r^3X,t)-u_0(y_1)\bigr)$ equals
$(r^2X-\sigma)/t$ and converges to $-m\sigma_\pm(X)=U_\pm(X)$.

Let $y$ and $\tilde y$ be two Hopf--Lax selections at time $t$. If
$x<x'$, every minimiser at $x$ is at most every minimiser at $x'$. The
open intervals between $y(x)$ and $\tilde y(x)$ are therefore
pairwise disjoint for distinct $x$, and at most countably many of them
are nonempty. The two velocities thus agree almost everywhere, and we
may use an equivariant selection, for which $u$ is $1$-periodic.

We integrate over the period $\abs{x-x_1(t)}\le1/2$ and substitute
$x=x_1(t)+r^3X$ and $\ell=\xi r^3$. This gives
\[
  \frac{S_p(\ell,t)}{\ell^{1+p/3}}
  =\xi^{-1-p/3}\int_{\abs{X}\le1/(2r^3)}
  \bigabs{V_\theta(X+\xi)-V_\theta(X)}^p\dd X .
\]
The integrand converges for every $X$ before breaking and for
$X\notin\{0,-\xi\}$ afterwards. A majorant follows from uniform
estimates of the feet.

The feet of $x_1(t)\pm1$ lie within $O(r)$ of $y_1\pm1$, by the
bound on the rescaled feet at $X=0$ and the periodicity of $\psi$. By
the characteristic relation $x=y+t\,u_0(y)$, a foot near $y_1\pm1$
belongs to a point near $x_1(t)\pm1$. The points of
$[x_1(t)-1/2,\,x_1(t)+3/4]$ lie at distance at least $1/4$ from
$x_1(t)\pm1$, and the feet are nondecreasing in $x$. Hence there is
$r_0>0$ such that, for small $\abs\theta$, all these points have their
feet within $1-r_0$ of $y_1$. This interval contains both points of
each increment in the integral.

Put $D(s)=F(y_1+s)-F(y_1)$, where $F(y)=y+\tstar\,u_0(y)$. Since
$t=(1+m\theta)/m$, the characteristic relation reads
\[
  X=G_\theta(\sigma)=\frac{1+m\theta}{r^3}\,D(r\sigma)-e\,m\sigma .
\]
On $\abs s\le1-r_0$ there are constants $0<c\le C$ with
$c\,s^2\le D'(s)\le C\,s^2$. Indeed, $D'(s)/s^2\to3b_1/m$ as $s\to0$,
and $D'>0$ elsewhere on this interval. Since $D(0)=0$, integration
gives $c\abs{s}^3/3\le\abs{D(s)}\le C\abs{s}^3/3$, and $D(s)$ has the
sign of $s$.

Hence, for large $\abs X$, the rescaled feet of $X$ and $X+\xi$ have
the sign of $X$. Their magnitudes lie between two positive multiples
of $\abs X^{1/3}$. Between the two feet
\[
  G_\theta'(\sigma)=\frac{1+m\theta}{r^2}\,D'(r\sigma)-e\,m
  \ge c'\abs X^{2/3},
\]
so that their difference $\Delta\sigma$ satisfies
$0\le\Delta\sigma\le\xi\abs X^{-2/3}/c'$. These bounds hold uniformly
for small $\abs\theta$. For bounded $X$, the bound on the rescaled
feet above applies to both feet, also when the separation crosses a
shock.

The increment is $V_\theta(X+\xi)-V_\theta(X)=(r^2\xi-\Delta\sigma)/t$.
On the domain of integration $r^3\abs X\le1/2$ and $r\le1$, so that
$r^2\le2(1+\abs X)^{-2/3}$. Hence
$\abs{V_\theta(X+\xi)-V_\theta(X)}\le K_\xi(1+\abs X)^{-2/3}$ there,
with $K_\xi$ independent of $\theta$. We extend the integrand by zero
outside this domain. Since $2p/3>1$, dominated convergence gives the
limit $\Phi_p^\pm(\xi)$.

For the limit as $\xi\to\infty$ we substitute $X=\xi Z$. With
$\mu=\xi^{-1/3}$, the function $\xi^{-1/3}\sigma_\pm(\xi Z)$ is the
corresponding root of $(b_1/m)\tau^3\mp m\mu^2\tau=Z$, and it tends to
$(mZ/b_1)^{1/3}$ as $\mu\to0$. For $0<\mu\le1$ these roots are
uniformly bounded on compact intervals of $Z$. For large $\abs Z$
their magnitudes are comparable with $\abs Z^{1/3}$, uniformly in
$\mu$. Implicit differentiation of the cubic then bounds their
derivatives by $C\abs Z^{-2/3}$. The rescaled integrand is therefore
bounded by $C_p(1+\abs Z)^{-2p/3}$, and dominated convergence gives
$\Phi_p^\pm(\xi)\to a_1^pI_p$.

As $\xi\to0^+$, the smooth profile $U_-$ has
$\abs{U_-'(X)}\le C(1+\abs X)^{-2/3}$, and
$\xi^{-p}\int\abs{U_-(X+\xi)-U_-(X)}^p\dd X\to\int\abs{U_-'}^p\dd X$.
On each of the half-lines $X<0$ and $X>0$, implicit differentiation
gives $\abs{U_+'(X)}\le C(1+\abs X)^{-2/3}$. By Jensen's inequality
and integration, the increments within these half-lines contribute
$O(\xi^p)$. On $-\xi<X<0$ the one-sided limits of $U_+$ at $0$ give the
contribution $\xi\,(2m^2/b_1^{1/2})^p+o(\xi)$. Since $p>1$, the jump
gives the leading term.
\end{proof}

\begin{proof}[Proof of \cref{cor:simflat}]
By \cref{thm:similarity} with $p=4$ and $p=2$,
\[
  \frac{\ell\,S_4(\ell,t)}{S_2(\ell,t)^2}
  =\frac{S_4(\ell,t)/\ell^{7/3}}{\bigl(S_2(\ell,t)/\ell^{5/3}\bigr)^2}
  \to\frac{\Phi_4^\pm(\xi)}{\Phi_2^\pm(\xi)^2},
\]
since $\Phi_2^\pm(\xi)>0$. The limits of $\Phi_p^\pm$ in
\cref{thm:similarity} give those of $R^\pm$, because $I_2$ and
$\int\abs{U_-'}^2\dd X$ are positive.
\end{proof}

\section{Results and their Lean declarations}\label{app:map}

\Cref{tab:index} lists, for each numbered result, the Lean
declarations that state it. \Cref{tab:text} does the same for the
statements in the running text, the examples, the remarks and the
figure captions.

Names omit the namespace \lean{Intermittency}.
Further prefixes abbreviate namespaces. For the exponents, \lean{S.}
stands for \lean{HasScalingExponent.}, \lean{H.} for
\lean{HasExponents.}, \lean{F.} for \lean{FluxAdmissible.} and
\lean{A.} for \lean{Admissible.}. For Burgers flow, \lean{Y.} stands
for \lean{IsHopfLaxSelection.}, \lean{P.} for \lean{PreshockData.},
\lean{C.} for \lean{CubeRootProfile.} and \lean{G.} for
\lean{Similarity.PreshockSetting.}. The files whose names follow the
separator \lean{B/} are in the subdirectory \lean{Burgers}.

\newlength{\mapcolA}
\newlength{\mapcolB}
{\setlength{\tabcolsep}{4pt}\renewcommand{\arraystretch}{1.03}%
\fontsize{8}{9.5}\selectfont
\settowidth{\mapcolA}{Proposition 7.10}%
\settowidth{\mapcolB}{\ttfamily B/SimilarityConvergence}%
\renewcommand{\_}{\textunderscore\penalty200\relax}%
\begin{longtable}{@{}l>{\ttfamily}l>{\ttfamily\raggedright\arraybackslash}p{\dimexpr\linewidth-\mapcolA-\mapcolB-4\tabcolsep\relax}@{}}
\caption{\small Numbered results and the declarations that state them.}\label{tab:index}\\
\toprule
Result & \normalfont File & \normalfont Declarations\\
\midrule
\endfirsthead
\toprule
Result & \normalfont File & \normalfont Declarations\\
\midrule
\endhead
\bottomrule
\endfoot
\cref{lem:calculus}&Scaling&S.unique, hasScalingExponent\_rpow, S.mul, S.div, S.rpow\_const, S.le\_of\_le,
S.nonneg\_of\_le, S.tendsto\_atTop\_of\_neg, hasScalingExponent\_of\_bounds\_log,
hasScalingExponent\_sum\_rpow\\
\cref{lem:fixed}&Moments&absMoment\_interp\_le, absMoment\_three\_sq\_le, absMoment\_ge\_of\_fourFifths,
absMoment\_ge\_of\_fourFifths\_of\_bounded\\
\cref{thm:constraints}&Universal&H.zero, H.concaveOn, H.monotoneOn\_of\_moments\_bounded,
H.monotoneOn\_of\_bounded, H.three\_le\_one\_of\_flux, H.three\_eq\_one\\
\cref{prop:convex}&Exponents&F.le\_k41, F.cross\_order, F.le\_k41\_sub\_of\_two, A.k41\_le, A.le\_k41, A.bowtie,
bowtie\_sharp, A.eq\_k41\_of\_eq\_low, A.eq\_k41\_of\_eq\_high, A.lt\_k41\_of\_gt\_low,
A.anomaly\_linear\_growth, eq\_const\_of\_two\_constraints\\
\cref{cor:flatness}&Universal&H.flatness\_tendsto\_atTop, H.flatness\_tendsto\_atTop\_of\_flux\\
&Moments&hyperflatness\_tendsto\_atTop\\
\addlinespace
\cref{thm:realisation}&Realization&exists\_realization, realization\_hasExponents,
measurable\_realization, abs\_realization\_le, integral\_realization,
integral\_realization\_cube\\
\cref{cor:char}&Realization&exponents\_characterization, HasExponents.constraints\\
\cref{cor:two}&Models&exists\_k41\_and\_sheLeveque\\
\cref{lem:moments}&Realization&exists\_supporting\_line, profileMoment\_bounds\\
\cref{lem:sign}&Realization&integral\_comp\_signVariable, integral\_signVariable,
integral\_signVariable\_cube, integral\_abs\_signVariable\_rpow\\
\cref{prop:tail}&TailLaw&tail\_law, tail\_law\_of\_not\_bddAbove, tailExponent\_nonneg,
tailExponent\_antitone, le\_mul\_add\_tailExponent,
exists\_eq\_mul\_add\_tailExponent, isLeast\_mul\_add\_tailExponent,
tail\_bounds\_realization\\
\cref{prop:analytic}&PowerLaws&analyticOnNhd\_of\_exact\_power\_laws, analyticOnNhd\_integral\_abs\_rpow\\
\cref{prop:bernstein}&Bernstein&exists\_unitPowerLaw\_iff, exists\_variable\_unitPowerLaw\_iff,
IsBernstein.measureReal\_Ioi, IsUnitPowerLaw.measureReal\_Ioi,
isUnitPowerLaw\_map, exists\_unitPowerLaw\_family,
exists\_unitPowerLaw\_family\_hasExponents\\
&Hausdorff&exists\_probabilityMeasure\_integral\_pow\_eq, measure\_eq\_of\_integral\_pow\_eq,
negDiff\_integral\_pow\_nonneg\\
\cref{prop:onescale}&OneScale&not\_forall\_k41\_increment\_law, not\_k41\_increment\_laws\\
\addlinespace
\cref{prop:exceed}&Concentration&scalingExponent\_le\_of\_measure\_ge, measureReal\_ge\_le\_of\_hasScalingExponent\\
\cref{prop:concentration}&Concentration&scalingExponent\_le\_of\_flux\_concentration\\
\cref{prop:active}&Concentration&scalingExponent\_ge\_of\_active\_set\\
\cref{thm:finite}&Concentration&hasScalingExponent\_of\_finite\_multifractal\\
\addlinespace
\cref{thm:cascade}&Cascade&cascade\_structureFunction, cascade\_hasScalingExponent,
cascade\_hasExponents, canonicalCascade\_hasExponents\\
\cref{cor:anomalous}&Cascade&canonicalCascade\_three, one\_lt\_integral\_abs\_rpow,
canonicalCascade\_anomalous\\
\cref{thm:models}&Models&integral\_logNormalLaw, logNormalCascade\_hasScalingExponent,
isProbabilityMeasure\_betaLaw, integral\_betaLaw,
betaCascade\_hasScalingExponent, integral\_sheLevequeLaw,
sheLevequeCascade\_hasScalingExponent, sheLevequeTau\_recursion,
sheLevequeTau\_unique\\
\cref{prop:k62}&Models&k62\_admissible, k62\_not\_monotoneOn, k62\_neg,
k62\_not\_exponents\_of\_moments\_bounded, k62\_not\_exponents\_of\_bounded,
sheLeveque\_admissible, sheLeveque\_monotone, k41\_lt\_sheLeveque,
sheLeveque\_lt\_k41, sheLeveque\_four\_lt\\
&Supplement&k62\_shape\\
\addlinespace
\cref{thm:shock}&B/Oleinik&structureFunction\_le\_of\_oleinik, structureFunction\_le\_of\_oleinik\_low,
structureFunction\_ge\_of\_shock, integral\_increment\_cube\_le\_of\_oleinik\_shock,
hasScalingExponent\_one\_of\_oleinik\_shock, flux\_of\_oleinik\_shock,
flatness\_tendsto\_atTop\_of\_oleinik\_shock,
structureFunction\_ge\_of\_oleinik\_periodic,
hasExponents\_of\_oleinik\_shock\_periodic\\
\cref{prop:regular}&Regularity&structureFunction\_le\_of\_holder, abs\_integral\_increment\_cube\_le\_of\_holder,
not\_flux\_of\_holder, integral\_abs\_increment\_ge\_of\_lipschitz,
hasExponents\_of\_lipschitz, flatness\_le\_of\_lipschitz\\
&Supplement&tendsto\_structureFunction\_three\_div\_of\_holder\\
\cref{prop:hopflax}&B/HopfLax&Y.monotone, Y.measurable, Y.oleinik, Y.sq\_le, Y.abs\_le,
exists\_isHopfLaxSelection, exists\_isHopfLaxSelection\_periodic,
hopfLaxVelocity\_periodic\\
&B/ShockFormation&Y.value\_eq, Y.hasDerivAt\_value\_space, Y.hasDerivAt\_value\_time,
Y.hamiltonJacobi, tendsto\_hopfLaxValue\_zero\\
\cref{lem:omitted}&B/ShockFormation&Y.ne\_of\_gap, Y.ne\_of\_second\_difference\_lt\\
\cref{lem:jump}&B/ShockFormation&exists\_jump\_of\_forall\_ne\\
&B/HopfLax&hasShock\_of\_jump\\
\cref{thm:late}&B/ShockFormation&burgers\_bifractal, exists\_burgers\_bifractal\\
\cref{thm:early}&B/ShockFormation&Y.velocity\_eq\_initial, Y.lipschitz\_velocity, burgers\_before\_breaking\\
\cref{thm:transition}&B/ShockFormation&burgers\_exponent\_transition\\
&B/BreakingTime&burgers\_transition\_flatness\\
\cref{prop:sawtooth}&B/Sawtooth&burgersSawtooth\_pde, burgersSawtooth\_shock, sawtooth\_structureFunction,
sawtooth\_hasScalingExponent, sawtooth\_flatness\_tendsto\_atTop,
burgersSawtooth\_energy, burgersSawtooth\_energy\_decay,
burgersSawtooth\_third\_moment, burgersSawtooth\_flux\_law\\
\cref{prop:jumps}&B/Jumps&tendsto\_structureFunction\_div\_of\_boundedVariationOn,
tendsto\_integral\_increment\_cube\_div\_of\_boundedVariationOn,
exists\_monotone\_sub\_of\_periodic, tendsto\_structureFunction\_div,
tendsto\_integral\_increment\_cube\_div, hopfLaxVelocity\_monotone\_sub,
jump\_hopfLaxVelocity\_nonpos, hopfLax\_tendsto\_integral\_increment\_cube\_div\_eq,
shock\_energy\_loss\_rate\\
\addlinespace
\cref{prop:degenerate}&B/Breaking&burgers\_shock\_of\_degenerate\_compression\\
&B/BreakingTime&burgers\_breaking\_of\_degenerate\_compression\\
\cref{lem:preshock}&B/Preshock&breakingMap\_add\_one, P.strictMono\_breakingMap, P.surjective\_breakingMap,
P.breakingMap\_breakingInv, P.breakingInv\_breakingMap, P.isHopfLaxSelection,
P.eq\_breakingInv, P.hopfLaxVelocity\_breakingInv, P.finite\_minPoints,
P.continuous\_breakingVelocity, P.periodic\_breakingVelocity,
P.hasDerivAt\_breakingVelocity, P.continuousAt\_deriv\_breakingVelocity,
P.tendsto\_increment\_ratio, P.tendsto\_deriv\_ratio, P.bounds,
P.integral\_deriv\_breakingVelocity, P.cubeRootProfile,
breakingVelocity\_cubeRootProfile\\
&B/Breaking&C.holder\_exponent\_one\_third\\
&B/BreakingTime&P.holder\_exponent\_one\_third\\
\cref{thm:preshock}&B/PreshockScaling&cubeRootIntegral\_pos, C.tendsto\_structureFunction\_div\_rpow,
C.integral\_abs\_deriv\_rpow\_pos, C.tendsto\_structureFunction\_three\_halves,
C.tendsto\_structureFunction\_div\_rpow\_of\_lt,
C.tendsto\_integral\_increment\_cube, C.hasExponents, C.tendsto\_mul\_flatness\\
&B/Preshock&P.integral\_breakingVelocity\_sq\\
&B/BreakingTime&P.structureFunctions\_at\_breaking, P.hasExponents\\
\cref{prop:gradients}&B/Breaking&C.tendsto\_volume\_steep\_gradient\\
&B/BreakingTime&P.tendsto\_volume\_steep\_gradient\\
\cref{prop:continuity}&B/Breaking&burgers\_continuous\_in\_time\_of\_unique\\
&B/BreakingTime&P.continuous\_in\_time, P.transition\_hypotheses, P.iterated\_limits\\
\cref{thm:similarity}&B/Similarity&G.similarity\_before, G.similarity\_after\\
&B/SimilarityConvergence&G.tendsto\_profile\_before, G.tendsto\_profile\_after\\
&B/SimilarityCollapse&G.tendsto\_structureFunction\_before, G.tendsto\_structureFunction\_after,
Similarity.countable\_setOf\_selection\_ne, Similarity.integral\_increment\_selection\_eq\\
&B/SimilarityDomination&G.exists\_velocity\_cube\_bound\_before, G.exists\_velocity\_cube\_bound\_after\\
&B/SimilarityBounds&G.charMap\_growth\_before, G.chord\\
&B/SimilarityLimits&Similarity.tendsto\_collapseFn\_profileMinus\_atTop,
Similarity.tendsto\_collapseFn\_profilePlus\_atTop, Similarity.tendsto\_collapseFn\_profileMinus\_zero,
Similarity.tendsto\_collapseFn\_profilePlus\_zero\\
\cref{cor:simflat}&B/Similarity&G.tendsto\_flatness\_before, G.tendsto\_flatness\_after,
Similarity.tendsto\_flatnessRatio\_profileMinus\_atTop, Similarity.tendsto\_flatnessRatio\_profilePlus\_atTop,
Similarity.tendsto\_flatnessRatio\_profilePlus\_zero, Similarity.tendsto\_flatnessRatio\_profileMinus\_zero\\
\end{longtable}}

{\setlength{\tabcolsep}{4pt}\renewcommand{\arraystretch}{1.03}%
\fontsize{8}{9.5}\selectfont
\settowidth{\mapcolB}{\ttfamily B/SimilarityConvergence}%
\renewcommand{\_}{\textunderscore\penalty200\relax}%
\begin{longtable}{@{}>{\raggedright\arraybackslash}p{.24\linewidth}>{\ttfamily}l>{\ttfamily\raggedright\arraybackslash}p{\dimexpr.76\linewidth-\mapcolB-4\tabcolsep\relax}@{}}
\caption{\small Statements in the running text, the examples, the remarks and the figure captions, and the declarations that state them.}\label{tab:text}\\
\toprule
Statement & \normalfont File & \normalfont Declarations\\
\midrule
\endfirsthead
\toprule
Statement & \normalfont File & \normalfont Declarations\\
\midrule
\endhead
\bottomrule
\endfoot
Share of $S_p$ from increments of magnitude at least $a>0$, nondecreasing in $p$ for finite positive moments (\cref{sec:intro})&Remarks&setIntegral\_share\_le\\
Flux bound from a nonzero limit of $\E X_\ell^3/\ell$; $\Prob(X_\ell\ne0)>0$ and $S_p(\ell)>0$ (\cref{sec:setting})&Complements&eventually\_mul\_le\_abs\_of\_tendsto\_div, flux\_bound\_of\_tendsto,
H.three\_le\_one\_of\_tendsto\_flux, eventually\_not\_ae\_zero\_of\_flux,
eventually\_structureFunction\_pos\_of\_flux\\
\cref{rem:numbers}&Supplement&FluxAdmissible.bounds\_of\_two\_eq, zetaSix\_spec,
exists\_sixthOrder\_exponent, sixthOrder\_exponent\_mem, sixthOrder\_exponents\_eq,
saturationExample\_spec, exists\_realization\_saturationExample\\
$S_3(\ell)/(c\ell)\to\infty$ for $\zeta_3<1$ (after \cref{cor:char})&Supplement&tendsto\_absThird\_div\_flux\\
$\zeta^{\mathrm{SL}}_6=16/9$ and the flatness of the three families (after \cref{cor:two})&Supplement&sheLeveque\_strictConcaveOn, sheLeveque\_six, k41\_sub\_sheLeveque\_six,
flatness\_realization\_k41, flatness\_realization\_minOne, tendsto\_mul\_flatness\_minOne,
tendsto\_flatness\_realization\_sheLeveque, flatness\_three\_families\\
\cref{eq:flatness-bound}&TailLaw&absMoment\_four\_le\_of\_flux, flatness\_le\_of\_flux\\
Supporting lines, the function $G$ and the law of $\tau(u)$ (\cref{sec:real}, \cref{fig:overview,fig:realisation})&SupportingLines&isClosed\_dominatingSlopes, mem\_dominatingSlopes\_of\_le, dominatingSlopes\_eq\_Ici,
sInf\_dominatingSlopes\_le\_of\_le, antitoneOn\_sInf\_dominatingSlopes, antitoneOn\_profile,
antitoneOn\_profile\_Ioc, unitMeasure\_le\_log\_div\_log, unitMeasure\_real\_le\_log\_div\_log,
isLeast\_add\_mul\_sInf\_dominatingSlopes\\
&Realization&dominatingSlopes\_mono, sInf\_mem\_dominatingSlopes, profile\_nonneg,
profile\_le\_one, measurable\_profile\\
Moments and skewness $-s/\sqrt2$ of $Z_s$ (after \cref{lem:sign})&Complements&integral\_comp\_signVariable\_of\_abs\_le, integral\_signVariable\_sq,
integral\_signVariable\_cube\_of\_abs\_le, skewness\_signVariable\\
\cref{ex:spectra}&TailLaw&tailExponent\_k41, not\_bddAbove\_tailValues\_k41, profile\_k41,
tailExponent\_betaModel, not\_bddAbove\_tailValues\_betaModel, profile\_betaModel,
tailExponent\_min\_one, profile\_min\_one, tailExponent\_sheLeveque,
tailExponent\_sheLeveque\_of\_ge, not\_bddAbove\_tailValues\_sheLeveque,
tailExponent\_sheLeveque\_one\_ninth, profile\_sheLeveque\_le,
unitMeasure\_profile\_sheLeveque\_eq\\
\cref{eq:tail-increment}&Complements&tail\_realization\_eq\\
$M_1=\ell(1+\abs{\log\ell})$, its exponent and its local slope (\cref{sec:tail,sec:practice})&TailLaw&profileMoment\_min\_one\\
&SupportingLines&hasScalingExponent\_profileMoment\_min\_one, logCorrected\_local\_slope\_rpow,
profileMoment\_min\_one\_local\_slope, profileMoment\_min\_one\_local\_slope\_lt\_one\\
Consequences of \cref{prop:analytic}&PowerLaws&differentiableAt\_of\_exact\_power\_laws,
not\_eqOn\_min\_one\_of\_exact\_power\_laws, eq\_of\_eqOn\_Icc\_of\_exact\_power\_laws\\
Completely monotone $\mathrm{e}^{-\lambda\zeta}$ and Bernstein functions (after \cref{prop:bernstein})&Bernstein&isBernstein\_iff\_forall\_isCompletelyMonotone\_exp,
isBernstein\_of\_forall\_isCompletelyMonotone\_exp, IsBernstein.isCompletelyMonotone\_exp\\
Bernstein models and counterexamples (\cref{sec:exact})&Bernstein&isBernstein\_models, isBernstein\_affine\_add\_exp,
isBernstein\_k41, isBernstein\_betaModel, isBernstein\_sheLeveque, not\_isBernstein\_k62,
not\_isBernstein\_of\_not\_differentiableAt, not\_isBernstein\_min\_one,
isUnitPowerLaw\_sheLeveque, IsUnitPowerLaw.eq\_map\_mul, exists\_sheLeveque\_family\\
Convolution $\mu_{\lambda+\lambda'}=\mu_\lambda*\mu_{\lambda'}$ of the logarithmic amplitude laws (after \cref{prop:bernstein})&Remarks&IsUnitPowerLaw.logLaw\_mul\\
Identity $\delta_{2\ell}u(x)=\del u(x)+\del u(x+\ell)$ for adjacent increments (\cref{sec:models,sec:onescale})&OneScale&increment\_double\\
Exceedance probabilities and $C(h)$ (after \cref{prop:exceed})&Supplement&measureReal\_ge\_le\_of\_isLUB, measureReal\_ge\_le\_of\_bddAbove,
measureReal\_ge\_le\_of\_not\_bddAbove\\
$\kappa\le1$ and a family that attains the bound (after \cref{prop:concentration})&Supplement&concentration\_exponent\_le\_one, betaModel\_eq\_concentration\_bound,
exists\_concentrated\_realization\\
Fraction of $S_3$ at least $c/C_3$ (after \cref{prop:concentration})&Complements&eventually\_div\_le\_setIntegral\_div\_structureFunction\\
Lower bound on the contribution of $A_\ell$ to $S_p$ for $p\ge3$, nondecreasing in $\kappa$ (after \cref{prop:concentration})&Remarks&setIntegral\_rpow\_ge\_of\_concentration, concentration\_bound\_mono\\
Two-sided bounds $c'\ell^{\zeta_p}\le S_p(\ell)\le C'\ell^{\zeta_p}$ for finitely many amplitude classes, which exclude a factor $\abs{\log\ell}$ (after \cref{thm:finite})&Supplement&finite\_multifractal\_bounds, not\_tendsto\_log\_correction\_of\_bounds, finite\_multifractal\_not\_log\_corrected\\
Shock crossings as rare events with $\kappa=1$ (\cref{sec:intro})&Complements&HasShock.increment\_le, HasShock.rpow\_le\_abs\_increment,
HasShock.exists\_flux\_concentration, HasShock.scalingExponent\_le\_one\\
Binary cascade of \cref{fig:cascade}&BinaryCascade&binaryDigit, binaryMultiplier, unitMeasure\_binaryDigit\_eq\_zero,
unitMeasure\_binaryDigit\_eq\_one, iIndepFun\_binaryDigit, iIndepFun\_binaryMultiplier,
integral\_binaryMultiplier, map\_binaryMultipliers\\
Staircases and third moments of cascades (after \cref{thm:cascade})&Supplement&cascade\_structureFunction\_eq\_rpow, cascadeDepth\_rpow\_neg,
cascade\_structureFunction\_rpow\_neg, cascade\_compensated\_div\_lam, cascade\_third\_order\\
$\beta$-model exponents (after \cref{thm:models})&Supplement&betaModel\_spec, exists\_realization\_betaModel, betaModel\_strictAntiOn,
betaModel\_not\_monotoneOn, betaModel\_not\_exponents\_of\_bounded\\
Log-normal exponents for $\mu=0.2$ and the log-normal cascade (after \cref{prop:k62})&Supplement&k62\_one\_fifth, logNormalCascade\_tendsto\_atTop\\
Constant velocity along a characteristic of a smooth solution; characteristic lines from a compressive pair of points meet at a positive time (\cref{sec:burgers})&Remarks&hasDerivAt\_comp\_characteristic, eq\_of\_characteristic\_curve,
characteristics\_meet\\
Zero mean of the initial velocity whose integral is a periodic potential (\cref{sec:models})&Remarks&integral\_eq\_zero\_of\_periodic\_potential\\
Single foot and velocity gradient before breaking (after \cref{thm:early})&B/Characteristics&strictMono\_characteristic, eq\_of\_isMinimiser, Y.eq\_of\_lt\_breaking,
Y.hasDerivAt\_velocity, Y.hasDerivAt\_velocity\_of\_max\_compression,
tendsto\_max\_compression\_gradient\\
Breaking time $1/m$ of smooth nonconstant periodic data (\cref{sec:intro,sec:preshock})&B/Characteristics&exists\_max\_compression, smooth\_exponent\_transition\\
After \cref{thm:transition}&B/ShockFormation&burgers\_before\_breaking, Y.lipschitz\_velocity\\
&Regularity&abs\_integral\_increment\_cube\_le\_of\_holder\\
Cosine potential (\cref{fig:hopflax} and after \cref{thm:transition})&B/Cosine&neg\_one\_le\_deriv\_cosineVelocity, deriv\_cosineVelocity\_eq\_neg\_one\_iff,
cosine\_exponent\_transition, cosine\_bifractal\_threshold, cosine\_bifractal\_threshold\_le,
cosine\_bifractal, cosine\_two\_minimisers\\
&B/Examples&cosine\_isMinimiser\_pos, cosine\_isMinimiser\_neg, cosine\_selection\_pos,
cosine\_selection\_neg, cosine\_exists\_shock, cosine\_velocity\_drop, cosine\_hasShock\\
After \cref{prop:sawtooth}&Supplement&tendsto\_sawtooth\_one\_div, tendsto\_sawtooth\_div, analyticOnNhd\_sawtooth\_moments,
analyticOnNhd\_sawtooth\_structureFunction, not\_differentiableAt\_minOne\\
&Complements&structureFunction\_increment\_const\_mul, structureFunction\_increment\_div\_const,
tendsto\_sawtooth\_div\_const\_one\_div, tendsto\_sawtooth\_div\_const\_div,
tendsto\_burgersSawtooth\_one\_div, tendsto\_burgersSawtooth\_div\\
Increments of the sawtooth at time $t$ (\cref{sec:events} and \cref{fig:sawtooth})&B/Examples&integral\_comp\_increment\_burgersSawtooth,
measureReal\_increment\_burgersSawtooth, unitMeasure\_increment\_burgersSawtooth\_ramp,
unitMeasure\_increment\_burgersSawtooth\_shock\\
Energy balance of a piecewise smooth solution; $\varepsilon$ as its dissipation rate (after \cref{prop:jumps})&B/EnergyBalance&energy\_flux\_identity, hasDerivAt\_intervalIntegral\_moving,
hasDerivAt\_energy\_pieces, hasDerivAt\_energy\_piecewise, tendsto\_shockRight,
tendsto\_shockLeft, hasDerivAt\_energy\_piecewise\_of\_lax\\
Cosine potential (\cref{sec:preshock})&B/Preshock&preshockData\_cos, minPoints\_cos, coeff\_cos, cubeRootProfile\_cos\\
&B/Cosine&cosine\_preshock\_coefficients\\
After \cref{thm:preshock}&B/PreshockScaling&min\_one\_le\_min\_one\_add\_div\_three, concaveOn\_min\_one\_add\_div\_three,
monotone\_min\_one\_add\_div\_three, min\_one\_add\_div\_three\_three,
C.eventually\_integral\_increment\_cube\_neg, C.not\_exists\_flux\_bound,
C.flatness\_limit\_pos, C.tendsto\_flatness\_atTop,
C.tendsto\_structureFunction\_three\_halves\_div\_rpow\_atTop,
C.not\_exists\_structureFunction\_three\_halves\_le\\
&Supplement&minOne\_le\_min\_one\_add\_third, min\_one\_add\_third\_spec, finite\_multifractal\_bounds,
not\_tendsto\_log\_correction\_of\_bounds, finite\_multifractal\_not\_log\_corrected\\
Two-class transform at breaking&TailLaw&tailExponent\_preshock\\
Local exponent of $A\ell^{3/2}(\abs{\log\ell}+K)$ (\cref{sec:numerics})&Supplement&logCorrected\_local\_slope, logCorrected\_local\_slope\_of\_mem\_Ioo\\
Two-separation slopes near the breaking time (\cref{sec:continuity})&Complements&tendsto\_div\_comp\_mul\_of\_tendsto\_div\_rpow,
tendsto\_two\_scale\_slope\_of\_tendsto\_div\_rpow, P.tendsto\_structureFunction\_ratio,
P.tendsto\_two\_scale\_slope, P.eventually\_structureFunction\_pos,
P.two\_scale\_slope\_continuous\_in\_time\\
Profiles and similarity functions (\cref{sec:similarity})&B/SimilarityProperties&Similarity.sigmaMinus\_isRoot,
Similarity.sigmaPlus\_isRoot, Similarity.profilePlus\_jump, Similarity.tendsto\_profilePlus\_left,
Similarity.tendsto\_profilePlus\_right, Similarity.profilePlus\_zero, Similarity.collapseFn\_congr\_of\_ne\_zero,
Similarity.isEquivalent\_profileMinus, Similarity.isEquivalent\_profilePlus,
Similarity.integrable\_profileMinus\_increment, Similarity.collapseFn\_profileMinus\_pos,
Similarity.collapseFn\_profilePlus\_pos, Similarity.integrable\_cbrt\_increment,
Similarity.integral\_cbrt\_increment\_pos, Similarity.integrable\_deriv\_profileMinus,
Similarity.integral\_deriv\_profileMinus\_pos\\
&B/SimilarityLimits&Similarity.integrable\_profilePlus\_increment\\
\end{longtable}}

\section{Selected Lean statements}\label{app:lean}

The following statements are copied from the sources of the
repository and end where the proof begins. The first and third
statements take $\zeta\colon\R\to\R$ from the surrounding context,
and the second declares it explicitly. The fifth uses a measurable
space $\Omega$ with a measure $\mu$.

The quantifier
$\forall^{\mathrm f}\,\ell$ \texttt{in} $\mathcal N[>]\,0$ reads
``for all sufficiently small $\ell>0$'', and $\forall^{\mathrm m}$
is the almost-everywhere quantifier. \leanp{Tendsto f F G} states
that $f$ tends to the limit described by $G$ along $F$. Here
$\mathcal N[>]\,0$ describes $\ell\to0^+$, $\mathcal N\,a$ the
limit $a$, and \lean{atTop} divergence to $+\infty$. The intervals
\leanp{Ico a b} and \leanp{Icc a b} are $[a,b)$ and $[a,b]$. In the
structure \lean{PreshockData}, the potential $\psi$ has derivative
$u_0$, so that \leanp{iteratedDeriv 2} and \leanp{iteratedDeriv 4}
applied to $\psi$ give $u_0'$ and $u_0'''$. The first part of the
statement at the breaking time includes the order $q=0$, where both
sides equal one by the convention $0^0=1$.

The structure \lean{PreshockSetting} states the assumptions of
\cref{thm:similarity}, and \lean{deriv} applied twice to $\psi$
gives $u_0'$. In
the last statement the time is $\tstar+\theta=1/m+\theta$, and
\lean{preshockPath}, \lean{preshockCoeff} and \lean{profileMinus}
give $x_1(t)$, $b_1$ and $U_-$. The filter $\mathcal N[<]\,0$
describes $\theta\to0^-$. The statement for $\theta\to0^+$,
\lean{similarity\_after}, uses the filter $\mathcal N[>]\,0$ and
\lean{profilePlus}, which gives $U_+$. Its velocity limit requires
$X\ne0$.

\lstset{basicstyle=\LeanListingFont\ttfamily,
  columns=fullflexible,keepspaces=true,showstringspaces=false,
  upquote=true,breaklines=false,aboveskip=5pt,belowskip=5pt,
  literate=
    {×}{{$\times$}}1 {Ω}{{$\Omega$}}1 {ε}{{$\varepsilon$}}1
    {ζ}{{$\zeta$}}1 {ι}{{$\iota$}}1 {κ}{{$\kappa$}}1
    {μ}{{$\mu$}}1 {ψ}{{$\psi$}}1 {ω}{{$\omega$}}1
    {ᵐ}{{$^{\mathrm m}$}}1 {ᶠ}{{$^{\mathrm f}$}}1
    {₀}{{$_0$}}1 {ℓ}{{$\ell$}}1 {ℕ}{{$\mathbb N$}}1
    {ℝ}{{$\mathbb R$}}1 {→}{{$\to$}}1 {↔}{{$\leftrightarrow$}}1
    {∀}{{$\forall$}}1 {∂}{{$\partial$}}1 {∃}{{$\exists$}}1
    {∈}{{$\in$}}1 {∉}{{$\notin$}}1 {∧}{{$\wedge$}}1
    {∫}{{$\int$}}1 {≠}{{$\ne$}}1 {≤}{{$\le$}}1 {𝓝}{{$\mathcal N$}}1
    {∑}{{$\sum$}}1 {Φ}{{$\Phi$}}1 {ξ}{{$\xi$}}1 {τ}{{$\tau$}}1
    {σ}{{$\sigma$}}1 {η}{{$\eta$}}1 {δ}{{$\delta$}}1 {λ}{{$\lambda$}}1
    {¬}{{$\neg$}}1 {∨}{{$\vee$}}1 {⁻}{{$^{-}$}}1 {¹}{{$^{1}$}}1
    {∞}{{$\infty$}}1 {⊤}{{$\top$}}1 {∘}{{$\circ$}}1 {·}{{$\cdot$}}1
    {θ}{{$\theta$}}1 {₁}{{$_1$}}1 {ℤ}{{$\mathbb Z$}}1
}

\subsection{Realisation, tail law and cascades}
\par\noindent\begin{minipage}{\linewidth}
\begin{lstlisting}
theorem exists_realization (hc : ConcaveOn ℝ (Ici 0) ζ) (hm : MonotoneOn ζ (Ici 0))
    (h0 : ζ 0 = 0) (h3 : ζ 3 ≤ 1) {c : ℝ} (hcpos : 0 < c) :
    ∃ (X : ℝ → ℝ × ℝ → ℝ) (M : ℝ), HasExponents squareMeasure X ζ ∧
      (∀ ℓ, 0 < ℓ → ℓ < 1 → Measurable (X ℓ)) ∧
      (∀ ℓ, 0 < ℓ → ℓ < 1 → ∀ ω, |X ℓ ω| ≤ M) ∧
      (∀ ℓ, 0 < ℓ → ℓ < 1 → ∫ ω, X ℓ ω ∂squareMeasure = 0) ∧
      (∀ ℓ, 0 < ℓ → ℓ < 1 → ∫ ω, X ℓ ω ^ 3 ∂squareMeasure = -(c * ℓ))
\end{lstlisting}
\end{minipage}
\par\noindent\begin{minipage}{\linewidth}
\begin{lstlisting}
theorem exponents_characterization (ζ : ℝ → ℝ) :
    (∃ (X : ℝ → ℝ × ℝ → ℝ) (M c : ℝ), 0 < c ∧ HasExponents squareMeasure X ζ ∧
        (∀ᶠ ℓ in 𝓝[>] 0, ∀ᵐ ω ∂squareMeasure, |X ℓ ω| ≤ M) ∧
        (∀ᶠ ℓ in 𝓝[>] 0, ∫ ω, X ℓ ω ∂squareMeasure = 0) ∧
        (∀ᶠ ℓ in 𝓝[>] 0, ∫ ω, X ℓ ω ^ 3 ∂squareMeasure = -(c * ℓ))) ↔
      ConcaveOn ℝ (Ici 0) ζ ∧ MonotoneOn ζ (Ici 0) ∧ ζ 0 = 0 ∧ ζ 3 ≤ 1
\end{lstlisting}
\end{minipage}
\par\noindent\begin{minipage}{\linewidth}
\begin{lstlisting}
theorem tail_law (h0 : ζ 0 = 0) {ℓ h : ℝ} (hℓ0 : 0 < ℓ) (hℓ1 : ℓ < 1) (hh : 0 ≤ h)
    (hb : BddAbove (tailValues ζ h)) :
    unitMeasure {u | ℓ ^ h ≤ profile ζ ℓ u} = ENNReal.ofReal (ℓ ^ tailExponent ζ h)
\end{lstlisting}
\end{minipage}
\par\noindent\begin{minipage}{\linewidth}
\begin{lstlisting}
theorem exists_k41_and_sheLeveque {ε : ℝ} (hε : 0 < ε) :
    ∃ (X Y : ℝ → ℝ × ℝ → ℝ) (M : ℝ),
      HasExponents squareMeasure X k41 ∧ HasExponents squareMeasure Y sheLeveque ∧
      (∀ ℓ, 0 < ℓ → ℓ < 1 → ∀ ω, |X ℓ ω| ≤ M ∧ |Y ℓ ω| ≤ M) ∧
      (∀ ℓ, 0 < ℓ → ℓ < 1 → ∫ ω, X ℓ ω ∂squareMeasure = 0 ∧
        ∫ ω, Y ℓ ω ∂squareMeasure = 0) ∧
      (∀ ℓ, 0 < ℓ → ℓ < 1 → ∫ ω, X ℓ ω ^ 3 ∂squareMeasure = -(4 / 5) * ε * ℓ ∧
        ∫ ω, Y ℓ ω ^ 3 ∂squareMeasure = -(4 / 5) * ε * ℓ) ∧
      k41 2 < sheLeveque 2
\end{lstlisting}
\end{minipage}
\par\noindent\begin{minipage}{\linewidth}
\begin{lstlisting}
theorem cascade_hasScalingExponent {lam : ℝ} (hlam : 1 < lam) {W : ℕ → Ω → ℝ}
    (hind : iIndepFun W μ) (hmeas : ∀ i, AEMeasurable (W i) μ) {p m : ℝ} (hmpos : 0 < m)
    (hm : ∀ i, ∫ ω, |W i ω| ^ (p / 3) ∂μ = m) :
    HasScalingExponent (structureFunction μ (cascadeIncrement lam W) p)
      (p / 3 - Real.log m / Real.log lam)
\end{lstlisting}
\end{minipage}

\subsection{Burgers flow before and after breaking}
\par\noindent\begin{minipage}{\linewidth}
\begin{lstlisting}
theorem burgers_transition_flatness {ψ u₀ : ℝ → ℝ} {B L m y₀ t : ℝ} {y : ℝ → ℝ}
    (hψb : ∀ x, |ψ x| ≤ B) (hψ : ∀ z, HasDerivAt ψ (u₀ z) z)
    (hL : ∀ a b, |u₀ a - u₀ b| ≤ L * |a - b|)
    (hm : ∀ a b, a ≤ b → -(m * (b - a)) ≤ u₀ b - u₀ a) (hm0 : 0 < m)
    (hy₀ : HasDerivAt u₀ (-m) y₀) (ht : 0 < t) (hsel : IsHopfLaxSelection ψ t y)
    (hy : ∀ x, y (x + 1) = y x + 1) :
    (t < 1 / m →
      HasExponents unitMeasure (increment (hopfLaxVelocity t y)) (fun p => p) ∧
        ∃ F : ℝ, ∀ᶠ ℓ in 𝓝[>] 0,
          structureFunction unitMeasure (increment (hopfLaxVelocity t y)) 4 ℓ /
            structureFunction unitMeasure (increment (hopfLaxVelocity t y)) 2 ℓ ^ 2 ≤ F) ∧
      (1 / m < t →
        HasExponents unitMeasure (increment (hopfLaxVelocity t y)) (fun p => min p 1) ∧
          Tendsto (fun ℓ => structureFunction unitMeasure (increment (hopfLaxVelocity t y)) 4 ℓ /
            structureFunction unitMeasure (increment (hopfLaxVelocity t y)) 2 ℓ ^ 2)
            (𝓝[>] 0) atTop ∧
          ∃ c : ℝ, 0 < c ∧ ∀ᶠ ℓ in 𝓝[>] 0,
            ∫ x, increment (hopfLaxVelocity t y) ℓ x ^ 3 ∂unitMeasure ≤ -(c * ℓ))
\end{lstlisting}
\end{minipage}
\par\noindent\begin{minipage}{\linewidth}
\begin{lstlisting}
theorem hopfLax_tendsto_integral_increment_cube_div_eq {t ε : ℝ} (ht : 0 < t) {y : ℝ → ℝ}
    (hmono : Monotone y) (hy : ∀ x, y (x + 1) = y x + 1)
    (hε : ε = (∑' x : {x : ℝ // x ∈ Ico 0 1 ∧ jump (hopfLaxVelocity t y) x ≠ 0},
      |jump (hopfLaxVelocity t y) x| ^ 3) / 12) :
    Tendsto (fun ℓ => (∫ x in (0 : ℝ)..1,
        (hopfLaxVelocity t y (x + ℓ) - hopfLaxVelocity t y x) ^ 3) / ℓ) (𝓝[>] 0)
      (𝓝 (-12 * ε))
\end{lstlisting}
\end{minipage}

\subsection{Burgers flow at the breaking time}
\par\noindent\begin{minipage}{\linewidth}
\begin{lstlisting}
structure PreshockData (ψ : ℝ → ℝ) (m : ℝ) : Prop where
  /-- The potential is four times continuously differentiable. -/
  contDiff : ContDiff ℝ 4 ψ
  /-- The potential is `1`-periodic. -/
  periodic : Function.Periodic ψ 1
  /-- The maximum compression rate is positive. -/
  pos : 0 < m
  /-- The slope of the initial velocity is at least `-m`. -/
  le : ∀ y, -m ≤ iteratedDeriv 2 ψ y
  /-- The slope `-m` is attained. -/
  exists_eq : ∃ y, iteratedDeriv 2 ψ y = -m
  /-- Every point of maximum compression is nondegenerate. -/
  nondeg : ∀ y, iteratedDeriv 2 ψ y = -m → 0 < iteratedDeriv 4 ψ y
\end{lstlisting}
\end{minipage}
\par\noindent\begin{minipage}{\linewidth}
\begin{lstlisting}
theorem PreshockData.structureFunctions_at_breaking {ψ : ℝ → ℝ} {m : ℝ} (h : PreshockData ψ m)
    {N : ℕ} {p : Fin N → ℝ} (hp : Function.Injective p)
    (hmem : ∀ i, p i ∈ Ico 0 1 ∧ iteratedDeriv 2 ψ (p i) = -m)
    (hall : ∀ z ∈ Ico (0 : ℝ) 1, iteratedDeriv 2 ψ z = -m → ∃ i, p i = z)
    {a : Fin N → ℝ} (ha : ∀ i, a i = (m ^ 4 / (iteratedDeriv 4 ψ (p i) / 6)) ^ (1 / 3 : ℝ)) :
    (∀ q, 0 ≤ q → q < 3 / 2 →
      Tendsto (fun ℓ => structureFunction unitMeasure (increment (breakingVelocity ψ m)) q ℓ /
        ℓ ^ q) (𝓝[>] 0) (𝓝 (∫ y in (0 : ℝ)..1, |deriv (breakingVelocity ψ m) y| ^ q)) ∧
      0 < ∫ y in (0 : ℝ)..1, |deriv (breakingVelocity ψ m) y| ^ q) ∧
    Tendsto (fun ℓ => structureFunction unitMeasure (increment (breakingVelocity ψ m)) (3 / 2) ℓ /
        (ℓ ^ (3 / 2 : ℝ) * |Real.log ℓ|)) (𝓝[>] 0) (𝓝 (2 * ∑ i, (a i / 3) ^ (3 / 2 : ℝ))) ∧
    (∀ q, 3 / 2 < q →
      Tendsto (fun ℓ => structureFunction unitMeasure (increment (breakingVelocity ψ m)) q ℓ /
        ℓ ^ (1 + q / 3)) (𝓝[>] 0) (𝓝 (cubeRootIntegral q * ∑ i, a i ^ q))) ∧
    Tendsto (fun ℓ => (∫ y in (0 : ℝ)..1,
        (breakingVelocity ψ m (y + ℓ) - breakingVelocity ψ m y) ^ 3) / ℓ ^ 2) (𝓝[>] 0)
      (𝓝 (-(cubeRootIntegral 3 * ∑ i, a i ^ 3))) ∧
    (∫ x in (0 : ℝ)..1, breakingVelocity ψ m x ^ 2) = ∫ y in (0 : ℝ)..1, deriv ψ y ^ 2 ∧
    HasExponents unitMeasure (increment (breakingVelocity ψ m)) (fun q => min q (1 + q / 3)) ∧
    Tendsto (fun ℓ => ℓ * structureFunction unitMeasure (increment (breakingVelocity ψ m)) 4 ℓ /
        structureFunction unitMeasure (increment (breakingVelocity ψ m)) 2 ℓ ^ 2) (𝓝[>] 0)
      (𝓝 (cubeRootIntegral 4 * (∑ i, a i ^ 4) / (cubeRootIntegral 2 * ∑ i, a i ^ 2) ^ 2))
\end{lstlisting}
\end{minipage}

\subsection{Similarity near the breaking time}
\par\noindent\begin{minipage}{\linewidth}
\begin{lstlisting}
structure PreshockSetting (ψ : ℝ → ℝ) (m y₁ : ℝ) : Prop where
  /-- The potential is four times continuously differentiable. -/
  contDiff : ContDiff ℝ 4 ψ
  /-- The potential is `1`-periodic. -/
  periodic : Function.Periodic ψ 1
  /-- The maximum compression is positive. -/
  m_pos : 0 < m
  /-- The compression `-u₀'` is at most `m`. -/
  neg_le : ∀ y, -m ≤ deriv (deriv ψ) y
  /-- The maximum compression is attained at `y₁`. -/
  eq_at : deriv (deriv ψ) y₁ = -m
  /-- The maximum compression is attained only on `y₁ + ℤ`. -/
  eq_only : ∀ y, deriv (deriv ψ) y = -m → ∃ k : ℤ, y = y₁ + k
  /-- Nondegeneracy: `u₀'''(y₁) > 0`. -/
  third_pos : 0 < deriv (deriv (deriv (deriv ψ))) y₁
\end{lstlisting}
\end{minipage}
\par\noindent\begin{minipage}{\linewidth}
\begin{lstlisting}
theorem similarity_before (h : PreshockSetting ψ m y₁) {Y : ℝ → ℝ → ℝ}
    (hY : ∀ t, 0 < t → IsHopfLaxSelection ψ t (Y t)) :
    (∀ X : ℝ, Tendsto (fun θ => |θ| ^ (-(1 / 2 : ℝ)) *
        (hopfLaxVelocity (1 / m + θ) (Y (1 / m + θ))
          (preshockPath ψ y₁ (1 / m + θ) + |θ| ^ (3 / 2 : ℝ) * X) - deriv ψ y₁))
        (𝓝[<] 0) (𝓝 (profileMinus m (preshockCoeff ψ y₁) X))) ∧
    ∀ p ξ : ℝ, 3 / 2 < p → 0 < ξ →
      Tendsto (fun θ => structureFunction unitMeasure
          (increment (hopfLaxVelocity (1 / m + θ) (Y (1 / m + θ)))) p (ξ * |θ| ^ (3 / 2 : ℝ)) /
          (ξ * |θ| ^ (3 / 2 : ℝ)) ^ (1 + p / 3)) (𝓝[<] 0)
        (𝓝 (collapseFn (profileMinus m (preshockCoeff ψ y₁)) p ξ))
\end{lstlisting}
\end{minipage}
\par

\section{Formal verification}\label{sec:formal}

This appendix describes the formal statements, their correspondence
with the results of the paper and the checks of their proofs. In a
formal proof, a program checks every inference against the rules of
the logic and the definitions of the library.

\subsection{Scope}

We used Lean~4, version 4.36.0 \citep{lean4}, with the Mathlib library
\citep{mathlib}. The 42 modules of \cref{tab:modules} contain
22{,}087 lines, and a separate root file of 117 lines imports them.

Every definition of the paper has a formal counterpart. Every numbered
lemma, proposition, theorem and corollary has a formal proof. So have
the further mathematical statements of the running text, the examples,
the remarks and the figure captions, and \cref{tab:text} lists them.
Statements quoted from other work, numerical evaluations and the
heuristic scaling argument of \cref{sec:breakexp} lie outside this
scope.

A Lean declaration is a named definition or result. \Cref{app:map}
gives the names of the declarations for each numbered result
(\cref{tab:index}) and for each statement in the running text
(\cref{tab:text}). \Cref{app:lean} reproduces 11 principal Lean
statements.

The curves of the figures, the entries of \cref{tab:check} and the
fitted slopes of \cref{sec:numerics,sec:similarity} are evaluations of
explicit formulae. The scripts of the repository compute them in
30-digit arithmetic. These numerical evaluations illustrate the
analytical results.

Some formal statements differ in form from the text, for example in
the bound of \cref{thm:realisation} and the probability space of
\cref{cor:anomalous,thm:models}. \Cref{sec:encoding} describes these
differences. The proofs in the text were written independently of the
formal proofs.

\begin{table}[ht]
\caption{Modules of the Lean library. Files under \lean{Burgers/} are
in the folder \lean{Intermittency/Burgers}.}
\label{tab:modules}
\centering\moduletablestyle
\begin{tabular}{@{}lr>{\raggedright\arraybackslash}p{.56\textwidth}@{}}
\toprule
File & Lines & Content\\
\midrule
\lean{Scaling} & 357 & scaling exponents and their calculus (\cref{lem:calculus})\\
\lean{Moments} & 483 & structure functions, H\"older and flux inequalities (\cref{lem:fixed})\\
\lean{Universal} & 185 & necessary conditions (\cref{thm:constraints,cor:flatness})\\
\lean{Exponents} & 369 & consequences of concavity (\cref{prop:convex})\\
\lean{Realization} & 632 & the construction (\cref{thm:realisation,cor:char})\\
\lean{Models} & 429 & model exponents and multiplier distributions (\cref{thm:models,prop:k62,cor:two})\\
\lean{TailLaw} & 665 & tail law of the amplitude, examples of spectra (\cref{prop:tail,ex:spectra})\\
\lean{SupportingLines} & 228 & supporting lines and the amplitude of the construction (\cref{sec:real})\\
\lean{PowerLaws} & 180 & exact power laws at two separations (\cref{prop:analytic})\\
\lean{Hausdorff} & 540 & the Hausdorff moment problem on $[0,1]$ (\cref{prop:bernstein})\\
\lean{Bernstein} & 1{,}188 & exact power laws at every separation (\cref{prop:bernstein})\\
\lean{OneScale} & 234 & one-scale statistics and velocity fields (\cref{prop:onescale})\\
\lean{Concentration} & 391 & large increments and the third absolute moment (\cref{sec:events})\\
\lean{Cascade} & 305 & multiplicative cascades (\cref{thm:cascade,cor:anomalous})\\
\lean{BinaryCascade} & 340 & the binary cascade of \cref{fig:cascade}\\
\lean{Burgers/Oleinik} & 454 & profiles with a shock (\cref{thm:shock})\\
\lean{Regularity} & 360 & H\"older and Lipschitz profiles (\cref{prop:regular})\\
\lean{Burgers/HopfLax} & 239 & Hopf--Lax selections (\cref{prop:hopflax})\\
\lean{Burgers/ShockFormation} & 655 & excluded initial positions, breaking (\cref{thm:late,thm:early,thm:transition})\\
\lean{Burgers/Characteristics} & 294 & single foot and gradient before breaking, periodic data (\cref{thm:early,thm:transition})\\
\lean{Burgers/Sawtooth} & 329 & the sawtooth solution (\cref{prop:sawtooth})\\
\lean{Burgers/Jumps} & 970 & jumps and the third-order law after breaking (\cref{prop:jumps})\\
\lean{Burgers/EnergyBalance} & 472 & energy balance of piecewise smooth solutions (\cref{prop:jumps})\\
\lean{Burgers/Cosine} & 307 & the cosine potential of the figures\\
\lean{Burgers/Examples} & 237 & the shock of the cosine potential, the sawtooth increments (\cref{fig:hopflax,prop:sawtooth})\\
\lean{Burgers/CubeRoot} & 72 & profiles with cube-root singularities\\
\lean{Burgers/Breaking} & 781 & degenerate compression, continuity in time, steep gradients\\
\lean{Burgers/Preshock} & 1{,}456 & the velocity at the breaking time (\cref{lem:preshock})\\
\lean{Burgers/PreshockScaling} & 1{,}770 & structure functions of cube-root profiles (\cref{thm:preshock})\\
\lean{Burgers/BreakingTime} & 305 & results at and across the breaking time (\cref{thm:transition,prop:degenerate,thm:preshock,prop:gradients,prop:continuity})\\
\lean{Burgers/SimilarityProfiles} & 555 & the profiles $U_\pm$ of the cubic normal form\\
\lean{Burgers/SimilaritySetting} & 573 & the setting of \cref{thm:similarity} and the scaled Hopf--Lax functional\\
\lean{Burgers/SimilarityConvergence} & 427 & convergence of the rescaled velocity (\cref{thm:similarity})\\
\lean{Burgers/SimilarityLimits} & 849 & limits of the similarity functions $\Phi_p^\pm$ (\cref{thm:similarity})\\
\lean{Burgers/SimilarityBounds} & 667 & growth of the characteristic map near the preshock\\
\lean{Burgers/SimilarityDomination} & 510 & uniform bounds on the rescaled increments\\
\lean{Burgers/SimilarityCollapse} & 342 & selections and the collapse of the structure functions (\cref{thm:similarity})\\
\lean{Burgers/SimilarityProperties} & 479 & properties of $U_\pm$ and $\Phi_p^\pm$ (\cref{sec:similarity})\\
\lean{Burgers/Similarity} & 249 & similarity and flatness near the breaking time (\cref{thm:similarity,cor:simflat})\\
\lean{Supplement} & 1{,}397 & statements of the running text, the examples and the remarks (\cref{tab:text})\\
\lean{Complements} & 554 & further statements of the running text (\cref{tab:text})\\
\lean{Remarks} & 258 & moment shares, logarithmic amplitude laws, characteristics (\cref{tab:text})\\
\bottomrule
\end{tabular}
\end{table}

\subsection{How the statements are encoded}\label{sec:encoding}

\emph{Exponents.} For a function $f$ and a number $a$, the condition
\lean{HasScalingExponent} states that $\log f(\ell)/\log\ell\to a$ as
$\ell\to0^+$.
Lean expresses this limit with the filter of right neighbourhoods of
$0$. A property holds for small $\ell$ if it holds eventually along
this filter, that is, for every $\ell$ in some interval $(0,\ell_0)$.

Mathlib's logarithm is defined for every real argument, with
$\log 0=0$ and $\log(-x)=\log x$, so the condition is defined for
every real function. The rules for products and quotients require the
functions to be nonzero for small $\ell$. The rule for real powers
requires a base that is positive for small $\ell$, as in
\cref{lem:calculus}.

Real powers follow Mathlib's convention $0^0=1$. This makes $S_0\equiv1$,
and it is the reason why the $\beta$-model exponents are stated for
$p>0$.

\emph{Moments.} Mathlib defines expectation through the Bochner
integral, and it assigns the value zero to the integral of a function
that is not integrable. The condition \lean{HasExponents} therefore
has three parts. For small $\ell$ the variable $X_\ell$ is almost
everywhere strongly measurable; for a real variable this means that it
agrees almost everywhere with a measurable function. For each $p\ge0$ the function
$\abs{X_\ell}^p$ is integrable for small $\ell$, in a range that may
depend on $p$. Finally, $S_p$ has exponent $\zeta_p$. Nothing is
assumed about the joint dependence on $\ell$ and the sample point.

\emph{Existence statements.} The declaration \lean{exists_realization}
gives the existence statement of \cref{thm:realisation} with an
unspecified bound $M$. The declarations \lean{realization} and
\lean{measurable_realization} give the explicit family
$A\,Y_\ell Z_{s(\ell)}$ and its measurability, and
\lean{abs_realization_le} gives the explicit bound $2A$ of the text.
The formal version of \cref{cor:two} asserts a common bound for the
two families. It records their measurability through
\lean{HasExponents}, that is, at small separations.

\emph{Tail law and exact power laws.} \Cref{prop:tail} concerns the
amplitude $Y_\ell$, a function on the unit interval with the uniform
distribution. The declaration \lean{tail_law} treats $h\ge0$ with
$C(h)<\infty$, and \lean{tail_law_of_not_bddAbove} gives probability
zero when $C(h)=\infty$. In \cref{prop:analytic} the two variables
live on arbitrary measure spaces. In \cref{prop:bernstein}, the
condition \lean{IsUnitPowerLaw} states that a probability measure on
$[0,1]$ has the moments $\ell^{\zeta_p}$ for every $p>0$. The
condition \lean{IsBernstein} states that $\zeta$ is smooth and
nonnegative on $(0,\infty)$ with a completely monotone derivative.

\emph{Spaces.} The unit cell is the interval $(0,1]$ with Lebesgue
measure, that is, with the uniform distribution. The family of
\cref{thm:realisation} is defined on its square.

\Cref{thm:cascade} is proved for independent multipliers on an
arbitrary probability space. \Cref{cor:anomalous,thm:models} are
formalised for the canonical cascade, in which the multipliers are
the coordinates of the countable product of the multiplier
distribution. At a fixed scale ratio, \cref{thm:cascade} determines
the structure functions from the moments $\E\abs{W}^{p/3}$ of one
multiplier. The formal
results therefore apply to independent multipliers with a common
distribution on any probability space.

\emph{Burgers flow.} Velocity profiles are functions on $\R$, and
their increments are taken pointwise. \Cref{def:shock} therefore
concerns the values of a specified representative of the velocity.

A Hopf--Lax selection is any function $y$ with
$\psi(y(x))+(x-y(x))^2/(2t)\le\psi(z)+(x-z)^2/(2t)$ for all $x$ and
$z$. \Cref{thm:late,thm:early,thm:transition} assume the equivariance
$y(x+1)=y(x)+1$ and hold for every such selection. The existence of
an equivariant selection for continuous periodic potentials is a
separate statement (\cref{prop:hopflax}(c)).

The formal statements concern the solution defined by
\cref{eq:hopflax}. For a potential that is the indefinite integral of
a bounded initial velocity, this solution is the entropy solution of
\cref{eq:burgers} \citep{evans}. The formal development proves the
Hamilton--Jacobi equation at points of differentiability
(\cref{prop:hopflax}(d)) and the statements about the explicit
solution of \cref{prop:sawtooth}.

The development also proves the energy balance of a periodic
piecewise smooth solution at a time $t_0$ between shock interactions.
Each period contains finitely many shock trajectories, differentiable
at $t_0$. For times near $t_0$, the velocity between consecutive shocks
agrees with a continuously differentiable function of position and
time. At $t_0$ this function satisfies \cref{eq:burgers} on the closed
interval between the two shocks. Each shock is compressive,
$u_+\le u_-$, and moves with the Rankine--Hugoniot speed. The energy
$\tfrac12\int_0^1u^2\dd x$ then has the time derivative
$-\sum_k\abs{J_k}^3/12$ at $t_0$, which equals $-\varepsilon$ in the
notation of \cref{prop:jumps}.

In \cref{prop:jumps}(b) the selection is nondecreasing and
equivariant. The rate $\varepsilon$ is one twelfth of the sum of
$\abs{J_k}^3$ over the jumps $J_k$ in one period. Lean writes this sum
over a countable set, and the averages over one period are integrals
over $[0,1]$.

\emph{The breaking time.} The structure \lean{PreshockData}
(\cref{app:lean}) holds the hypotheses of \cref{sec:preshock}. These
are a periodic potential with four continuous derivatives, the maximum
compression $m>0$ and the nondegeneracy \cref{eq:nondeg} at each point
of maximum compression. The velocity at $\tstar=1/m$ is defined through
the inverse of the characteristic map $y\mapsto y+u_0(y)/m$. By
\lean{P.eq_breakingInv}, every Hopf--Lax selection at $\tstar$ equals
this inverse. The declaration \lean{P.hopfLaxVelocity_breakingInv}
identifies the corresponding velocity with $u_0\circ F^{-1}$ of
\cref{lem:preshock}(a).

The points of maximum compression in one period enter as a finite
injective enumeration.
The structure \lean{CubeRootProfile} collects the local laws and the
uniform bounds that the proofs of \cref{thm:preshock,prop:gradients}
use, and \lean{P.cubeRootProfile} derives them from
\lean{PreshockData}. In \cref{prop:continuity} the convergence at
fixed separation holds for arbitrary Hopf--Lax selections, and the
iterated limits use equivariant selections at the times $t>0$.

\emph{Similarity near the breaking time.} The structure
\lean{PreshockSetting} (\cref{app:lean}) holds the hypotheses of
\cref{thm:similarity}, with one point of maximum compression in each
period. The time is written as $1/m+\theta$, and the statements allow
a different Hopf--Lax selection at each time, with no periodicity
assumption. \lean{Similarity.countable\_setOf\_selection\_ne} shows
that two selections at the same time differ at most on a countable
set. The definition sets $\sigma_+(0)=0$, and
\lean{Similarity.collapseFn\_congr\_of\_ne\_zero} shows that this
value does not affect $\Phi_p^+$.

Finiteness of the integral in \cref{eq:collapse} is stated as
integrability, because Lean assigns the value zero to the integral of
a function that is not integrable. The formal proof of
\cref{thm:similarity} bounds the growth of the characteristic map
from below. This avoids differentiating the selection.

\emph{Running text.} Statements in the running text are formalised in
the same way as the numbered results. Where the text quotes a decimal
value of an exponent, the Lean statement uses the exact rational or
closed-form value.

\subsection{What has been checked}

In the recorded run, \texttt{lake build} compiled the library against
Mathlib without errors or warnings. The sources contain no
\texttt{sorry}, which marks a missing proof, and no \texttt{axiom}
declaration. They also contain no \texttt{native\_decide}, which would
trust compiled code in place of the kernel.

A script distributed with the sources collects the axioms on which
each declaration in the namespace of the library depends and prints a
report. The report covers 1{,}372 declarations whose names begin with
\lean{Intermittency}, including declarations that Lean generates.
Every reported dependency is one of \texttt{propext},
\texttt{Classical.choice} and \texttt{Quot.sound}. These are the three
axioms of Mathlib's classical mathematics.

Lean's front end, the elaborator, translates the source into formal
expressions, and the kernel checks their types. Two further checks
start from the compiled library and do not use the elaborator.

Lean supplies the program \texttt{leanchecker}. It sends the
declarations stored in a compiled module through the kernel again and
rejects a declaration if its proof does not type-check. The program
skips unsafe and partial declarations. The library contains neither.
All 42 modules passed both \texttt{leanchecker} and its variant
\texttt{leanchecker-paranoid}.

For a check by different software, we exported 1{,}318 declarations of
the library together with everything on which they depend,
$65{,}703$ declarations in all. We selected the declarations of the
library modules and excluded internal names and names that cannot be
reconstructed from their printed form.

The type checker nanoda \citep{nanoda} is an implementation of Lean's
type theory written independently of the Lean kernel. It accepted the
export, with a configuration that permitted only the three axioms
above. \Citet{kernel} describes another independent implementation.

Lean's kernel and nanoda therefore accept the exported formal
statements, relative to the definitions and axioms of the development.
The correspondence between these statements and the text can be
checked by reading. \Cref{app:map} gives the names of the
declarations, and \cref{app:lean} gives the exact wording of the
principal statements.

The script that checks \cref{app:map} used the same list of 1{,}318
names. It found all 439 declaration names of the two tables of that appendix, with
their abbreviated prefixes expanded, in the stated modules.
These comprise 433 distinct names. This check confirms that each
listed name exists in the stated module. We assessed completeness by
reading the manuscript and matching each mathematical statement to its
formal counterpart.

\bibliographystyle{plainnat}
\bibliography{refs}

\end{document}